# Warning timing and route access limit evacuation in Himalayan hazard cascades

Yingzheng Wang[1]†, Yuanming Hu[2]†, Xinyu Li[1], Jinhao Xu[1], Yining Sun[3], Hengyan Wang[3], Lei Guo[4], Feng Peng[3], Jing Fu[5,6], Yu Hu[5], Zhixian Cao[3], Chao Ye[7], Donghai Zheng[1], Zhen Zhang[1], Chiyuan Miao[8], Jinlong Hu[8], Amir AghaKouchak[9,10], Wolfgang Kinzelbach[11], Youhua Ran[12], Fujun Niu[5,6], Pengjun Zhao[13,14], Junqing Tang[14], Jia Li[15], Min Feng[1], Xiaoduo Pan[1], Yingying Chen[1], Tong Zhang[16], Kun Yang[17], Tao Che[18], Liming Jiang[19], Yushan Zhou[15], Jeffrey S. Kargel[20], Jun Gao[5,6], Alistair G. L. Borthwick[21,22], Shiqi Zhou[14], Soroosh Sorooshian[9,23], John W. Pomeroy[24], Decai Jiang[25], Yuan Qi[18], Qianggong Zhang[26,27], Zengchen Jiang[28], Xu Zhou[1], Jie He[1], Aoxiang Yan[1], Ji Li[3], Xiaoqiang Cheng[29], Shiwei Yuan[1], Minghu Zhang[30], Qiming Zheng[2], Zhiwei Li[15], Guoqing Zhang[31,32], Fang Chen[33], Mingxin Zhang[34], Yang Zhang[35], Pema Gyamtsho[27], Chengshan Wang[36], Bing Zhang[33], Peng Cui[37], Guodong Cheng[18,6], Fahu Chen[38], Xin Li[1]*

[1] National Tibetan Plateau Data Center, State Key Laboratory of Tibetan Plateau Earth System, Environment and Resources (TPESER), Institute of Tibetan Plateau Research, Chinese Academy of Sciences; Beijing, China.

[2] Department of Geography and Resource Management, The Chinese University of Hong Kong; Hong Kong SAR, China.

[3] State Key Laboratory of Water Resources Engineering and Management, Wuhan University; Wuhan, China.

[4] School of Earth Sciences, Yunnan University; Kunming, China.

[5] School of Environmental and Geographical Sciences, Shanghai Normal University; Shanghai, China.

[6] Institute of Urban Studies, Shanghai Normal University; Shanghai, China.

[7] School of International Relations and Public Affairs, Fudan University; Shanghai, China.

[8] Faculty of Geographical Science, Beijing Normal University; Beijing, China.

[9] Center for Hydrometeorology and Remote Sensing, Department of Civil and Environmental Engineering, University of California; Irvine, CA, USA.

[10] United Nations University Institute for Water, Environment and Health (UNU-INWEH); Ontario, Canada.

[11] Institute of Environmental Engineering, ETH Zurich; Zurich, Switzerland.

[12] National Cryosphere Desert Data Center, Northwest Institute of Eco-Environment and Resources, Chinese Academy of Sciences; Lanzhou, China.

[13] College of Urban and Environmental Sciences, Peking University; Beijing, China.

[14] School of Urban Planning and Design, Peking University Shenzhen Graduate School; Shenzhen, China.

[15] School of Geosciences and Info-Physics, Central South University; Changsha, China.

[16] State Key Laboratory of Earth Surface Processes and Disaster Risk Reduction, Faculty of Geographical Science, Beijing Normal University; Beijing, China.

[17] Ministry of Education Key Laboratory for Earth System Modeling, Department of Earth System Science, Institute for Global Change Studies, Tsinghua University; Beijing, China.

[18] Northwest Institute of Eco-Environment and Resources, Chinese Academy of Sciences; Lanzhou, China.

[19] State Key Laboratory of Precision Geodesy, Innovation Academy for Precision Measurement Science and Technology, Chinese Academy of Sciences; Wuhan, China.

[20] Planetary Science Institute; Tucson, AZ, USA.

[21] School of Engineering, University of Edinburgh; Edinburgh, UK.

[22] St Edmund Hall, University of Oxford; Oxford, UK.

[23] Department of Earth System Science, University of California; Irvine, CA, USA.

[24] Centre for Hydrology, University of Saskatchewan; Canmore, AB, Canada.

[25] China Aero Geophysical Survey and Remote Sensing Center for Natural Resources; Beijing, China.

[26] Environmental Quality and Safety for Alpine Regions, State Key Laboratory of Tibetan Plateau Earth System, Environment and Resources (TPESER), Institute of Tibetan Plateau Research, Chinese Academy of Sciences; Beijing, China.

[27] International Centre for Integrated Mountain Development; Kathmandu, Nepal.

[28] China Siwei Surveying and Mapping Technology Co., Ltd.; Beijing, China.

[29] School of Geological Engineering and Geomatics, Chang’an University; Xi’an, China.

[30] School of Computer Science and Artificial Intelligence, Lanzhou University of Technology; Lanzhou, China.

[31] State Key Laboratory of Tibetan Plateau Earth System, Environment and Resources (TPESER), Institute of Tibetan Plateau Research, Chinese Academy of Sciences; Beijing, China.

[32] Key Laboratory of Eco-Environment and Population Health of Xizang Autonomous Region, School of Ecology and Environment, Xizang University; Lhasa, China.

[33] International Research Center of Big Data for Sustainable Development Goals, State Key Laboratory of Remote Sensing and Digital Earth, Aerospace Information Research Institute, Chinese Academy of Sciences; Beijing, China.

[34] School of Control Science and Engineering, Shandong University; Jinan, China.

[35] Department of Fluid Machinery and Engineering, School of Energy and Power Engineering, Xi’an Jiaotong University; Xi’an, China.

[36] School of Earth Sciences and Resources, China University of Geosciences (Beijing); Beijing, China.

[37] Institute of Mountain Hazards and Environment, Chinese Academy of Sciences; Chengdu, China.

[38] Alpine Paleoecology and Human Adaptation Group, State Key Laboratory of Tibetan Plateau Earth System, Environment and Resources (TPESER), Institute of Tibetan Plateau Research, Chinese Academy of Sciences; Beijing, China.

*Corresponding author. Email: xinli@itpcas.ac.cn

†These authors contributed equally to this work.

**Abstract:** On 26 August 2026 a rock–ice avalanche crossed the China–Nepal border and reached valley settlements within minutes, killing nearly 1,500 people and leaving more than 5,000 missing. Reconstructions resolve such cascades but not whether anyone could still act. Coupling hydrodynamic and agent-based models on one clock, we test whether escape fitted inside the time available for each of 8,354 exposed residents. Along the Gyirong–Rasuwagadhi corridor, 48% did not complete evacuation, most lacking a complete route. With route guidance and warnings issued four minutes into the simulation, completion rose from 52% to 63%; beyond 50 km, earlier warnings added nothing. Across six further Himalayan corridors the binding constraint varies along each valley: severed routes, late warnings and absent guidance each prove decisive in different reaches.

# INTRODUCTION

On 26 August 2026, a high-mountain slope above the China–Nepal border failed before an effective warning could reach the valleys below, triggering a cascading disaster. A rock–ice avalanche detached near Langtang Lirung, entrained water and sediment as it descended, and amplified into a debris flow and flood that swept down the Bhote Koshi and Trishuli river valleys. Within tens of minutes the flow overran the Chinese upstream valley and border port at Gyirong Port, crossed Rasuwagadhi into Nepal, and swept through downstream Bhote Koshi–Trishuli settlements including Syabrubesi (also written Syabru Besi) and Betrawati, destroying roads, bridges, buildings and livelihoods and leaving thousands dead or missing across both jurisdictions (*1, 2*). Because Gyirong denotes the Chinese upstream valley and port whereas Rasuwagadhi and the Bhote Koshi–Trishuli valley denote the adjoining Nepali crossing and downstream river corridor, we refer to this transboundary domain neutrally as the Gyirong–Rasuwagadhi corridor. Rare among minute-scale Himalayan disasters, the event also left a time-resolved observational chain—spanning pre- and post-failure imagery, seismic inversions, gauge outages, SMS dispatch logs, post-event field reconnaissance and school evacuation accounts—along a low-redundancy transboundary road valley.

In the weeks that followed, scientific teams moved quickly. Satellite imagery, seismic records and field surveys mapped the source, the inundation and the damage (*3*), and numerical models reconstructed how the flood propagated. Seismic and multi-sensor analyses of other large landslides and cryosphere-triggered rockslide–water cascades have also constrained their dynamics (*4, 5*). These reconstructions were necessary, but—amid growing human settlement inside flood-prone zones globally (*6*)—they did not answer the questions that mattered most for action: what elements at risk—people, buildings and transport links—were exposed, and what proportion of exposed residents could exit the hazard footprint in time? Did the warning arrive while evacuation was still possible, and how many more lives would earlier warnings or faster action have saved? Reconstructing the physical hazard is distinct from evaluating the decisions and actions that protect people (*7*).

Addressing urgent calls after the disaster (*1*), we evaluate physical cascade propagation alongside warning delivery, route usability and the feasibility of protective action.

The physical setting is becoming more dangerous across High Mountain Asia’s heavily relied-upon water towers (*8*). Glacier retreat (*9–11*)—including underestimated subaqueous mass loss at Himalayan lake-terminating glaciers (*12*)—and the degradation of ice-rich permafrost are destabilising steep rock walls above high-mountain valleys (*13, 14*), and large rock–ice avalanches can transform into far-travelling debris flows and floods rather than ending at the slope toe (*15–17*). Because each process can trigger the next, these events are cascades: their impact is governed less by any single hazard than by the interactions among them (*18–20*), and cascading land-surface hazards are increasingly recognised as a nexus within the Earth system (*21*). Recurrent Himalayan cascades—including the 4 October 2023 South Lhonak glacial-lake flood in Sikkim (*22*) and projected multi-fold increases in transboundary Third Pole outburst-flood risk (*23*)—underscore this regional hazard; as warming and wetting substantially increase alpine fluvial sediment supply (*24*), saturated channel-bed deposits enable basal pore-pressure feedbacks documented in large-scale flume experiments to further amplify flow momentum (*25*).

Early-warning and evacuation research offers tools for acting under such time pressure (*26, 27*). People-centred warning systems aim to detect hazards and deliver actionable information (*28,*

*29*), and evacuation models, developed since the 1970s and now used for building fires, wildfires, hurricanes and tsunamis, predict how people move toward safety. GIS-based studies also assess community evacuation vulnerability (*30*). The microscopic social-force model describes pedestrian motion as the sum of a desired-walking force and the repulsion from other people and obstacles (*31*), and it reproduces the clogging and escape panic seen at bottlenecks (*32*); discrete cellular-automaton models give an efficient, rule-based alternative (*33*). Behavioural studies describe how risk perceptions and efficacy beliefs shape protective decisions (*34, 35*), and coupled hydrodynamic–agent models compare warning times and evacuation strategies for floods (*36, 37*). Although people-centred and impact-based warning frameworks aim to guide protective action (*28, 38, 39*), three gaps remain for minute-scale mountain hazard cascades. Because millions of mountain residents live within tens of kilometres of unstable cryospheric sources (*40*), the timescales are minutes rather than hours, leaving little room for the assumptions of regional evacuation models. Flood arrival, warning delivery, route usability and individual movement are usually modelled separately, even though protection depends on all of them together. And network analyses show that flooding can disrupt access to rescue and services beyond directly inundated roads and bridges (*41–44*), but these functional losses are rarely counted alongside the physical footprint (*1*). Studies focused solely on evacuation also miss reaches where floodwater arrives too fast for any response after slope failure—places that instead require pre-event evacuation or keeping settlements out of hazard zones. The central question is therefore what limits how many people can be protected in each reach: warning timing, route guidance, loss of key bridges, or the number of people living in the flood path (*45*).

We address these gaps using the cascading risk unit (CRU). A CRU is an action-based analytical unit that links specified hazard sources and propagation paths to the people or functions to be protected, the recipients and organisers of warnings, and the connections and destinations that the chosen action requires (Fig. 1A). Its extent is defined by these dependencies within a stated scenario and time horizon, not by the inundation or administrative boundary alone, so different actions can have different, overlapping units. This dependency-based perspective is consistent with broader treatments of cascading failures in interconnected systems (*46*). On the unit’s timeline, a protective action is possible only within a protection margin, $M = T_{\text{available}} - T_{\text{required}}$, where available time ends at hazard arrival or the loss of a required connection and required time spans preparation and movement; a positive margin means the evaluated plan meets its required deadlines, and a negative margin marks a missed deadline (Fig. 1B). Whereas conventional disaster-risk frameworks combine hazard, exposure and vulnerability statically (*47*)—understating nonlinear compound and cascading interactions (*48*)—and fire-engineering timelines compare aggregate required and available safe-egress times (*49*), the CRU embeds this time-budget test spatially across a multi-node cascade network so binding links are located rather than averaged across a valley. Because realisation further depends on timely warning receipt, preparation and unimpeded movement, $M > 0$ identifies a feasible plan rather than guaranteed evacuation.

Here we combine multi-temporal remote-sensing source screening, hydrodynamic hazard simulation and an agent-based evacuation model (ABM) to quantify the gains from earlier warnings and route guidance in numbers of people (see materials and methods and fig. S1). We first analyse the 26 August 2026 Gyirong–Rasuwagadhi corridor in detail (figs. S2 to S7 and tables S1 to S4), then extend the analysis across major China–Nepal transboundary valley corridors (figs. S8 and S9), using regional scenarios to compare different action constraints.

These corridors span major historical and planned cross-border land valleys rather than every high-mountain pass; their contrasts in source-to-settlement distance, exposed elements at risk and route connectivity provide risk-screening inputs for operational emergency preparedness and future corridor selection—evaluating warning delivery, route usability and protection time without addressing customs, diplomatic, security, economic or engineering decisions.

## RESULTS

### *Hazard footprint, arrival times and time available to act*

The 26 August 2026 rock–ice failure developed into a cascade that propagated along the valley through Gyirong Port, Rasuwagadhi and downstream Bhote Koshi–Trishuli settlements (Fig. 2A). Combining the mapped flood extent, source observations and propagation reconstruction, we estimated front arrivals at six downstream locations, from Gyirong Port or Rasuwagadhi to Devighat, between 02:59 and 04:37 UTC—7–105 min after the 02:52 UTC map reference. Population, building footprint area and structure counts were summarised in successive 5-km intervals along the same profile (Fig. 2C). Reports from Tribhuvan Trishuli Secondary School (*50, 51*) describe an upstream telephone warning, organised evacuation and redirected incoming buses while crossings remained usable (fig. S7 and table S4). Field observations and pre- and post-event satellite images show the exposure of low point bars and confluences in Bidur and Betrawati. In Bidur, ~10 m of sediment buried the lower storeys of the school after ~900 students evacuated. Erosion on the outer bend destroyed a road bridge and damaged a suspension footbridge. In Betrawati, telephone confirmation prompted a school-bus driver to take 57 children and two teachers ~180 m uphill. They disembarked seconds before the flood filled the bus. Nearby slopes offered potential pedestrian escape routes (figs. S10 to S13, sections S3 and S5.8). Together, these observations illustrate the links from detection and confirmation to warning, route availability and protective action in Fig. 2B.

We then assessed whether later flood arrival translated into more time to act in the reconstructed event of 26 August 2026 and in six regional source-specific scenarios (Fig. 3B–D and tables S5 to S9). The reconstruction used the event release estimate of $(9.39 \pm 1.24) \times 10^7$ $m^3$. Each regional comparison used a prescribed $10^8$ $m^3$ release. At each required step of a candidate route, we calculated the operational deadline minus projected clearance time, including preparation, waiting and travel. The smallest value defined the route’s protection-time margin, and each group’s best planned margin was the largest among its known, fully evaluated routes. Margins generally increased with later flood arrival. This relationship was particularly strong among Gyirong–Rasuwagadhi residents with complete candidate routes and finite planned margins (Spearman $\rho = 0.99$; Fig. 3B). Across the regional scenarios, however, margins also declined locally and became negative (Fig. 3C, D). A negative best planned margin indicated that none of the evaluated routes could meet every required deadline under the modelled conditions.

Two adjacent 500 m reaches in Riwu south illustrate this local contrast (Fig. 3E). Median flood arrival after warning receipt was 3.9 and 4.0 min in the upstream and downstream reaches, respectively. Under the same reference warning and guidance rules, median best planned margins were −11.0 and −91.3 min among the 17 people upstream and 10 people downstream, respectively. The corresponding median times from warning receipt to planned exit from the modelled footprint were 14.6 and 96.1 min, respectively. In both reaches, the median best planned margin was negative. Similar arrival times therefore coincided with a much larger time deficit downstream, where the evaluated actions required longer to complete. Across 203 adjacent occupied reach pairs screened in the event and regional source-specific scenarios, 80 met minimum sample-support criteria and three (4%, non-overlapping) showed a downstream arrival increase of 0–0.5 min alongside a margin decrease of at least 5 min (Fig. 3E and section S4.3). Along the Gyirong–Rasuwagadhi corridor, adjacent 71–72 and 72–73 km reaches had the same median arrival time of 96.2 min after warning receipt, while median planned margins decreased from +91.3 to +85.8 min. In Riwu south, adjacent 43.5–43.75 and 43.75–44 km reaches had median arrivals of 11.6 and 11.8 min, while margins fell from −8.3 to −33.2 min, whereas the Gyirong–Rasuwagadhi pair retained positive margins across both reaches.

### ***Effects of earlier warnings and route guidance on evacuation***

We coupled hydrodynamic and agent-based simulations to assess the evacuation of 8,354 exposed permanent residents along the Gyirong–Rasuwagadhi corridor (excluding transient tourists, pilgrims and non-local workers; Fig. 2). Relative to the 02:52 UTC (08:37 Nepal Standard Time) event reference, we aligned recorded warning dispatch with the model clock at 38 min 50 s (2,330 s) after model initiation (sections S2 and S4.3). Receipt followed the sampled delivery delay. Residents acted with limited route information, with evacuation constrained by individual mobility, household care needs, available transport and roads becoming impassable as the flood advanced. We defined evacuation completion as the proportion of all 8,354 exposed permanent residents who exited the simulated flood footprint before all origin and link deadlines—a footprint-clearance indicator rather than arrival at a verified safe refuge. We report fixed-parameter diagnostics separately from ensemble outcomes and sensitivity tests (figs. S14 to S20). Across 2,600 paired Monte Carlo parameter draws, an average of 4,033 residents did not complete this exit (conditional 2.5th–97.5th percentiles, 3,959–4,094), corresponding to 48.3% (47.4–49.0%) of the simulated population. Of these 4,033 non-completions, 2,329 residents (27.9% of exposed residents; 2,207 with no outward-connecting road or terrain link and 122 with outward links but no complete candidate route) lacked candidate route support prior to warning or movement, while the remaining 1,704 were constrained by route information, preparation, household care or passage deadlines (fig. S18A). In a separate sensitivity analysis of the first 64 matched draws on the archived network, mean footprint-exit completion among the 6,025 residents with candidate routes rose from 71.7% under the event-aligned baseline to 78.8% with guidance and 86.6% with earlier guided warning (fig. S21D). For the full ensemble, we used within-draw differences relative to the reference warning with limited route information to quantify the additional completions gained from earlier warnings and route guidance.

Along the Gyirong–Rasuwagadhi corridor, the benefits of earlier warnings and route guidance varied along the river. Corridor-wide mean completion increased from 51.7% with limited route information to 56.9% with guidance at the reference warning time, and to 62.6% with guidance and earlier warning (Fig. 2; section S5.2 and figs. S15C and S16D, table S10). The corresponding paired gains were 5.2 percentage points for guidance (conditional 2.5th–97.5th percentiles, 4.6–5.9) and a further 5.7 points for earlier warning with guidance fixed (5.0–6.0). With guidance unchanged, advancing publication from 38 min 50 s (2,330 s) to +4 min (240 s), a 34 min 50 s (2,090 s) benchmark aligned ahead of the 7-min port impact and 20-min Syabrubesi arrival, raised mean footprint-exit completion by 60.5 percentage points at Syabrubesi (conditional 2.5th–97.5th percentiles, 55.6–64.7) and 44.2 points at Mailung. Across occupied 5-km reaches from 50 to 100 km downstream of Gyirong Port (5,451 residents assigned by whole population cell in Fig. 2C), the two guided warning times yielded identical exit counts in every paired draw (section S5.3). The downstream margin summary reports 5,430 mapped residents beyond 50 km. Flood arrival there occurred 51.2–171.2 min after the 38 min 50 s warning, leaving route-supported residents median planned margins of +43.6 to +165.5 min (Fig. 3B), whereas 85.5% of the 1,807 non-completing residents lacked connected exit paths and the remainder faced route-information or household-care constraints. At the reference warning time, guidance produced no gain within the first 30 km but added up to 12.3 points farther downstream. At Trishuli Bazar, guidance added 6.3 points, while the tested warning advance provided no further benefit.

Across five sensitivity experiments along the Gyirong–Rasuwagadhi corridor (64 paired parameter draws per setting), corridor-wide gains from both interventions remained positive under varied destination, timing, terrain-slope and behavioural assumptions (fig. S21). Expanding required destinations to 50–150 m dry buffers outside the flood footprint lowered reference guided completion from 56.8% to 52.5–26.8% as unconnected residents rose from 27.9% to 32.8–55.0%, yet enlarged corridor-wide route-guidance gains from 5.1 to 13.0–19.6 percentage points (reaching 24.7 points at 50–100 km under a 100 m buffer; fig. S21A, B). Across six tested publication times (4, 10, 14, 23, 30 min and 38 min 50 s [2,330 s]), guided publication at 14 min, nearest the reported Syabrubesi gauge outage (~13 min 20 s model time), achieved 61.0% completion (355 more completions on average than 38 min 50 s; fig. S21C). Restricting walkable off-road terrain slopes on the re-optimised walking graph from the 35° emergency upper limit (27.9% origin or route support failure; 57.8% reference guided completion) to 30°, 25° and 20°—spanning general-population walking thresholds (20°–25°)—increased support failures to 32.5%, 37.6% and 44.0% and lowered guided completion to 54.5%, 52.1% and 47.2%, whereas relaxing access-snap tolerances to 150 m at ≤35° yielded 27.5% support failures and 58.1% guided completion, with paired guidance (+3.2 to +4.6 points) and earlier-warning gains (+3.5 to +4.9 points) remaining positive throughout (fig. S21D; upper-bound counterfactuals adding steep hillside stairways and upslope building exits are shown in fig. S22 and section S5.9). Paired gains were positive in every draw across route-familiarity (0.20–0.80), preparation-delay (2–10 min) and arrival-scaling (0.7–1.3×) perturbations, and remained positive when bottleneck speeds were set to 60% and 40% of their reference values (fig. S21E, F).

To test whether a crossing could limit evacuation before residents’ own locations became impassable, we closed individual bridges while holding the other conditions fixed (fig. S23). Of 15 separately tested bridge segments along the Gyirong–Rasuwagadhi corridor, six reduced completion by 1–16 residents per test. In the test of bridge 4, closure 70 s after warning publication reduced completion from 4,778 to 4,762 residents. The affected residents’ starting locations still had 24.5 min before their modelled passage deadlines. Because closure 70 s after publication represents early approach damage within the 120 s plan-reconsideration window—allowing some groups to switch plans—and omits traffic queues, these counts provide a conservative lower bound on crossing-driven losses at critical cascade junctions. Loss of a required crossing can remove an otherwise feasible evacuation opportunity before the deadline at the residents’ starting location.

### ***Corridor selection, hazard-screening funnel and regional outcomes***

To examine how cascade constraints vary across prospective transboundary land links, we extended the workflow from the Gyirong–Rasuwagadhi event corridor to the remaining study basins along the China–Nepal border (Fig. 3 and fig. S9). These basins encompass major historical and planned cross-border road valleys—Purang–Hilsa, Lizi–Korala, Zhangmu–Kodari,

Riwu (analysed separately as northern and southern corridors) and Chentang–Kimathanka, plus an auxiliary Rongxia/Neilu valley test—rather than every high-mountain pass outside the hydrodynamic-DEM coverage. If cross-border transport or border ports are restored or expanded, candidate alignments would traverse these valleys; our scenarios ask how hazard propagation and route connectivity constrain protection time if a corridor is used, rather than predicting whether ports will open.

Across all study basins, multi-temporal screening narrowed 745 unique spatial cores (1,490 dated reviews) to 57 candidate source polygons meeting morphological criteria (M-C): ten in the Gyirong–Rasuwagadhi basin and 47 unique regional polygons (50 basin memberships: 19 in Purang–Hilsa, one in Lizi–Korala, four in Zhangmu–Kodari, two each in Riwu north and Riwu south, 22 in Chentang–Kimathanka and zero in Rongxia; Fig. 3A, C). Across the six $10^8$ $m^3$ scenarios selected for Fig. 3, the exposed population ranged from 134 to 1,678 permanent residents per corridor. The full register includes 12 source-specific scenarios, nine with exposed residents (table S9). Exposure in Purang–Hilsa was 171 under parameter set L01 and zero under K10. Both $2 \times 10^5$ $m^3$ tests in Rongxia had zero exposure. Yet only four regional corridors retained any residents with complete candidate routes and finite planned margins at +4 min (Purang–Hilsa 131/171, Zhangmu–Kodari 605/822, Riwu north 129/134 and Riwu south 726/1,678; Fig. 3D). Zero complete plans in Lizi–Korala (0/279) and Chentang–Kimathanka (0/725) reflect sub-warning flood arrival that severs exit links before +4 min warning receipt—indicating acute near-source risk rather than absence of hazard, and establishing the baseline exposure structure for CRU intervention tests.

Each regional corridor exhibited a distinct CRU risk signature across 2,600 paired parameter draws under the $10^8$ $m^3$ source-specific scenarios, where publication at $t = 0$ and −6 min advances the +4-min reference by 4 and 10 min (−6 min assuming pre-initiation information; Fig. 3F). Advancing guided warning by 4 min produced gains ≤2.7 percentage points in four of the six corridors—Chentang–Kimathanka (0.0 points), Lizi–Korala (+0.13 points), Zhangmu–Kodari (+0.42 points) and Riwu south (+2.7 points)—and substantial gains in only two: Riwu north, where a compact settlement cluster sits near the 4–10 min arrival threshold (0.8% to 27.7% at 0 min and 87.8% at −6 min; +26.9 and +87.0 points; 2.5th–97.5th percentiles at −6 min, 72.4–95.5), and Purang–Hilsa, where longer tributary transit allows warning advances to shift completion from 14.4% to 50.0% and 82.7% (+35.6 and +68.3 points; 58.5–72.5 at −6 min).

Route guidance and longitudinal corridor structure further differentiated the remaining basins (Fig. 3F). In Zhangmu–Kodari (822 exposed residents in a steep multi-branch border gorge), route guidance was the dominant lever (+14.7, +14.8 and +15.0 points at +4, 0 and −6 min, lifting completion from 58.2% to 72.9–73.6%), whereas in the separate 100-million-$m^3$ volume-series profile (121 residents) valley-floor severance kept completion at 0–0.9% across both reaches even at −6 min (80.2% of mapped residents in the unimproved farther reach; fig. S17C). Riwu south (1,678 residents) showed a bifurcated profile: corridor-wide guidance added +4.7 to +7.0 points (completion 22.5–30.0%), and in the companion volume series −6-min guided warning raised downstream completion (15.6–21.3% at 25–40 km) while leaving nearer reaches (10–20 km, 65.2% of profile-assigned residents) at 0% (fig. S17E). Advancing warnings also amplified guidance gains in Riwu north (0 to +1.4 and +9.5 points) and Purang–Hilsa (+0.15 to +1.4 and +4.9 points).

Near-source corridors remained severely constrained even under pre-initiation action (Fig. 3C, F). In Lizi–Korala (279 residents downstream of a single close M-C source), post-initiation completion stayed at 0.0–0.1% and only pre-initiation warning at −6 min unlocked partial exit (20.9%, 5.4–44.8%; guidance +0.82 points). In Chentang–Kimathanka (725 residents beneath 22 high-relief M-C source memberships), immediate valley-floor impingement held completion below 0.01% across all tested warnings and guidance (Fig. 3F and fig. S17F).

Companion seven-volume sensitivity runs (1–100 million $m^3$; figs. S15–S17 and table S11) confirm that intervention ceilings shift systematically with release magnitude and source distance. In the 100-million-$m^3$ subset, we compared the 5–10-km reaches measured from each main pathway’s upstream endpoint. Completion under the −6-min guided warning ranged from approximately 0 to 28.7% among populated catchments (fig. S17). Warning and guidance priorities therefore need to reflect local conditions, while alternative action plans are needed where the tested measures leave completion low.

## DISCUSSION

Earlier warnings improve protection when the additional time allows people to complete actions that would otherwise miss their deadlines. Along the Gyirong–Rasuwagadhi corridor, bringing forward warning publication by 34 min 50 s, with route guidance unchanged, increased mean evacuation completion by 60.5 percentage points at Syabrubesi and 44.2 points at Mailung, but added zero footprint-exit gain beyond 50 km downstream of the port, where flood arrival 51.2–171.2 min after the 38 min 50 s warning already left route-supported residents +43.6 to +165.5 min of planned margin and 85.5% of remaining non-completions lacked exit connectivity—shifting the binding constraint from warning timing to route connectivity, information and household care (Fig. 2 and Fig. 3B; when safe destinations had to lie 50–150 m outside the footprint, earlier warning added 0.2–2.8 points at 50–100 km, fig. S21B). In the regional scenarios, warning advances of 4 and 10 min (to $t = 0$ and −6 min) gained ≤2.7 percentage points at 0 min across four of six corridors while adding 35.6–68.3 points in Purang–Hilsa and 26.9–87.0 points in Riwu north, unlocking 20.9 points only at −6 min in Lizi–Korala and $<0.01$ points in Chentang–Kimathanka (Fig. 3F). Protection ceilings are therefore set by reach-specific action requirements rather than warning lead time alone, consistent with calls to consider who receives a warning and when, alongside hazard detection (*52, 53*).

Later flood arrival does not necessarily provide more time for protection, because the required action may also take longer. In Riwu south, two adjacent reaches had median flood arrivals 3.9 and 4.0 min after warning receipt, yet their median best planned protection-time margins were −11.0 and −91.3 min (Fig. 3E). Preparation, waiting and travel must therefore be considered alongside the deadlines imposed by hazard arrival and the loss of required connections. A route is feasible only if every required step meets its deadline, and its margin is set by the most restrictive step. The single-bridge tests isolate this dependence on connections: closure reduced completion for some residents before their starting locations reached their own passage deadlines (fig. S23), identifying critical cascade junctions where the evaluated plans leave insufficient time and where changes in preparation, route choice or destination need to be considered.

Route guidance can increase evacuation completion within an existing warning window. At the reference warning time along the Gyirong–Rasuwagadhi corridor, guidance produced no gain within the first 30 km but increased completion by up to 12.3 percentage points farther downstream. At Trishuli Bazar, it increased completion by 6.3 points, whereas the tested warning advance provided no additional benefit (Fig. 2). Similarly, in Zhangmu–Kodari’s L01 source scenario, route guidance added 14.7–15.0 percentage points across warning times whereas 4–10 min warning advances added only 0.42–0.71 points (Fig. 3F). Route information can therefore constrain protective action even where earlier warning offers little further gain, while warning advances and guidance reinforced one another in Riwu north, Purang–Hilsa and downstream Riwu south (Fig. 3F and fig. S17). Their joint effects therefore need to be assessed locally. In practice, guidance should identify a suitable destination and usable crossings, with instructions that account for mobility and care needs. This focus on the feasibility of the recommended action complements research on protective decisions (*34*).

Swiss cases illustrate how monitoring and organised action can address these constraints at different stages of a cascade. At Blatten, approximately 300 residents were evacuated on 19 May 2025, nine days before the 28 May rock–ice collapse buried much of the village (*54*). This sequence shows how action during the period of growing instability can precede the short window available once rapid propagation begins. At Bondo, alarm-controlled traffic lights stopped traffic at Bondo, Promontogno and Spino during the 23 August 2017 cascade, and 147 Bondo residents were immediately evacuated from threatened areas (*55*). Here, detection was linked to specific actions at places on the affected network. Read alongside our simulations, these cases support evaluating warning systems through the actions they enable: who receives the warning, which route they can use and whether they can complete the action before the relevant connection becomes unavailable.

These Swiss cases provide a practical basis for evaluating earlier warning and organised action (section S6 and table S12). Specifically, Bondo’s post-release detection and minute-scale traffic-control cascade parallels post-initiation warning (+4 min), whereas Blatten’s nine-day precautionary evacuation parallels pre-initiation action before collapse; unlike these single-canton Swiss systems, however, the Gyirong–Rasuwagadhi corridor spans two national jurisdictions. We quantified this opportunity along the Gyirong–Rasuwagadhi corridor by advancing warning publication from 38 min 50 s to 4 min after model initiation while holding route guidance fixed. This 34 min 50 s advance represents a post-initiation benchmark aligned ahead of the 7-min port arrival, requiring automated detection, rapid assessment and pre-agreed cross-border release protocols within 4 min. The regional −6-min scenario assumes actionable source information before model initiation. Along the Gyirong–Rasuwagadhi corridor, guided publication at 14 min, nearest the reported Syabrubesi gauge outage, retained about three-quarters of the modelled early-warning gain (355 additional completions; fig. S21C), connecting source and channel monitoring to where earlier warnings can improve evacuation completion (*26, 45*).

The regional results also identify places where the tested measures leave protection needs largely unmet. Even under −6-min guided warnings, completion stayed below 0.01% in Chentang–Kimathanka, reached only 20.9% in Lizi–Korala’s source-specific ensemble (28.7% in the companion volume-series reach profile), and remained at 0% across near-source reaches of Riwu south (10–20 km; 65.2% of profile-assigned residents) and 0–0.9% in the 100-million-$m^3$ volume-series profile for Zhangmu–Kodari (Fig. 3F and fig. S17). Where minute-scale warnings and route guidance cannot close the protection deficit—a challenge compounded by rapid settlement expansion onto hazardous valley floors and flood zones (*56*)—risk management must shift from evacuation speed alone to structural exposure reduction, combining hazard-zone avoidance in land-use planning, seasonal or precursor-triggered entry restrictions, temporary relocation during periods of detected instability (as at Blatten), and nearby elevated refuges reachable within minutes. Field evidence from Bidur and Betrawati highlights three low-cost complements (figs. S10 to S13): avoiding construction on inner-meander point bars (where the buried Bidur school stood) and tributary fans; pairing automated alerts with local telephone confirmation so warnings trigger immediate departure rather than disbelief; and, where river-parallel roads or >35° gorge walls block escape (leaving 27.9%–44.0% of Gyirong–Rasuwagadhi residents with origin or route support failures across 35°–20° terrain thresholds; fig. S21D), adding upslope building exits, cleared hillside stairways (20–50 m vertical ascent in ~1–2 min of climbing or ~5 min total response for able-bodied residents) (*57, 58*) and simple high-ground rain shelters. In upper-bound counterfactual tests along the Gyirong–Rasuwagadhi corridor, steep 35°–60° hillside stairways alone raised reference guided completion modestly from 57.8% to 60.3% because riverside structures blocked access to the slope toe, whereas combining stairways with 90–120 m upslope exits and idealised obstacle clearance raised completion to 65.6–65.7% at the reference warning time. With 120-m exits, 65.7% completed evacuation and 34.3% did not, including 1,773 residents isolated in gorge dead-ends. With the same exits and a warning at +4 min, completion reached 68.9% (fig. S22 and section S5.9). These tests indicate that local egress improvements complement but cannot replace earlier warnings, pre-event relocation and accessible refuges for mobility-impaired people and caregivers. Substantially reducing permanent residential, commercial and critical-facility exposure is especially urgent on low-terrace debris fans and inner-gorge bottlenecks in Chentang–Kimathanka, Lizi–Korala, near-source Riwu south (10–20 km), and the confined port reaches of Gyirong Port–Rasuwagadhi and Zhangmu–Kodari, although terrain scarcity and border livelihoods bound relocation feasibility.

Several scope conditions frame our findings. Although paired gains along the Gyirong–Rasuwagadhi corridor remained positive across destination buffers, 20°–35° walkable-slope thresholds, behavioural priors and bottleneck slowdowns (fig. S21), regional sensitivity experiments across seven release volumes (1–100 million $m^3$) and hydraulic parameter sets (K10 versus L01) show that absolute exposed populations and completion rates depend strongly on source configuration and release magnitude, whereas the qualitative shift of binding constraints from warning timing to route connectivity and information remains consistent across corridors (figs. S14–S17 and tables S9 and S11). Baseline movement graphs also rely on mapped OpenStreetMap ways and 30 m DEM surfaces without surveyed informal footpaths, engineered hillside stairways or vertical refuge structures. The upper-bound counterfactuals tested hillside stairways, upslope building exits and obstacle clearance (fig. S22 and section S5.9). Crucially, our synthetic cohorts represent permanent residents only and omit tourists, seasonal pilgrims (along the Purang–Hilsa and Gyirong–Rasuwagadhi routes), cross-border traders, commercial drivers, and hydropower and tunnel workers (a recurrent vulnerability in Himalayan cascades, as in the 2021 Chamoli disaster (*16*))—groups prominent in the August 2026 missing-person reports (section S2). Omitting non-local cohorts underestimates warning-delivery and language barriers, unfamiliarity with local escape paths, and vehicle or pedestrian congestion at port bottlenecks during peak trade and pilgrimage seasons, so our completion estimates characterise permanent-resident baselines only. Because the model also assumes accurate cell-level deadline maps, extrapolates vehicle ownership from Gosaikunda ward 2 and omits dynamic traffic queues, coupling AI-integrated multi-sensor source detection and impact-based early warning (*59*) and institutional release latencies with dynamic road closures, queuing and age- or mobility-disaggregated outcomes is a priority for future work.

A further limitation concerns the definition of evacuation completion. Footprint-exit completion measures clearance of the simulated flood boundary rather than arrival at sheltered higher ground, a distinction quantified with our 50–150 m dry-ground buffers (fig. S21A, B). Although the simulated 4,033 non-completing permanent residents are not a direct counterpart to official event tallies (1,455 deaths, 5,285 missing and 13,795 rescued reported by Nepal’s national disaster authority on 5 October 2026), differing spatial bounds, transient-visitor exposure and outcome definitions preclude treating casualty or missing counts as direct model validation (section S2, Missing persons and search and rescue).

These findings have practical implications for warning and evacuation planning in regions exposed to cascading hazards from cryosphere instability. CRUs provide a common basis for assessing early-warning systems through the protective actions they enable, consistent with people-centred warning and evacuation planning (*28, 29*). By linking upstream hazard sources to warning recipients, organisers, routes and destinations, they connect the assessment of instability to the actions required downstream. For transboundary corridors, this can help identify which communities need earlier warnings, where route guidance can make better use of the available time, and which crossings and destinations the recommended actions require. At an operational level, candidate technical protocols amenable to CRU stress-testing include shared monitoring of upstream glacier and lake sources with pre-agreed notification thresholds, multilingual cellular-broadcast and roaming warning delivery to designated local organisers, and joint exercises for bridge-closure and lateral-escape procedures. Across transboundary valleys, these diagnostics provide scientific risk-screening inputs for operational emergency preparedness and comparative corridor selection—identifying where to prioritize earlier warning, route guidance or exposure reduction—but they evaluate only warning delivery, route availability and protection time. They do not assess customs, diplomatic, security, economic or engineering feasibility and do not constitute a policy basis or endorsement for reopening transboundary ports.

## References and Notes

1. C. Huggel, S. K. Allen, E. Mark, D. H. Shugar, J. Steiner, K. Upadhyay, Nepal’s disaster is an urgent wake-up call. *Nature* **658**, 868–871 (2026). https://doi.org/10.1038/d41586-026-03314-6.

2. L. Guo, J. Xu, Y. Wang, Y. Hu, F. Peng, Y. Sun, J. Dian, D. Jiang, X. Li, T. Che, F. Chen, Y. Qi, Z. Cao, J. Li, M. Feng, B. Zhang, F. Chen, X. Li, Progressive entrainment transformed a high-elevation ice–rock avalanche in Nepal into the 26 August debris flow in Gyirong, Xizang (in Chinese). *Chin. Sci. Bull.* **2026**. https://doi.org/10.1360/CSB-2026-1255.

3. R. Li, When a high-mountain slope failure cascades downstream: physical footprint and evolving exposure of the 2026 Gyirong mixed rock-ice cascade. Preprint at https://arxiv.org/abs/2609.04563v2 (2026).

4. G. Ekström, C. P. Stark, Simple scaling of catastrophic landslide dynamics. *Science* **339**, 1416–1419 (2013).

5. K. Svennevig, S. P. Hicks, T. Forbriger, T. Lecocq, R. Widmer-Schnidrig, A. Mangeney, C. Hibert, N. J. Korsgaard, A. Lucas, C. Satriano, R. E. Anthony, A. Mordret, S. Schippkus, S. Rysgaard, W. Boone, S. J. Gibbons, K. L. Cook, S. Glimsdal, F. Løvholt, K. Van Noten, J. D. Assink, A. Marboeuf, A. Lomax, K. Vanneste, T. Taira, M. Spagnolo, R. De Plaen, P. Koelemeijer, C. Ebeling, A. Cannata, W. D. Harcourt, D. G. Cornwell, C. Caudron, P. Poli, P. Bernard, E. Larose, E. Stutzmann, P. H. Voss, B. Lund, F. Cannavo, M. J. Castro-Díaz, E. Chaves, T. Dahl-Jensen, N. De Pinho Dias, A. Déprez, R. Develter, D. Dreger, L. G. Evers, E. D. Fernández-Nieto, A. M. G. Ferreira, G. Funning, A.-A. Gabriel, M. Hendrickx, A. L. Kafka, M. Keiding, J. Kerby, S. A. Khan, A. K. Dideriksen, O. D. Lamb, T. B. Larsen, B. Lipovsky, I. Magdalena, J.-P. Malet, M. Myrup, L. Rivera, E. Ruiz-Castillo, S. Wetter, B. Wirtz, A rockslide-generated tsunami in a Greenland fjord rang Earth for 9 days. *Science* **385**, 1196–1205 (2024). https://doi.org/10.1126/science.adm9247.

6. B. Tellman, J. A. Sullivan, C. Kuhn, A. J. Kettner, C. S. Doyle, G. R. Brakenridge, T. A. Erickson, D. A. Slayback, Satellite imaging reveals increased proportion of population exposed to floods. *Nature* **596**, 80–86 (2021). https://doi.org/10.1038/s41586-021-03695-w.

7. H. Kreibich, A. F. Van Loon, K. Schröter, P. J. Ward, M. Mazzoleni, N. Sairam, G. W. Abeshu, S. Agafonova, A. AghaKouchak, H. Aksoy, C. Alvarez-Garreton, B. Aznar, L. Balkhi, M. H. Barendrecht, S. Biancamaria, L. Bos-Burgering, C. Bradley, Y. Budiyono, W. Buytaert, L. Capewell, H. Carlson, Y. Cavus, A. Couasnon, G. Coxon, I. Daliakopoulos, M. C. de Ruiter, C. Delus, M. Erfurt, G. Esposito, D. François, F. Frappart, J. Freer, N. Frolova, A. K. Gain, M. Grillakis, J. O. Grima, D. A. Guzmán, L. S. Huning, M. Ionita, M. Kharlamov, D. N. Khoi, N. Kieboom, M. Kireeva, A. Koutroulis, W. Lavado-Casimiro, H.-Y. Li, M. C. LLasat, D. Macdonald, J. Mård, H. Mathew-Richards, A. McKenzie, A. Mejia, E. M. Mendiondo, M. Mens, S. Mobini, G. S. Mohor, V. Nagavciuc, T. Ngo-Duc, T. Thao Nguyen Huynh, P. T. T. Nhi, O. Petrucci, H. Q. Nguyen, P. Quintana-Seguí, S. Razavi, E. Ridolfi, J. Riegel, M. S. Sadik, E. Savelli, A. Sazonov, S. Sharma, J. Sörensen, F. A. Arguello Souza, K. Stahl, M. Steinhausen, M. Stoelzle, W. Szalińska, Q. Tang, F. Tian, T. Tokarczyk, C. Tovar, T. V. T. Tran, M. H. J. Van Huijgevoort, M. T. H. van Vliet, S. Vorogushyn, T. Wagener, Y. Wang, D. E. Wendt, E. Wickham, L. Yang, M. Zambrano-Bigiarini, G. Blöschl, G. Di Baldassarre, The challenge of unprecedented floods and

droughts in risk management. *Nature* **608**, 80–86 (2022). https://doi.org/10.1038/s41586-022-04917-5.

8. W. W. Immerzeel, A. F. Lutz, M. Andrade, A. Bahl, H. Biemans, T. Bolch, S. Hyde, S. Brumby, B. J. Davies, A. C. Elmore, A. Emmer, M. Feng, A. Fernández, U. Haritashya, J. S. Kargel, M. Koppes, P. D. A. Kraaijenbrink, A. V. Kulkarni, P. A. Mayewski, S. Nepal, P. Pacheco, T. H. Painter, F. Pellicciotti, H. Rajaram, S. Rupper, A. Sinisalo, A. B. Shrestha, D. Viviroli, Y. Wada, C. Xiao, T. Yao, J. E. M. Baillie, Importance and vulnerability of the world’s water towers. *Nature* **577**, 364–369 (2020). https://doi.org/10.1038/s41586-019-1822-y.

9. F. Brun, E. Berthier, P. Wagnon, A. Kääb, D. Treichler, A spatially resolved estimate of High Mountain Asia glacier mass balances from 2000 to 2016. *Nat. Geosci.* **10**, 668–673 (2017).

10. J. M. Maurer, J. M. Schaefer, S. Rupper, A. Corley, Acceleration of ice loss across the Himalayas over the past 40 years. *Sci. Adv.* **5**, eaav7266 (2019).

11. R. Hugonnet, R. McNabb, E. Berthier, B. Menounos, C. Nuth, L. Girod, D. Farinotti, M. Huss, I. Dussaillant, F. Brun, A. Kääb, Accelerated global glacier mass loss in the early twenty-first century. *Nature* **592**, 726–731 (2021). https://doi.org/10.1038/s41586-021-03436-z.

12. G. Zhang, T. Bolch, T. Yao, D. R. Rounce, W. Chen, G. Veh, O. King, S. K. Allen, M. Wang, W. Wang, Underestimated mass loss from lake-terminating glaciers in the Greater Himalaya. *Nat. Geosci.* **16**, 333–338 (2023). https://doi.org/10.1038/s41561-023-01150-1.

13. S. Gruber, W. Haeberli, Permafrost in steep bedrock slopes and its temperature-related destabilization following climate change. *J. Geophys. Res. Earth Surf.* **112**, F02S18 (2007).

14. M. Krautblatter, D. Funk, F. K. Günzel, Why permafrost rocks become unstable: a rock–ice-mechanical model in time and space. *Earth Surf. Process. Landf.* **38**, 876–887 (2013).

15. A. Kääb, S. Leinss, A. Gilbert, Y. Bühler, S. Gascoin, S. G. Evans, P. Bartelt, E. Berthier, F. Brun, W.-A. Chao, D. Farinotti, F. Gimbert, W. Guo, C. Huggel, J. S. Kargel, G. J. Leonard, L. Tian, D. Treichler, T. Yao, Massive collapse of two glaciers in western Tibet in 2016 after surge-like instability. *Nat. Geosci.* **11**, 114–120 (2018). https://doi.org/10.1038/s41561-017-0039-7.

16. D. H. Shugar, M. Jacquemart, D. Shean, S. Bhushan, K. Upadhyay, A. Sattar, W. Schwanghart, S. McBride, M. Van Wyk de Vries, M. Mergili, A. Emmer, C. Deschamps-Berger, M. McDonnell, R. Bhambri, S. Allen, E. Berthier, J. L. Carrivick, J. J. Clague, M. Dokukin, S. A. Dunning, H. Frey, S. Gascoin, U. K. Haritashya, C. Huggel, A. Kääb, J. S. Kargel, J. L. Kavanaugh, P. Lacroix, D. Petley, S. Rupper, M. F. Azam, S. J. Cook, A. P. Dimri, M. Eriksson, D. Farinotti, J. Fiddes, K. R. Gnyawali, S. Harrison, M. Jha, M. Koppes, A. Kumar, S. Leinss, U. Majeed, S. Mal, A. Muhuri, J. Noetzli, F. Paul, I. Rashid, K. Sain, J. Steiner, F. Ugalde, C. S. Watson, M. J. Westoby, A massive rock and ice avalanche caused the 2021 disaster at Chamoli, Indian Himalaya. *Science* **373**, 300–306 (2021). https://doi.org/10.1126/science.abh4455.

17. P. Mani, S. Allen, S. G. Evans, J. S. Kargel, M. Mergili, D. Petrakov, M. Stoffel, Geomorphic process chains in high-mountain regions – a review and classification approach for natural hazards assessment. *Rev. Geophys.* **61**, e2022RG000791 (2023). https://doi.org/10.1029/2022RG000791.

18. J. C. Gill, B. D. Malamud, Hazard interactions and interaction networks (cascades) within multi-hazard methodologies. *Earth Syst. Dynam.* **7**, 659–679 (2016).

19. G. Pescaroli, D. Alexander, Understanding compound, interconnected, interacting, and cascading risks: a holistic framework. *Risk Anal.* **38**, 2245–2257 (2018).

20. C. Raymond, R. M. Horton, J. Zscheischler, O. Martius, A. AghaKouchak, J. Balch, S. G. Bowen, S. J. Camargo, J. Hess, K. Kornhuber, M. Oppenheimer, A. C. Ruane, T. Wahl, K. White, Understanding and managing connected extreme events. *Nat. Clim. Change* **10**, 611–621 (2020). https://doi.org/10.1038/s41558-020-0790-4.

21. B. J. Yanites, M. K. Clark, J. J. Roering, A. J. West, D. Zekkos, J. W. Baldwin, C. Cerovski-Darriau, S. F. Gallen, D. E. Horton, E. Kirby, B. A. Leshchinsky, H. B. Mason, S. Moon, K. R. Barnhart, A. Booth, J. A. Czuba, S. McCoy, L. McGuire, A. Pfeiffer, J. Pierce, Cascading land surface hazards as a nexus in the Earth system. *Science* **388**, eadp9559 (2025). https://doi.org/10.1126/science.adp9559.

22. A. Sattar, K. L. Cook, S. K. Rai, E. Berthier, S. Allen, S. Rinzin, M. Van Wyk de Vries, W. Haeberli, P. Kushwaha, D. H. Shugar, A. Emmer, U. K. Haritashya, H. Frey, P. Rao, K. S. K. Gurudin, P. Rai, R. Rajak, F. Hossain, C. Huggel, M. Mergili, M. F. Azam, S. Gascoin, J. L. Carrivick, L. E. Bell, R. K. Ranjan, I. Rashid, A. V. Kulkarni, D. Petley, W. Schwanghart, C. S. Watson, N. Islam, M. D. Gupta, S. N. Lane, S. Y. Bhat, The Sikkim flood of October 2023: drivers, causes, and impacts of a multihazard cascade. *Science* **387**, eads2659 (2025). https://doi.org/10.1126/science.ads2659.

23. G. Zheng, S. K. Allen, A. Bao, J. A. Ballesteros-Cánovas, M. Huss, G. Zhang, J. Li, Y. Yuan, L. Jiang, T. Yu, W. Chen, M. Stoffel, Increasing risk of glacial lake outburst floods from future Third Pole deglaciation. *Nat. Clim. Change* **11**, 411–417 (2021). https://doi.org/10.1038/s41558-021-01028-3.

24. D. Li, X. Lu, I. Overeem, D. E. Walling, J. Syvitski, A. J. Kettner, B. Bookhagen, Y. Zhou, T. Zhang, Exceptional increases in fluvial sediment fluxes in a warmer and wetter High Mountain Asia. *Science* **374**, 599–603 (2021). https://doi.org/10.1126/science.abi9649.

25. R. M. Iverson, M. E. Reid, M. Logan, R. G. LaHusen, J. W. Godt, J. P. Griswold, Positive feedback and momentum growth during debris-flow entrainment of wet bed sediment. *Nat. Geosci.* **4**, 116–121 (2011). https://doi.org/10.1038/ngeo1040.

26. K. L. Cook, R. Rekapalli, M. Dietze, M. Pilz, S. Cesca, N. P. Rao, D. Srinagesh, H. Paul, M. Metz, P. Mandal, G. Suresh, F. Cotton, V. M. Tiwari, N. Hovius, Detection and potential early warning of catastrophic flow events with regional seismic networks. *Science* **374**, 87–92 (2021). https://doi.org/10.1126/science.abj1227.

27. A. Silwal, K. Dahal, Rethinking cascading high-mountain hazards and early warning in the Himalayas. *npj Nat. Hazards* **2026**. https://doi.org/10.1038/s44304-026-00292-7.

28. R. Basher, Global early warning systems for natural hazards: systematic and people-centred. *Philos. Trans. R. Soc. A* **364**, 2167–2182 (2006).

29. A. Scolobig, T. Prior, D. Schröter, J. Jörin, A. Patt, Towards people-centred approaches for effective disaster risk management: balancing rhetoric with reality. *Int. J. Disaster Risk Reduct.* **12**, 202–212 (2015).

30. T. J. Cova, R. L. Church, Modelling community evacuation vulnerability using GIS. *Int. J. Geogr. Inf. Sci.* **11**, 763–784 (1997).

31. D. Helbing, P. Molnár, Social force model for pedestrian dynamics. *Phys. Rev. E* **51**, 4282–4286 (1995).
32. D. Helbing, I. Farkas, T. Vicsek, Simulating dynamical features of escape panic. *Nature* **407**, 487–490 (2000).
33. A. Kirchner, A. Schadschneider, Simulation of evacuation processes using a bionics-inspired cellular automaton model for pedestrian dynamics. *Physica A* **312**, 260–276 (2002).
34. M. K. Lindell, R. W. Perry, The Protective Action Decision Model: theoretical modifications and additional evidence. *Risk Anal.* **32**, 616–632 (2012).
35. R. E. Morss, C. L. Cuite, J. L. Demuth, What predicts hurricane evacuation decisions? The importance of efficacy beliefs, risk perceptions, and other factors. *npj Nat. Hazards* **1**, 24 (2024).
36. R. J. Dawson, R. Peppe, M. Wang, An agent-based model for risk-based flood incident management. *Nat. Hazards* **59**, 167–189 (2011).
37. D. Lumbroso, M. Davison, R. Body, G. Petkovšek, Modelling the Brumadinho tailings dam failure, the subsequent loss of life and how it could have been reduced. *Nat. Hazards Earth Syst. Sci.* **21**, 21–37 (2021).
38. H. Najafi, P. K. Shrestha, O. Rakovec, H. Apel, S. Vorogushyn, R. Kumar, S. Thober, B. Merz, L. Samaniego, High-resolution impact-based early warning system for riverine flooding. *Nat. Commun.* **15**, 3726 (2024). https://doi.org/10.1038/s41467-024-48065-y.
39. P. M. Kam, F. Ciccone, C. M. Kropf, L. Riedel, C. Fairless, D. N. Bresch, Impact-based forecasting of tropical cyclone-related human displacement to support anticipatory action. *Nat. Commun.* **15**, 8795 (2024). https://doi.org/10.1038/s41467-024-53200-w.
40. C. Taylor, T. R. Robinson, S. Dunning, J. R. Carr, M. Westoby, Glacial lake outburst floods threaten millions globally. *Nat. Commun.* **14**, 487 (2023).
41. D. Coles, D. Yu, R. L. Wilby, D. Green, Z. Herring, Beyond ‘flood hotspots’: modelling emergency service accessibility during flooding in York, UK. *J. Hydrol.* **546**, 419–436 (2017).
42. D. Green, D. Yu, I. Pattison, R. Wilby, L. Bosher, R. Patel, P. Thompson, K. Trowell, J. Draycon, M. Halse, L. Yang, T. Ryley, City-scale accessibility of emergency responders operating during flood events. *Nat. Hazards Earth Syst. Sci.* **17**, 1–16 (2017). https://doi.org/10.5194/nhess-17-1-2017.
43. R. L. Miller, Modeling temporal accessibility of an urban road network during an extreme pluvial flood event. *Nat. Hazards Rev.* **23**, 04022032 (2022).
44. S. Dong, X. Gao, A. Mostafavi, J. Gao, Modest flooding can trigger catastrophic road network collapse due to compound failure. *Commun. Earth Environ.* **3**, 38 (2022).
45. C. Song, Start cryosphere flood warnings at the source. *Science* **394**, 602–603 (2026).
46. D. Helbing, Globally networked risks and how to respond. *Nature* **497**, 51–59 (2013).
47. W. Kron, Flood risk = hazard • values • vulnerability. *Water Int.* **30**, 58–68 (2005).
48. J. Zscheischler, S. Westra, B. J. J. M. van den Hurk, S. I. Seneviratne, P. J. Ward, A. Pitman, A. AghaKouchak, D. N. Bresch, M. Leonard, T. Wahl, X. Zhang, Future climate

risk from compound events. *Nat. Clim. Change* **8**, 469–477 (2018). https://doi.org/10.1038/s41558-018-0156-3.

49. V. Babrauskas, J. M. Fleming, B. D. Russell, RSET/ASET, a flawed concept for fire safety assessment. *Fire Mater.* **34**, 341–355 (2010).

50. Reuters. Fourteen minutes before the flood hit, a warning sent 900 students running for safety. *The Kathmandu Post* https://kathmandupost.com/national/2026/09/01/fourteen-minutes-before-the-flood-hit-a-warning-sent-900-students-running-for-safety (1 September 2026). Accessed 8 October 2026.

51. K. Kaphle, Students escaped before flood destroyed Trishuli school; 15 still await rescue. *OnlineKhabar English* https://english.onlinekhabar.com/tribhuvan-trishuli-school-flood.html (28 August 2026). Accessed 8 October 2026.

52. A. C. Tupper, C. J. Fearnley, Disaster early-warning systems can succeed — but collective action is needed. *Nature* **623**, 478–482 (2023).

53. I. G. Pechlivanidis, S. Afentoulidis, G. Di Baldassarre, F. Pappenberger, P. Salamon, S. Uhlenbrook, How personalized disaster warnings can save lives. *Nat. Hum. Behav.* **10**, 447–450 (2026). https://doi.org/10.1038/s41562-026-02405-8.

54. State of Valais. Feuille de route de l’Etat du Valais pour la reconstruction du futur Blatten. *Conseil d’Etat* https://www.vs.ch/documents/529400/41930740/1%2BRAP2025%2B08%2B29%2B-%2BFeuille%2Bde%2Broute%2BBlatten.pdf/6d12b5b7-f0d2-2981-dd83-e619580dd488?v=1.0 (3 September 2025).

55. Comune di Bregaglia. Avvenimenti. *Info Bondo* https://www.cengalo.ch/2017/avvenimenti. Accessed 15 November 2026.

56. J. Rentschler, P. Avner, M. Marconcini, R. Su, E. Strano, M. Vousdoukas, S. Hallegatte, Global evidence of rapid urban growth in flood zones since 1985. *Nature* **622**, 87–92 (2023). https://doi.org/10.1038/s41586-023-06468-9.

57. J. H. T. Lam, J. K. K. Yuen, E. W. M. Lee, R. Y. Y. Lee, Experimental study on upward movement in a high-rise building. *Saf. Sci.* **70**, 397–405 (2014).

58. J. Li, Z. Qi, Y. Li, W.-K. Chow, F. Xie, Q. Dong, Field measurements of free ascending behavior of occupants along medium-long stairway. *Appl. Sci.* **12**, 10038 (2022). https://doi.org/10.3390/app121910038.

59. M. Reichstein, V. Benson, J. Blunk, G. Camps-Valls, F. Creutzig, C. J. Fearnley, B. Han, K. Kornhuber, N. Rahaman, B. Schölkopf, J. M. Tárraga, R. Vinuesa, K. Dall, J. Denzler, D. Frank, G. Martini, N. Nganga, D. C. Maddix, K. Weldemariam, Early warning of complex climate risk with integrated artificial intelligence. *Nat. Commun.* **16**, 2564 (2025). https://doi.org/10.1038/s41467-025-57640-w.

60. Y. Hu, The result of CRU, National Tibetan Plateau Data Center (2026). https://doi.org/10.11888/HumanNat.tpdc.303711.

61. E. Berthier, 13 October 2019 Pléiades (CNES) pre-event Digital Elevation Models (DEMs) for the rock-ice avalanche source area of the August 2026 Trishuli catastrophic flood, version 1, Zenodo (2026). https://doi.org/10.5281/zenodo.22147118.

62. Bright3098, TPDC China–Nepal Disaster Risk, GitHub (2026). https://github.com/Bright3098/TPDC_China-Nepal_Disaster_Risk.

63. M. Reichstein, G. Camps-Valls, B. Stevens, M. Jung, J. Denzler, N. Carvalhais, Prabhat, Deep learning and process understanding for data-driven Earth system science. *Nature* **566**, 195–204 (2019). https://doi.org/10.1038/s41586-019-0912-1.

64. M. Hürlimann, V. Coviello, C. Bel, X. Guo, M. Berti, C. Graf, J. Hübl, S. Miyata, J. B. Smith, H.-Y. Yin, Debris-flow monitoring and warning: Review and examples. *Earth Sci. Rev.* **199**, 102981 (2019). https://doi.org/10.1016/j.earscirev.2019.102981.

65. H. Wang, D. Cheng, Y. Sun, J. Li, Z. Cao, Modeling Hydro-Ice-Thermal Dynamics in Open Channels by a Double Layer-Averaged Model. *Water Resour. Res.* **62**, e2026WR043490 (2026). https://doi.org/10.1029/2026wr043490.

66. P. Hu, Y. Lei, J. Han, Z. Cao, H. Liu, Z. He, Computationally efficient modeling of hydro-sediment-morphodynamic processes using a hybrid local time step/global maximum time step. *Adv. Water Resour.* **127**, 26–38 (2019). https://doi.org/10.1016/j.advwatres.2019.03.006.

67. R. M. Iverson, D. L. George, A depth-averaged debris-flow model that includes the effects of evolving dilatancy. I. Physical basis. *Proc. R. Soc. A* **470**, 20130819 (2014). https://doi.org/10.1098/rspa.2013.0819.

68. D. L. George, R. M. Iverson, A depth-averaged debris-flow model that includes the effects of evolving dilatancy. II. Numerical predictions and experimental tests. *Proc. R. Soc. A* **470**, 20130820 (2014). https://doi.org/10.1098/rspa.2013.0820.

69. E. Bonabeau, Agent-based modeling: Methods and techniques for simulating human systems. *Proc. Natl. Acad. Sci. U.S.A.* **99**, 7280–7287 (2002). https://doi.org/10.1073/pnas.082080899.

70. J. Tang, W. Lyu, P. Zhao, F. Huang, J. Li, C. Fan, Q. Lu, J. Wang, L. Ye, Z. Guo, Human mobility dynamics for cost-effective flood emergency resource allocation. *Nat. Sustain.* **9**, 1569–1581 (2026). https://doi.org/10.1038/s41893-026-01886-9.

71. W. Tobler, *Three Presentations on Geographical Analysis and Modeling: Non-Isotropic Geographic Modeling; Speculations on the Geometry of Geography; and Global Spatial Analysis* Technical Report 93-1 (National Center for Geographic Information and Analysis, 1993).

72. D. J. Weiss, A. Nelson, H. S. Gibson, W. Temperley, S. Peedell, A. Lieber, M. Hancher, E. Poyart, S. Belchior, N. Fullman, B. Mappin, U. Dalrymple, J. Rozier, T. C. D. Lucas, R. E. Howes, L. S. Tusting, S. Y. Kang, E. Cameron, D. Bisanzio, K. E. Battle, S. Bhatt, P. W. Gething, A global map of travel time to cities to assess inequalities in accessibility in 2015. *Nature* **553**, 333–336 (2018). https://doi.org/10.1038/nature25181.

73. E. W. Dijkstra, A note on two problems in connexion with graphs. *Numer. Math.* **1**, 269–271 (1959). https://doi.org/10.1007/bf01386390.

74. T. Yabe, P. S. C. Rao, S. V. Ukkusuri, S. L. Cutter, Toward data-driven, dynamical complex systems approaches to disaster resilience. *Proc. Natl. Acad. Sci. U.S.A.* **119**, e2111997119 (2022). https://doi.org/10.1073/pnas.2111997119.

75. P. Glasserman, D. D. Yao, Some Guidelines and Guarantees for Common Random Numbers. *Manage. Sci.* **38**, 884–908 (1992). https://doi.org/10.1287/mnsc.38.6.884.

76. A. Saltelli, G. Bammer, I. Bruno, E. Charters, M. Di Fiore, E. Didier, W. N. Espeland, J. Kay, S. Lo Piano, D. Mayo, R. Pielke Jr., T. Portaluri, T. M. Porter, A. Puy, I. Rafols, J. R. Ravetz, E. Reinert, D. Sarewitz, P. B. Stark, A. Stirling, J. van der Sluijs, P. Vineis, Five ways to ensure that models serve society: a manifesto. *Nature* **582**, 482–484 (2020). https://doi.org/10.1038/d41586-020-01812-9.

77. S. B. Pradhan, Nepal wraps up Rasuwa flood search; shifts focus to rehabilitation, reconstruction. Press Trust of India, ThePrint (5 October 2026). https://theprint.in/world/nepal-wraps-up-rasuwa-flood-search-shifts-focus-to-rehabilitation-reconstruction/3062340/ (accessed 8 November 2026).

78. Flood Forecasting Division, Centre for Hydrology and Water Resources Research. Technical report on the 2083 Bhotekoshi–Trishuli–Narayani flood (26 August 2026; in Nepali). Water and Energy Commission Secretariat, Government of Nepal. https://hydrology.gov.np/cm/files/Bhotekoshi-Trishuli-Narayani_Flood_Report_CHWRR_1%20_1787809133090.pdf (accessed 8 November 2026).

79. Radio Nepal. Bhotekoshi flood: 587 foreign tourists from 34 countries missing. Public Service Broadcasting, Radio Nepal (7 September 2026). https://radionepalonline.com/en/2026/09/07/435594.html (accessed 8 November 2026).

80. Department of Hydrology and Meteorology. Narayani at Devghat, hydrological station 450. Government of Nepal. https://dhm.gov.np/hydrology/hms-Single/265 (accessed 8 November 2026).

81. S. Aryal, Teacher’s courageous effort saves students during massive Bhotekoshi flood. Enewspolar (3 September 2026). https://enewspolar.com/teachers-courageous-effort-saves-students-during-massive-bhotekoshi-flood/ (accessed 8 October 2026).

82. D. R. Roberts, V. Bahn, S. Ciuti, M. S. Boyce, J. Elith, G. Guillera-Arroita, S. Hauenstein, J. J. Lahoz-Monfort, B. Schröder, W. Thuiller, D. I. Warton, B. A. Wintle, F. Hartig, C. F. Dormann, Cross-validation strategies for data with temporal, spatial, hierarchical, or phylogenetic structure. *Ecography* **40**, 913–929 (2017). https://doi.org/10.1111/ecog.02881.

83. F. Pianosi, K. Beven, J. Freer, J. W. Hall, J. Rougier, D. B. Stephenson, T. Wagener, Sensitivity analysis of environmental models: A systematic review with practical workflow. *Environ. Model. Softw.* **79**, 214–232 (2016). https://doi.org/10.1016/j.envsoft.2016.02.008.

84. K. Beven, A. Binley, The future of distributed models: Model calibration and uncertainty prediction. *Hydrol. Process.* **6**, 279–298 (1992). https://doi.org/10.1002/hyp.3360060305.

85. N. J. Wood, M. C. Schmidtlein, Anisotropic path modeling to assess pedestrian-evacuation potential from Cascadia-related tsunamis in the US Pacific Northwest. *Nat. Hazards* **62**, 275–300 (2012). https://doi.org/10.1007/s11069-011-9994-2.

86. P. Murray-Tuite, B. Wolshon, Evacuation transportation modeling: an overview of research, development, and practice. *Transp. Res. C* **27**, 25–45 (2013). https://doi.org/10.1016/j.trc.2012.11.005.

87. J. Muñoz-Sabater, E. Dutra, A. Agustí-Panareda, C. Albergel, G. Arduini, G. Balsamo, S. Boussetta, M. Choulga, S. Harrigan, H. Hersbach, B. Martens, D. G. Miralles, M. Piles, N. J. Rodríguez-Fernández, E. Zsoter, C. Buontempo, J.-N. Thépaut, ERA5-Land: a state-of-the-art global reanalysis dataset for land applications. *Earth Syst. Sci. Data* **13**, 4349–4383 (2021). https://doi.org/10.5194/essd-13-4349-2021.

88. H. Hersbach, B. Bell, P. Berrisford, S. Hirahara, A. Horányi, J. Muñoz-Sabater, J. Nicolas, C. Peubey, R. Radu, D. Schepers, A. Simmons, C. Soci, S. Abdalla, X. Abellan, G. Balsamo, P. Bechtold, G. Biavati, J. Bidlot, M. Bonavita, G. De Chiara, P. Dahlgren, D. Dee, M. Diamantakis, R. Dragani, J. Flemming, R. Forbes, M. Fuentes, A. Geer, L. Haimberger, S. Healy, R. J. Hogan, E. Hólm, M. Janisková, S. Keeley, P. Laloyaux, P. Lopez, C. Lupu, G. Radnoti, P. de Rosnay, I. Rozum, F. Vamborg, S. Villaume, J.-N. Thépaut, The ERA5 global reanalysis. *Q. J. R. Meteorol. Soc.* **146**, 1999–2049 (2020). https://doi.org/10.1002/qj.3803.

89. Z. Wan, New refinements and validation of the collection-6 MODIS land-surface temperature/emissivity product. *Remote Sens. Environ.* **140**, 36–45 (2014). https://doi.org/10.1016/j.rse.2013.08.027.

90. G. J. Huffman, D. T. Bolvin, D. Braithwaite, K.-L. Hsu, R. J. Joyce, C. Kidd, E. J. Nelkin, S. Sorooshian, E. F. Stocker, J. Tan, D. B. Wolff, P. Xie, Integrated Multi-satellite Retrievals for the Global Precipitation Measurement (GPM) Mission (IMERG) in *Satellite Precipitation Measurement*, V. Levizzani, C. Kidd, D. B. Kirschbaum, C. D. Kummerow, K. Nakamura, F. J. Turk, Eds. (Springer, 2020), pp. 343–353. https://doi.org/10.1007/978-3-030-24568-9_19.

91. USGS. M 5.2 Landslide – 55 km NW of Kodāri, Nepal. Event us7000tbwb, origin time 26 August 2026, 02:52:10 UTC. https://earthquake.usgs.gov/earthquakes/eventpage/us7000tbwb/origin (accessed 13 October 2026).

92. H. Park, A rock-ice avalanche and the 2026 Bhote Koshi-Trishuli flood, Nepal. EarthArXiv, version 2 [preprint] (2026). https://doi.org/10.31223/X5250R.

93. Z. Yang, P. Chen, Z. Wu, Z. Huang, B. Pang, Evolution characteristics and early-warning implications of “8·26” ice avalanche hazard chain along China-Nepal border (in Chinese). *Yangtze River* **57**, 70–78 (2026). https://doi.org/10.16232/j.rmcj.20261227.

94. R. Hugonnet, F. Brun, E. Berthier, A. Dehecq, E. S. Mannerfelt, N. Eckert, D. Farinotti, Uncertainty Analysis of Digital Elevation Models by Spatial Inference From Stable Terrain. *IEEE J. Sel. Top. Appl. Earth Obs. Remote Sens.* **15**, 6456–6472 (2022). https://doi.org/10.1109/jstars.2022.3188922.

95. A. Badoux, C. Graf, J. Rhyner, R. Kuntner, B. W. McArdell, A debris-flow alarm system for the Alpine Illgraben catchment: design and performance. *Nat. Hazards* **49**, 517–539 (2009). https://doi.org/10.1007/s11069-008-9303-x.

96. J. Voumard, M.-H. Derron, M. Jaboyedoff, Natural hazard events affecting transportation networks in Switzerland from 2012 to 2016. *Nat. Hazards Earth Syst. Sci.* **18**, 2093–2109 (2018). https://doi.org/10.5194/nhess-18-2093-2018.

97. L. Dorren, P. Arnold, Key results of the Swiss wide natural hazard risk assessment on national roads, in *INTERPRAEVENT 2016 Conference Proceedings* 487–493 (2016). https://www.interpraevent.at/reference/media/256/download/2016_1_487.pdf?v=1.

98. J. Voumard, M.-H. Derron, M. Jaboyedoff, Three consecutive years of road closures due to natural hazards in the Weisstannen valley, Canton of St-Gallen, Switzerland. *Geophys. Res.*

*Abstr.* **19**, EGU2017-13879 (2017). Conference abstract. https://meetingorganizer.copernicus.org/EGU2017/EGU2017-13879.pdf.

99. M. Mergili, M. Jaboyedoff, J. Pullarello, S. P. Pudasaini, Back calculation of the 2017 Piz Cengalo–Bondo landslide cascade with r.avaflow: what we can do and what we can learn. *Nat. Hazards Earth Syst. Sci.* **20**, 505–520 (2020). https://doi.org/10.5194/nhess-20-505-2020.

100. GEOPREVENT. Rock avalanche and debris flow alarm system Bondo (n.d.). Monitoring-provider project account. https://www.geopraevent.ch/project/rockfall-and-debris-flow-monitoring-bondoval-bondasca/?lang=en (accessed 13 November 2026).

101. Municipality of Bregaglia. Misure di protezione. Info Bondo (n.d.). Official protection-system account. https://cengalo.ch/2017/misure-di-protezione (accessed 13 November 2026).

102. L. Meier, M. Jacquemart, R. Steinacher, D. Jäger, M. Funk, Monitoring of the Weissmies Glacier before the failure event of September 10, 2017 with radar interferometry and high-resolution deformation camera, in *Proceedings of the International Snow Science Workshop, Innsbruck* 661–664 (2018). https://www.geopraevent.ch/wp-content/uploads/2018/10/Weissmies_glacier_monitoring_ISSW2018.pdf.

103. S. Loew, S. Schneider, M. Josuran, D. Figi, R. Thoeny, A. Huwiler, A. Largiadèr, C. Naenni, Early warning and dynamics of compound rockslides: lessons learnt from the Brienz/Brinzauls 2023 rockslope failure. *Landslides* **22**, 283–298 (2025). https://doi.org/10.1007/s10346-024-02380-z.

104. GEOPREVENT. Monitoring system in Brienz/Brinzauls, Switzerland (n.d.). Monitoring-provider project account. https://www.geopraevent.ch/project/monitoring-system-in-brienz-brinzauls-switzerland/?lang=en (accessed 13 November 2026).

105. Matterhorn Gotthard Bahn, Gornergrat Bahn & BVZ Gruppe. Ausserordentliche Wetterlage Mattertal / Zermatt – Update #2 – Gornergrat Bahn verkehrt bis auf Weiteres nicht mehr. Railway-operator press release (22 June 2024). https://www.presseportal.ch/de/pm/100067295/100920822 (accessed 13 November 2026).

106. Canton of Graubünden. Unwetterereignis Misox 2024: Kantonale Ereignisanalyse liefert wichtige Erkenntnisse für den künftigen Schutz vor Naturgefahren. Official event-analysis release (23 June 2026). https://www.gr.ch/DE/Medien/Mitteilungen/MMStaka/2026/Seiten/2026062301.aspx (accessed 13 November 2026).

107. Air Zermatt. Rückblick 2024: Ein Jahr mit starken Leistungen. Operator account (4 July 2025). https://www.air-zermatt.ch/de/news/rueckblick-2024-ein-jahr-mit-starken-leistungen-432 (accessed 13 November 2026).

108. Federal Office for Civil Protection (BABS). Bergsturz Blatten: Herausforderung Kommunikation im Ereignisfall. Official event account (5 November 2026). https://www.babs.admin.ch/de/bergsturz-blatten-herausforderung-kommunikation-im-ereignisfall (accessed 13 November 2026).

109. M. Jacquemart, J. Brondex, F. Knuth, S. Weber, R. Kenner, J. Aaron, V. Gischig, R. de Silva, R. Spielmann, M. Schneider, D. L. Schumacher, E. Welty, O. Gagliardini, J. Gaume, A. Gilbert, C. Huggel, F. Reist, S. I. Seneviratne, I. Senn, D. Farinotti, Reconstructing the 2025 Nesthorn–Birchgletscher hazard cascade. EGU General Assembly 2026, Vienna, Austria, 3–8 May 2026, EGU26-19777 (2026). Conference abstract. https://doi.org/10.5194/egusphere-egu26-19777.

**Acknowledgments:**

We thank Shusong Huang (China Centre for Resources Satellite Data and Application), Zhi Li (China Siwei Surveying and Mapping Technology Co., Ltd.) and Rui Yu (Innovation Academy for Precision Measurement Science and Technology, Chinese Academy of Sciences) for assistance with satellite imagery and elevation data processing. We express our deepest condolences for those who lost their lives in the 26 August 2026 disaster and our sincere sympathies to the injured, bereaved families and affected communities across China and Nepal.

**Use of artificial intelligence:** We used large language models for image-based screening of candidate ice–rock sources, assistance with data-processing scripts and language editing. The tools used in this work included GPT-6.2 Astra (OpenAI) and Gemini Carbon (Google). We manually reviewed every candidate against the morphological criteria in section S4.1. The exact historical model snapshots and complete prompt transcripts for the screening were not retained. Archived second-review records identify the AI-assisted reviews, and the screening protocols, image-acquisition records, candidate geometries and visual-review ledgers are documented in section S4.1. All simulation code, rule-based agent decisions and statistical analyses were verified by the authors, who reviewed and approved the manuscript and take responsibility for its content. AI tools did not replace author interpretation or judgement.

**Funding:** Basic Science Center for Tibetan Plateau Earth System, grant 41988101 to XL (Xin Li).

National Natural Science Foundation of China, International (Regional) Cooperation and Exchange Program, grant 42561144298 to XL (Xin Li).

National Natural Science Foundation of China, grant 12402495 to YS (Yining Sun).

China Postdoctoral Science Foundation, Postdoctoral Fellowship Program, grant GZC20260189 to YW (Yingzheng Wang).

**Author contributions:**

*Conceptualization:* XL (Xin Li).

*Investigation:* YW, YH (Yuanming Hu), XL (Xinyu Li), JX, YS, HW, LG, FP, JF, YH (Yu Hu), JSK. JSK conducted post-event field reconnaissance and assessed local upslope escape.

*Methodology:* XL (Xin Li), YH (Yuanming Hu), YW, XZ, JH (Jie He), AY, JL (Ji Li), XC, SY, MZ (Minghu Zhang), QZ (Qiming Zheng).

*Software:* YW, YH (Yuanming Hu), MZ (Mingxin Zhang), YZ (Yang Zhang).

*Formal analysis:* YH (Yuanming Hu), YW, XL (Xinyu Li), JX.

*Data curation:* DJ, YQ, QZ (Qianggong Zhang), ZJ, JSK.

*Visualization:* YH (Yuanming Hu), YW, XL (Xinyu Li), JX.

*Supervision:* XL (Xin Li).

*Writing – original draft:* YW, YH (Yuanming Hu).

*Writing – review and editing:* YW, YH (Yuanming Hu), XL (Xinyu Li), JX, ZL, GZ, FC (Fang Chen), PG, CW, BZ, PC, GC, FC (Fahu Chen), ZC, CY, DZ, ZZ, CM, JH (Jinlong Hu), AA, WK, YR, FN, PZ, JT, JL (Jia Li), MF, XP, YC, TZ, KY, TC, LJ, YZ (Yushan Zhou), JG, AGLB, SZ, SS, JWP, JSK, XL (Xin Li).

All authors reviewed and approved the final manuscript.

**Competing interests:** The authors declare no competing interests.

**Data, code, and materials availability:** The processed data for the hazard, exposure, route-network and evacuation analyses, including source data for the main and supplementary figures, are available through the National Tibetan Plateau Data Center (*60*) (DOI 10.11888/HumanNat.tpdc.303711). The pre-event Pléiades digital elevation model, based on imagery acquired on 13 October 2019, was retrieved on 18 September 2026 from the Zenodo dataset published by Berthier (*61*) (version 1, DOI 10.5281/zenodo.22147118). Pre- and post-event satellite imagery in figs. S10 to S12 is from Google Earth (map data ©2026 Google, ©2026 CNES / Airbus). Jeffrey S. Kargel provided post-event field photographs. Table S7 summarises input data, provenance and coverage.

Custom code for data processing, multimodal agent-based evacuation modelling and analysis is publicly available on GitHub (*62*). A permanent release with a DOI will be archived upon publication.

## Supplementary Materials

Materials and Methods

Supplementary Text, sections S1 to S7

Figs. S1 to S23

Tables S1 to S12

References (63–109)

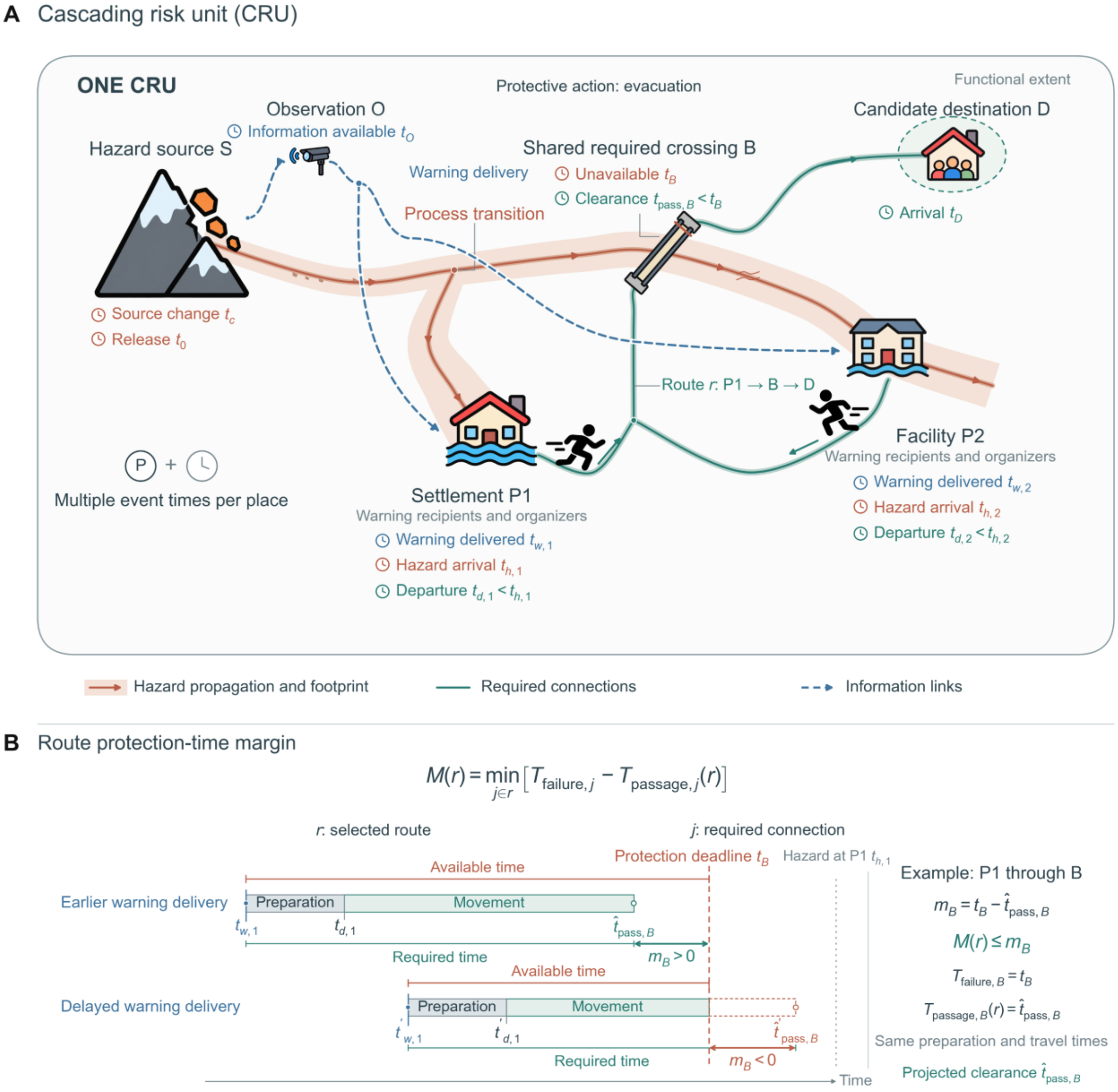

**Fig. 1. A cascading risk unit links places, information and action deadlines. (A)** A cascading risk unit (CRU) links a specified source S, observations O and hazard propagation to people and action organisers at P1 and P2, their required connections and a candidate destination D. Orange, blue and green links represent hazard propagation, information transfer and movement, respectively. The outer boundary encloses the functional connections needed for the action. Source change, release, information availability, warning receipt, departure, hazard arrival, crossing clearance and destination arrival mark different events in the same unit. B is a crossing shared by the illustrated routes. **(B)** Earlier and delayed warning receipt for P1 are compared with identical preparation and travel times. At B, the protection-time margin is the crossing’s usability deadline minus projected clearance time. A positive margin allows clearance before closure; a negative margin means projected clearance occurs after closure. For a route with several required connections, the smallest clearance margin sets the route margin. Completing the journey also requires the other connections and candidate destination to remain usable. The example illustrates a crossing closing before flood arrival at P1.

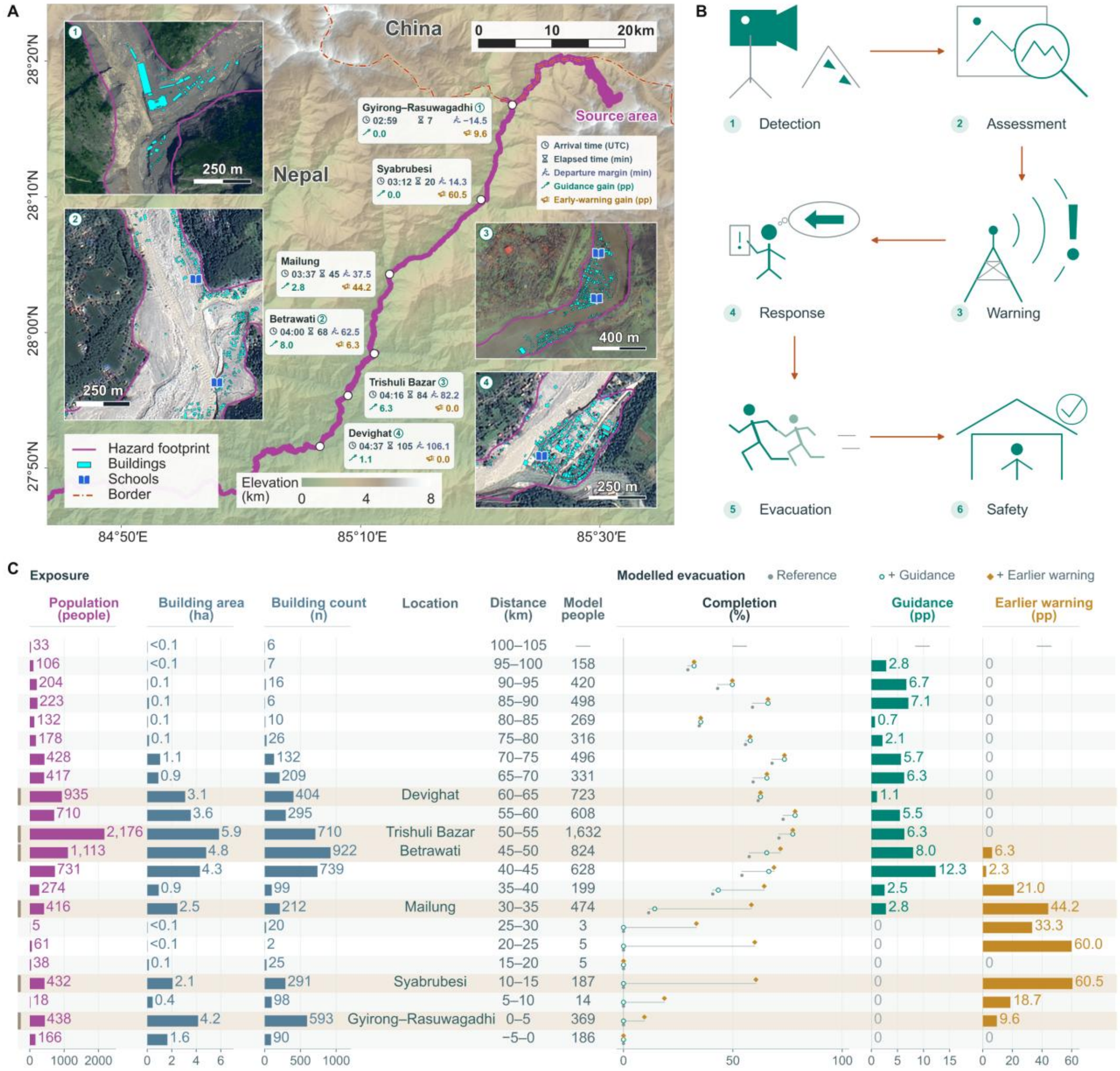

| Population (people) | Building area (ha) | Building count (n) | Location | Distance (km) | Model people | Completion (%) | Guidance (pp) | Earlier warning (pp) |
|---|---|---|---|---|---|---|---|---|
| 33 | <0.1 | 6 | | 100–105 | — | — | — | — |
| 106 | <0.1 | 7 | | 95–100 | 158 | | 2.8 | 0 |
| 204 | 0.1 | 16 | | 90–95 | 420 | | 6.7 | 0 |
| 223 | 0.1 | 6 | | 85–90 | 498 | | 7.1 | 0 |
| 132 | 0.1 | 10 | | 80–85 | 269 | | 0.7 | 0 |
| 178 | 0.1 | 26 | | 75–80 | 316 | | 2.1 | 0 |
| 428 | 1.1 | 132 | | 70–75 | 496 | | 5.7 | 0 |
| 417 | 0.9 | 209 | | 65–70 | 331 | | 6.3 | 0 |
| 935 | 3.1 | 404 | Devighat | 60–65 | 723 | | 1.1 | 0 |
| 710 | 3.6 | 295 | | 55–60 | 608 | | 5.5 | 0 |
| 2,176 | 5.9 | 710 | Trishuli Bazar | 50–55 | 1,632 | | 6.3 | 0 |
| 1,113 | 4.8 | 922 | Betrawati | 45–50 | 824 | | 8.0 | 6.3 |
| 731 | 4.3 | 739 | | 40–45 | 628 | | 12.3 | 2.3 |
| 274 | 0.9 | 99 | | 35–40 | 199 | | 2.5 | 21.0 |
| 416 | 2.5 | 212 | Mailung | 30–35 | 474 | | 2.8 | 44.2 |
| 5 | <0.1 | 20 | | 25–30 | 3 | | 0 | 33.3 |
| 61 | <0.1 | 2 | | 20–25 | 5 | | 0 | 60.0 |
| 38 | 0.1 | 25 | | 15–20 | 5 | | 0 | 0 |
| 432 | 2.1 | 291 | Syabrubesi | 10–15 | 187 | | 0 | 60.5 |
| 18 | 0.4 | 98 | | 5–10 | 14 | | 0 | 18.7 |
| 438 | 4.2 | 593 | Gyirong–Rasuwagadhi | 0–5 | 369 | | 0 | 9.6 |
| 166 | 1.6 | 90 | | −5–0 | 186 | | 0 | 0 |

**Fig. 2. Exposure and evacuation along the Gyirong–Rasuwagadhi corridor. (A)** Source, hazard footprint and affected settlements on 26 August 2026. Labels show arrival time (UTC), elapsed travel time and latest departure on foot (minutes from model start). The latter is the median within 1 km, allowing a 30-s buffer but excluding warning delivery, preparation, care and vehicle use. Negative values require departure before model start. Numbered insets show buildings and schools. **(B)** Protective actions from detection to evacuation. The destination is schematic. Completion means leaving the modelled hazard footprint. **(C)** Population, building area and count, and mean completion by 5-km reach from Gyirong Port across 2,600 paired draws. Model populations give denominators. Grey dots and open teal circles show limited information and route guidance, respectively, with warnings issued at 38 min 50 s. Orange diamonds show guidance with warnings issued at 4 min. Teal and orange symbols in (A) and bars in (C) show gains from guidance and then earlier warning, respectively, in percentage points (pp).

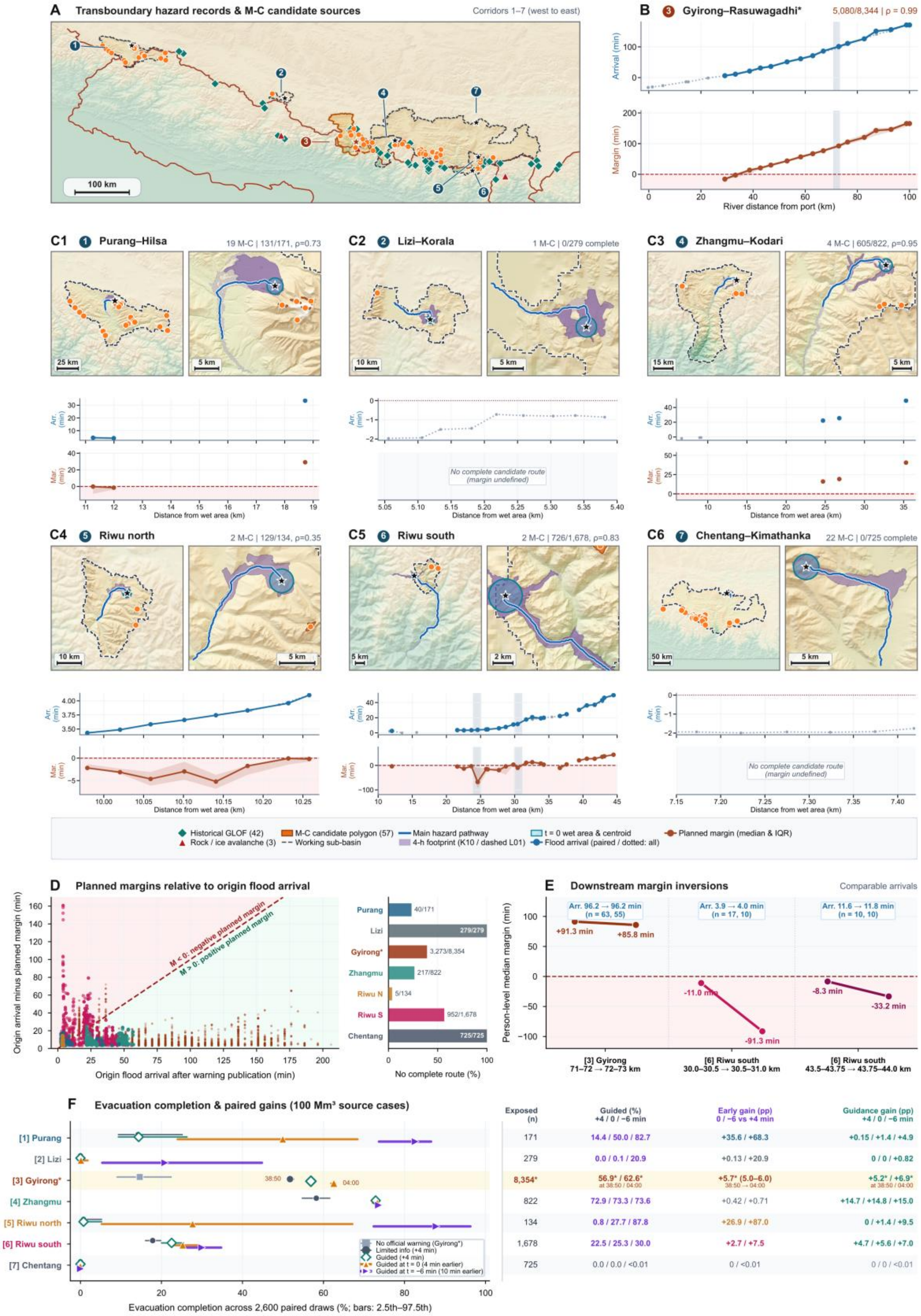

| | Exposed (n) | Guided (%) +4 / 0 / −6 min | Early gain (pp) 0 / −6 vs +4 min | Guidance gain (pp) +4 / 0 / −6 min |
|---|---|---|---|---|
| [1] Purang | 171 | 14.4 / 50.0 / 82.7 | +35.6 / +68.3 | +0.15 / +1.4 / +4.9 |
| [2] Lizi | 279 | 0.0 / 0.1 / 20.9 | +0.13 / +20.9 | 0 / 0 / +0.82 |
| [3] Gyirong* | 8,354* | 56.9* / 62.6* at 38:50 / 04:00 | +5.7* (5.0–6.0) 38:50 → 04:00 | +5.2* / +6.9* at 38:50 / 04:00 |
| [4] Zhangmu | 822 | 72.9 / 73.3 / 73.6 | +0.42 / +0.71 | +14.7 / +14.8 / +15.0 |
| [5] Riwu north | 134 | 0.8 / 27.7 / 87.8 | +26.9 / +87.0 | 0 / +1.4 / +9.5 |
| [6] Riwu south | 1,678 | 22.5 / 25.3 / 30.0 | +2.7 / +7.5 | +4.7 / +5.6 / +7.0 |
| [7] Chentang | 725 | 0.0 / 0.0 / <0.01 | 0 / <0.01 | 0 / 0 / <0.01 |

**Fig. 3. Source candidates, protection-time margins and evacuation across Himalayan corridors. (A)** Historical glacial lake outburst floods (42 diamonds), rock or ice avalanches (three triangles) and 57 candidate sources meeting morphological criteria (orange). **(B)** Flood arrival after warning receipt (blue)

and best planned margin (orange, median and interquartile range) along Gyirong–Rasuwagadhi. The grey dotted curve includes all eligible origins. Pink indicates negative margins. **(C1 to C6)** Regional basins, flood pathways (blue), initial wet areas (cyan), 4-hour footprints (violet) and corresponding profiles. **(D)** Flood arrival after warning publication versus arrival minus margin at origins with complete plans. The diagonal marks zero margin. Bars show shares without complete plans. **(E)** Median margins for three adjacent reach pairs with similar arrivals, shaded in (B) and (C5). **(F)** Footprint exit and paired gains from guidance and earlier warning (percentage points) across 2,600 draws for six $10^8$ $m^3$ scenarios (table S9). Points and intervals show means and 2.5th–97.5th percentiles. Asterisks identify the event ensemble (table S10).

# Supplementary Materials for

# Warning timing and route access limit evacuation in Himalayan hazard cascades

Yingzheng Wang†, Yuanming Hu†, Xinyu Li, Jinhao Xu, Yining Sun, Hengyan Wang, Lei Guo, Feng Peng, Jing Fu, Yu Hu, Zhixian Cao, Chao Ye, Donghai Zheng, Zhen Zhang, Chiyuan Miao, Jinlong Hu, Amir AghaKouchak, Wolfgang Kinzelbach, Youhua Ran, Fujun Niu, Pengjun Zhao, Junqing Tang, Jia Li, Min Feng, Xiaoduo Pan, Yingying Chen, Tong Zhang, Kun Yang, Tao Che, Liming Jiang, Yushan Zhou, Jeffrey S. Kargel, Jun Gao, Alistair G. L. Borthwick, Shiqi Zhou, Soroosh Sorooshian, John W. Pomeroy, Decai Jiang, Yuan Qi, Qianggong Zhang, Zengchen Jiang, Xu Zhou, Jie He, Aoxiang Yan, Ji Li, Xiaoqiang Cheng, Shiwei Yuan, Minghu Zhang, Qiming Zheng, Zhiwei Li, Guoqing Zhang, Fang Chen, Mingxin Zhang, Yang Zhang, Pema Gyamtsho, Chengshan Wang, Bing Zhang, Peng Cui, Guodong Cheng, Fahu Chen, Xin Li*

*Corresponding author. Email: xinli@itpcas.ac.cn

†These authors contributed equally to this work.

## This file includes

Materials and Methods
Supplementary Text, sections S1 to S7
Figs. S1 to S23
Tables S1 to S12
References (63–109)

*All references are listed in the main manuscript.*

# Contents

This Supplementary Materials file documents the observational chronology, post-event field evidence, model specifications and sensitivity analyses supporting the main manuscript (figs. S1–S23 and tables S1–S12). Section S1 presents the retrospective reconstruction of the 26 August 2026 China–Nepal transboundary cascade along the Gyirong–Rasuwagadhi (Bhote Koshi–Trishuli) corridor, covering flood-arrival clocks, data scope, source-zone environmental context and two-stage hydrodynamic modelling. Section S2 summarises official missing-person tallies, search-and-rescue updates and early-warning dispatches, and section S3 compiles reported school evacuation actions and subsequent access in Bidur. Section S4 specifies the cascading risk unit (CRU) analytical workflow across the seven Himalayan study corridors—spanning basin hydrological settings, multi-temporal satellite source screening, regional hazard simulations, the multimodal agent-based evacuation model (including fixed-parameter diagnostics and the full mathematical formulation) and data provenance. Section S5 reports the 2,600-draw Monte Carlo ensembles, reach-level outcome decompositions, parameter and output-step diagnostics, post-event field reconnaissance in Bidur and Betrawati, and hillside-stairway counterfactual tests. Section S6 reviews comparative Swiss alpine warning and access precedents, and section S7 provides reference time definitions and numerical scenario registers.

# Materials and Methods

## *Study design and analytical framework*

We organised the analysis into four stages: source identification, hazard simulation, dynamic evacuation analysis and outcome assessment (fig. S1). Together, these four stages implement the cascading risk unit (CRU) framework. Source screening identifies candidate ice–rock detachments and their connections to valleys. Hydrodynamic simulations provide maximum water depth and arrival time for prescribed releases. The evacuation model combines these fields with residents, road and terrain connections, and explicit movement rules to simulate protective action. We evaluated warning timing and route guidance using matched comparisons that retain the same hazard, population and resources within each parameter draw. Table S7 lists the datasets and their roles. We also tested individual bridge closures by changing one connection at a time in a fixed-parameter run, as shown in the connection-test branch of fig. S1 and reported in fig. S23.

## *Source identification*

Following process-guided AI Earth-observation principles (*63*), we screened candidate ice–rock sources across pre- and post-event 10 m Sentinel-2 optical pairs (October–November 2025 and September 2026) and 30 m Copernicus DEM terrain using a standardised morphological rule protocol (section S4.1). Large language models (LLMs) assisted visual screening. Structured evidence records logged unweighted necessary criteria across three failure mechanisms (steep ice release, rock-initiated ice–rock detachment and low-angle glacier detachment), image-observability states (readable, uncertain or obscured), and binary morphological-criteria (M-C) versus unresolved status. Every candidate underwent manual visual inspection of native imagery and boundaries before admission; because exact commercial LLM snapshot versions, raw prompt logs and formal inter-rater agreement statistics from initial screening passes were not preserved in the project archive, final M-C admission relies on audited human visual verification rather than automated model probabilities (section S4.1). The resulting inventory contains 745 unique spatial cores, 1,490 dated reviews and 57 candidate polygons after shared coverage is counted once. Five 3 m Planet scenes from August 2024, August 2025 and August 2026 provide an independent record of change at the event source. The regional subset used in the corridor analysis contains 47 unique candidate records after excluding the ten Gyirong–Rasuwagadhi basin records from the full 57-polygon inventory; more than one screened candidate may feed a single corridor.

Screened source candidates define the regional hazard inventory (Fig. 3A, C), whereas hydraulic release volumes and initial geometries are prescribed independently for scenario simulations; post-event scenes in the regional imagery constrain screening dates rather than pre-event triggers. We used a post-event DEM generated from a GaoFen-7 (GF-7) stereo pair acquired on 8 September 2026 and the pre-event Pléiades DEM acquired on 13 October 2019 (v1) (*61*) to map surface elevation changes across the collapse source and adjacent runout terrain (fig. S3). These elevation products, together with seismic records and reported flood arrivals, support the event analysis. ERA5-Land and MODIS temperatures, IMERG precipitation and atmospheric-model precipitation describe the environmental background (section S1, figs. S2–S5 and table S7). Regional seismic networks provide an established approach to detecting catastrophic flows (*26*), and Hürlimann et al. (*64*) review debris-flow monitoring and warning.

## ***Hazard simulation***

### *Two-stage hydrodynamic modelling*

The 26 August 2026 China–Nepal cascade was numerically reconstructed by integrating two models targeting distinct stages of the hazard chain. The upstream stage was simulated using a coupled water–sediment–ice model extended from Wang et al. (*65*), incorporating ice melting, bed erosion and deposition, and mixture–bed interactions to resolve the transition from rock–ice avalanche to debris flow. Subsequent downstream sediment-laden flood routing was solved with the shallow-water hydro-sediment-morphodynamic model of Hu et al. (*66*), which explicitly represents non-uniform sediment transport, entrainment and deposition with hindered settling in hyperconcentrated flows. For the event reconstruction, a nominal avalanche volume of $(9.39 \pm 1.24) \times 10^7$ $m^3$ was released from the detachment zone at 02:52 UTC. The 156-km propagation path to Mugling, Nepal, comprised a 27-km upstream reach and a 129-km downstream reach. The upstream model used an unstructured mesh with a nominal resolution of 10 m. Maximum water depth and threshold arrival time were transferred onto the 30 m movement grid with spatial-coverage checks (section S1.7, fig. S6 and table S3).

Regional hazard propagation was simulated with D-Claw (*67, 68*). The main regional comparisons in Fig. 3C–F use a prescribed $10^8$ $m^3$ release over a 14,400-s window across the six M-C-bearing regional corridors (Purang–Hilsa, Lizi–Korala, Zhangmu–Kodari, Riwu north, Riwu south and Chentang–Kimathanka; table S9). This $10^8$ $m^3$ benchmark is a standardised cross-corridor stress test—not a site-specific failure prediction—anchored to the order of magnitude of the August 2026 detachment ($(9.39 \pm 1.24) \times 10^7$ $m^3$ from a 0.67 $km^2$ scar) and comparable to mapped regional M-C candidate areas (0.11–6.17 $km^2$, median 0.60 $km^2$, across working basins of 192–25,415 $km^2$). To span moderate alpine detachments ($10^6$ $m^3$) through intermediate events (1–5 $\times 10^7$ $m^3$) up to the 2026 event scale, a companion sensitivity series evaluates seven release volumes (1, 10, 20, 30, 50, 70 and 100 million $m^3$; figs. S15–S17 and table S11); in smaller divide sub-basins (such as Riwu south, 192 $km^2$, and Lizi–Korala, 598 $km^2$), the 50–100 million $m^3$ tiers exceed plausible single-slope detachment capacity without major channel entrainment and serve as upper-bound stress tests. Across the six regional corridors, the 42 corridor–volume combinations comprise 21 with exposed permanent residents and 21 with zero exposure (Gyirong–Rasuwagadhi is evaluated separately via its calibrated event reconstruction rather than generic volume runs); five additional pressure–volume tests (0.05–0.8 million $m^3$) in the auxiliary Rongxia/Neilu valley (zero M-C candidates) are recorded separately (four zero-exposure and one excluded prior to hydraulic completion).

### *Temporal alignment and output horizons*

All warning, movement and hazard-arrival timestamps are expressed on a unified clock in seconds relative to each hydrodynamic simulation’s initiation ($t = 0$), while field observations and map labels retain documented UTC times (section S4 and table S8). In the regional D-Claw scenarios, local arrival is defined by the first crossing of a 0.1 m flow-depth threshold within the 14,400 s (4 h) simulation horizon. In the Gyirong–Rasuwagadhi reconstruction, we aligned the two stages to a common model start. The upstream water–sediment–ice outputs have explicit timestamps through 2,820 s, by which time the surge had entered the downstream reach. For downstream flood outputs, we inferred 300-s intervals extending to 36,000 s (10 h). The first saved frame showing contact defined the baseline deadline. Timing sensitivity tests used the preceding frame.

## ***Dynamic evacuation analysis***

### *Model overview and stage interfaces*

To evaluate protective action under minute-scale mountain hazard cascades, we developed a hydrodynamic-deadline-driven, multimodal agent-based evacuation model (ABM) grounded in established flood-incident ABM (*36, 37, 69*), protective-action decision (*34*) and emergency flood-mobility frameworks (*70*) (Specification in section S4.3). Taking synthetic permanent residents, OpenStreetMap road/bridge/barrier networks, 30 m DEM terrain grids, and Stage-2 maximum depth and arrival-time fields as inputs, the model simulates warning receipt and comprehension, household/care preparation, resource waiting, bounded-information route selection, departure and link-by-link traversal across walking, bicycle, motorcycle and shuttle options. It outputs group-level planned protection-time margins M(r) and individual footprint-exit completion C, interfacing Stage-1 source inventories and Stage-2 hydrodynamic deadlines with Stage-4 matched counterfactual evaluations.

### *Population*

We generated synthetic permanent-resident cohorts by combining 2025 GHS-POP R2023A population totals (3 arc-second spacing) with 2026 WorldPop R2025A v1 joint age–sex proportions (30 arc-second spacing), assigning synthetic origins to 30 m movement-grid centres. OpenStreetMap supplies roads, buildings and barriers, while ESA WorldCover 2021 v200 and processed elevations supply land cover and slopes (table S7). The Gyirong–Rasuwagadhi corridor contains 8,354 exposed permanent residents across 4,554 grid origins. Person identifiers, locations, demographic attributes and care assignments remain fixed within every matched comparison.

### *Movement network and routes*

Candidate evacuation plans combine mapped OpenStreetMap roads with off-road walking on an eight-neighbour 30 m DEM grid (requiring both orthogonal neighbours for diagonal steps and excluding water, snow/ice, buildings and barriers; section S4.3). Whereas 20°–25° represents typical walkable terrain for general populations, the baseline DEM network sets 35° as a steep emergency upper limit combined with exponential slope-speed decay, evaluated alongside 20°, 25° and 30° sensitivity controls; unmapped engineered hillside stairways, upslope building exits and vertical refuge structures are not included in the baseline graph and are examined separately as upper-bound counterfactuals (fig. S22 and section S5.9). For cell x with arrival time $a_x$, safety buffer $\delta = 30$ s and local coverage horizon $H_x$, the cell deadline $D_x = \min(a_x - \delta, H_x)$ defines link and node deadlines ($D_e$, $D_v$), while edge length $L_e$ and absolute grade $s_e = |z_v - z_u|/L_e$ set baseline walking speed and edge traversal time:

$$D_e = min_{x \in Q(e)} D_x, D_v = min_{x \in Q(v)} D_x$$

$$v_e^{(0)} = v_0 f_e \exp(-k s_e), \tau_e^{(0)} = \frac{L_e}{v_e^{(0)}} \tag{S1}$$

where Q(e) and Q(v) denote grid cells intersected by link e and node v following dynamic flood-closure formulations (*36, 41, 43*), the exponential grade–speed decay adapts Tobler’s hiking relation (*71*) ($v_0 = 0.8$ m $s^{-1}$, $k = 3$) with road-versus-land-cover traversal weighting (*72*) ($f_e = 1$ on roads versus 0.7 on walkable terrain), and baseline feasible evacuation plans are generated via multi-source reverse Dijkstra search (*73*) without relocating residents; link closures are irreversible within a run.

#### *Agent behaviour*

We represented residents as rule-based agents who coordinate in sharing groups and choose among feasible walking, bicycle, motorcycle and shuttle plans. Feasible evacuation plans within 150 m are locally known; farther plans are known with seeded probability 0.5 under limited route information or revealed in full under route guidance. Peer information can arise from departures within 150 m during the preceding 120 s. Groups may reconsider available plans every 30 s for up to 120 s before committing; after commitment they follow the selected plan. Guidance reveals available route and transport options while the physical network and assigned resources remain the same. This separates route information from warning timing in the paired comparisons (section S4.3).

Sharing groups contain at most four residents. Dependent children are matched one-to-one with eligible adult helpers within the group. Walking abilities are 0.5, 0.8 or 1.1 m $s^{-1}$ before the draw-level speed multiplier is applied; group speed follows the slowest eligible member, and carrying a dependent multiplies the caregiver’s speed by 0.85. Preparation includes a sampled baseline, an additional 30 s for groups with more than one member and 30 s per care pair. Motorcycles have two seats including the driver, bicycles have one rider, and shuttles have six passenger seats. The current ensemble varies preparation, walking speed, warning delivery and shuttle fleet size as specified below. Care coordination, resource waiting and movement are simulated explicitly (table S6). Following dynamical disaster-mobility and multimodal evacuation frameworks (*70, 74*), among known feasible options o (transport mode m) that satisfy reported deadlines, each group selects the plan minimizing the seconds-equivalent behavioural cost (excluding dynamic traffic queues or post-commitment rerouting):

$$C_{go} = \hat{T}_{go} + \lambda_{\text{unknown}}(1 - F_{go}) + w_u u_{go}(T_{\text{wait}} + T_{\text{fetch}}) - \lambda_{\text{peer}} p_{gm}^{\text{peer}} \tag{S2}$$

where $\hat{T}_{go}$ is perceived remaining exit duration, $F_{go} \in \{0, 1\}$ indicates complete stage-deadline coverage ($\lambda_{\text{unknown}}$ = 30 s) and $u_{go} \in [0, 1]$ is logistic time-budget urgency weighting vehicle waiting and retrieval ($T_{\text{wait}} + T_{\text{fetch}}$, $w_u = 1$) following protective-action and disaster-mobility decision framing (*34, 74*), and $p_{gm}^{\text{peer}}$ is the share of prior neighbour departures within 150 m and 120 s using mode m capturing local social influence (*32*) ($\lambda_{\text{peer}}$ = 30 s; section S4.3).

### ***Outcome assessment and counterfactual experiments***

#### *Protection-time margins*

For candidate plan r, we compared each required check’s operational deadline $D_k$ with the projected time $\hat{t}_k(r)$ at which the group would complete that check. Both times use the same model clock. Checks include preparation and waiting locations, traversed connections and the footprint-exit point. The planned protection-time margin is (*30, 36, 37*)

$$M(r) = \min_{k \in K(r)} [D_k - \hat{t}_k(r)] \tag{S3}$$

Here $K(r)$ is the set of required checks. The margin is positive when the plan clears every check before its deadline and negative when at least one deadline is missed. For the spatial diagnostic, we use the largest margin among the group’s known, fully evaluated plans at its first decision. Negative planned margins are retained; if no complete plan can be evaluated, the margin remains missing. Expressed relative to warning receipt, this is the same available-time-minus-required-time measure introduced in the CRU framework.

During execution, we check actual preparation, waiting and passage times against both the operational deadlines and the simulation horizon. Care arrangements, transport resources and valid hydraulic coverage must also support each stage. Specifically, following time-dependent flood-network reachability and dynamic interception frameworks (*36, 37, 41, 70*), departure at $t_0$ from origin $v_0$ and traversal of each successive link $e_j$ and node $v_j$ up to global horizon H must satisfy stage-by-stage passage constraints, defining the group completion indicator $Y_{g,b,s}$ (section S4.3, eqs. S25–S29):

$$t_0 \leq min(D_{v_0}, H), t_j \leq min(D_{e_j}, D_{v_j}, H),$$

$$Y_{g,b,s} = \mathbf{1}\{S_{g,b,s} = \text{complete}\} \tag{S4}$$

### *Endpoint and matched comparisons*

We counted a resident as completed when the simulation recorded the first verified exit from the modelled hazard footprint after successful checks of all preceding stages. All exposed permanent residents remain in the denominator $N_{\text{exp}}$ (8,354 along the Gyirong–Rasuwagadhi corridor), including those without outward-connecting links (out-edges) or complete feasible evacuation plans; footprint-exit completion measures boundary clearance rather than refuge arrival. These route-support states are recorded separately from failures due to warning or movement timing (fig. S18). Each resident is counted once. For matched scenarios 0 and 1, completion percentage C and the gain ΔC in percentage points are (*75*)

$$C = 100\frac{N_{\text{comp}}}{N_{\text{exp}}}, \quad \Delta C = 100\frac{N_{\text{comp},1} - N_{\text{comp},0}}{N_{\text{exp}}} \tag{S5}$$

We compared limited route information with route guidance at the same warning publication time, and earlier publication with guidance held fixed. Individual receipt follows publication plus the sampled delivery delay. Within each draw, paired arms share residents, hydraulic fields, routes, care relationships, resource assignments and behavioural random numbers (*75*) (section S5.2).

Along the Gyirong–Rasuwagadhi corridor, the main ensemble compared five response settings. One used local awareness of flood cues within 150 m without an official warning. The other four crossed two publication times with two route-information policies (limited information or route guidance). The reference publication time of 2,330 s (38 min 50 s) was aligned to the reported SMS dispatch window of 03:30–03:31 UTC (section S4.3). The earlier warning at +4 min (240 s) preceded the 7-min port and 20-min Syabrubesi arrivals. It advanced publication by 2,090 s (34 min 50 s). The timing sensitivity analysis used the first 64 matched draws at six publication times of 4, 10, 14, 23 and 30 min and 38 min 50 s (240, 600, 840, 1,380, 1,800 and 2,330 s). Continuous axes show the reference as 38.8 min. The 14- and 23-min settings approximate the Syabrubesi gauge outage and notification of Nepal’s Flood Forecasting Division, respectively (fig. S21C).

For the regional scenarios, we prescribed publication at +240 s and 0 s relative to each hydraulic model’s initiation, each under limited route information and route guidance. The +240-s time is a common simulation reference, and publication at 0 s advances it by 4 min. Combined with local awareness (no official warning) and the −360-s pre-initiation benchmark below, these standardised arms complete the regional counterfactual matrix in Fig. 3F and figs. S15–S17.

We separately evaluated a hypothetical pre-initiation warning at −360 s under both information policies. This condition assumes that actionable information is available 6 min before model initiation and permits residents to prepare and move before that zero. It is 10 min earlier than the prescribed +240-s reference. Its completion gains quantify the conditional benefit of pre-initiation warning and action, rather than a lead time established directly from regional monitoring records. Together, the three regional publication times and two information policies form six comparison arms, evaluated using the same 2,600 matched parameter draws within each positive-exposure regional hydraulic scenario (Fig. 3F and figs. S16, S17 and S19).

For the single-bridge tests (fig. S23), we closed one mapped OpenStreetMap bridge segment at a time, 70 s after warning publication: model time 2,400 s along the Gyirong–Rasuwagadhi corridor and 310 s in the regional 100-million-$m^3$ scenarios. Each paired test held hazard fields, residents, warning delivery, route guidance and all remaining network links fixed. We compared footprint-exit completion with the fixed-parameter reference run and recorded the interval between bridge closure and the affected residents’ origin passage deadlines, which include the 30-s buffer. Bridge eligibility and pre-closure states are summarised in section S4.3.

### *Spatial summaries of margins and intervention benefits*

We used separate spatial summaries for planned margins and Monte Carlo completion. The corridor profiles and time-budget phase diagram in Fig. 3B–E use fixed-parameter guided-warning reference runs (seed 1701), in which warning publication and receipt coincide at 2,330 s (38 min 50 s) along the Gyirong–Rasuwagadhi corridor and +240 s (+4 min) across the regional source-specific scenarios; local flood-arrival times are expressed relative to warning receipt, so negative values denote flood arrival before receipt.

For longitudinal profiles (Fig. 3B, C), Gyirong–Rasuwagadhi positions follow river chainage from Rasuwagadhi port within a 500 m lateral band excluding endpoint clamping (8,344 spatially eligible residents, 5,080 with finite margins), whereas regional profiles retain their $10^8$ $m^3$ source-specific scenarios (table S9 and figs. S8 and S14) and measure geodesic distance from each initial wet-area centroid using bin widths of 5, 0.95, 0.04, 1, 0.04, 1 and 0.05 km across the seven corridors. Blue arrival and orange margin curves report unweighted bin medians (with interquartile ranges) across the shared finite-margin subset, grey dotted curves include all spatially eligible origins, and only consecutive populated bins are connected.

In the phase diagram (Fig. 3D), origin flood arrival after warning publication is plotted against arrival minus the best planned margin across paired complete-plan origins (Spearman’s rank correlation; diagonal $M = 0$), where binding en-route deadlines make the vertical axis exceed pure travel time. For the adjacent-reach inversions (Fig. 3E), we screened 203 occupied directed river or DEM-channel pairs: 80 met minimum support (at least 10 finite-margin residents across eight distinct origins per reach) and three non-overlapping pairs met both criteria of a 0–0.5 min downstream arrival increase and a $\geq 5$ min person-level median margin decrease (section S4.3).

For current intervention profiles, we assigned whole 500-m population cells to occupied 5-km river reaches. The Gyirong–Rasuwagadhi corridor uses the mean chainage of eligible resident origins in each cell, within a 500-m lateral distance; regional assignments use cell-centre projections within 1 km of the main pathway. Endpoint-clamped projections are excluded. Whole-cell assignment approximates individual reach membership at boundaries and includes 8,345 of 8,354 corridor residents and 342 of 348 residents in Riwu south. These are profile-assignment counts, whereas the margin diagnostic above uses individual-origin projections and therefore has a different eligible subset. The remaining residents stay in corridor-wide totals. Within each draw, we sum completions in a reach and divide by its fixed population before calculating ensemble means and percentiles. Empty reaches remain unfilled (section S5.3 and fig. S17).

### ***Monte Carlo design and sensitivity analysis***

We evaluated 2,600 matched parameter draws per ensemble. We sampled the walking-speed multiplier from Uniform [0.75, 1.25], baseline preparation from Uniform [60, 240] s, resident warning-delivery delay from Uniform [0, 120] s, and warning-mobilised shuttle fleet size from Discrete Uniform {0, …, 8}. Population and hydraulic inputs remain fixed within each scenario. For each scenario, we summarised completion across draws. For intervention gains, we calculated the difference in completion within each matched draw and reported the mean and 2.5th–97.5th percentiles of those differences. These intervals describe variation across the specified parameter ranges (section S5.1 and table S6).

We assessed sensitivity to hydrodynamic output-step timing, regional release volume and hydraulic parameter sets, and local-awareness radius (figs. S14–S20). Within each scenario, Spearman correlations relate the four sampled parameters to completion and paired guidance gains following global model-uncertainty and sensitivity auditing principles (*76*). These analyses retain the same draw identifiers and distinguish parameter associations from the absolute intervention gains.

To test robustness along the Gyirong–Rasuwagadhi corridor across destination definitions, warning times, walkable terrain slopes, behavioural priors and road bottlenecks, we ran five perturbation experiments using the first 64 matched parameter draws across the three warning and guidance arms (fig. S21): (i) expanding required dry-ground destinations to 50, 100 and 150 m outside the flood footprint; (ii) evaluating warning publication at 240, 600, 840, 1,380, 1,800 and 2,330 s (4, 10, 14, 23, 30 min and 38 min 50 s) under first-contact and preceding-frame deadlines; (iii) conditioning completion on residents with candidate-route support ($N = 6,025$) and those with a complete walking route ($N = 5,893$) while restricting off-road walkable slopes from the 35° emergency upper limit to 30°, 25° and 20° (general-population thresholds), and increasing the terrain-access and road-snap limits from 45 and 75 m, respectively, to 150 m at ≤35°; (iv) varying non-local route familiarity (0.20 and 0.80), perceived arrival scaling (0.7× and 1.3×) and household preparation (Uniform[120, 600] s); and (v) setting road speeds at the three highest-demand corridor bottlenecks to 60% or 40% of their reference values, complemented by matched 64-draw counterfactuals for engineered 35°–60° hillside stairways and 90–120 m upslope building exits (fig. S22 and section S5.9).

Local-awareness simulations provide a separate response setting. Residents respond to a valid flood cue within 150 m, using their local information and resources without warning-mobilised shuttles or peer information. Radius diagnostics use 50 and 300 m with the first 64 parameter draws; a separate repeatability check uses 64 draws with three behaviour seeds (section S5.6). The local-awareness and warning settings retain their respective activation and resource rules.

Simulation outputs were verified for cohort conservation, group integrity, vehicle capacity constraints and deadline compliance across all six regional warning arms (+240, 0 and −360 s under both information policies; 2,600 paired draws per positive-exposure scenario, including all 327,600 run summaries in the regional volume series) and the local-awareness and Gyirong–Rasuwagadhi ensembles (sections S5.1 to S5.7).

# Supplementary Text

## S1. Disaster retrospective analysis

### *S1.1. Simulated and observed flood arrival times*

We assembled the compiled flood-arrival chronology for 11 named locations along the Gyirong–Rasuwagadhi (Bhote Koshi–Trishuli) corridor, together with the event-map reference time (table S1). Seismic records, imagery and numerical reconstruction provide timing evidence. The six locations labelled in Fig. 2A form a subset of this register.

### *S1.2. Evidence coverage and data limitations*

We combined source observations, seismic records, environmental analyses, event reconstruction, and regional scenarios. Table S2 summarises how each contributes to the analysis and provides information necessary to extend its interpretation.

### *S1.3. Pre-failure glacier activity and rock fracture characteristics*

Remote sensing images acquired at multiple times before the ice–rock avalanche show that the glacier in the source area was active and that several fractures were visible in bedrock exposed beyond the snow and ice cover. Some fractures showed clear signs of opening. Comparison of pre- and post-failure imagery shows that the main fracture identified before the event broadly coincided with the boundary of the main collapse area mapped after the event, indicating that the fracture controlled the main boundary of the collapse area.

### *S1.4. Source and runout elevation changes*

The DEM difference map shows net surface lowering in the collapse source and elevation gain in the downstream depositional areas (fig. S3).

### *S1.5. Meteorological background and precipitation estimates*

Meteorological analyses used ERA5-Land air temperature, MOD11A1 daytime land-surface temperature, IMERG precipitation and the atmospheric-model ensemble described in table S7 (fig. S4).

### *S1.6. Seismic record and catalogue time reference*

Additional seismic processing used the AM.R3B1E.00.EHZ vertical-component MiniSEED record and its StationXML response metadata.

#### *Seismic processing*

The KKN record and its interpretation were reported by Guo et al. (*2*) (their figure 3, panels a and b). Here we present AM.R3B1E.00.EHZ (100 Hz; fig. S5), using the waveform, spectrogram, band-mean PSD and RMS procedures described in Supplementary Method S1 of Guo et al. (*2*). StationXML response removal used a 60 dB water level and pre-filter corners of 0.005, 0.01, 40 and 45 Hz. The background interval was 10:00–22:00 UTC on 25 August 2026; band-mean PSD was computed before bandpass filtering and expressed relative to the median background decibel level. Windowed measures were assigned to window centres.

We use these records to place ground motion on the event timeline. Zero-phase filtering and centred windows include later samples, so the analysis is retrospective. Source-release timing requires propagation correction; operational CRU timing also includes detection latency, warning delivery and route availability.

### ***S1.7. Numerical reconstruction of the 26 August 2026 China–Nepal event***

We reconstructed the China–Nepal event using two models for successive stages of the cascade. The upstream avalanche–debris-flow stage extends 27 km from the source to around 6 km downstream of Gyirong Port and uses a coupled water–sediment–ice model enhanced from Wang et al. (*65*). This model represents ice melting, bed erosion and deposition, and interactions between the moving mixture and the channel bed during the transition from rock–ice avalanche to debris flow and sediment-laden flood. The downstream sediment-laden flood stage, covering the remaining 129 km of river channel in Nepal to Mugling (156 km total domain; fig. S6A), uses the shallow-water hydro-sediment-morphodynamic (SHSM) model of Hu et al. (*66*). It represents non-uniform sediment transport, entrainment, deposition and hindered settling in the sediment-laden flood.

#### *Model inputs and numerical results*

The two-stage numerical reconstruction covers 156 km from the collapse source to Mugling Village in Nepal. Using the 02:52 UTC event reference on 26 August 2026, the reconstruction represents an avalanche with a nominal release volume of $9.39 \times 10^7$ $m^3$; the source-volume estimate carries an uncertainty of $\pm 1.24 \times 10^7$ $m^3$. The collapsed material has a reported mass of $1.16 \times 10^{11}$ kg, including about $2.02 \times 10^{10}$ kg of ice (17.3% by mass). Geometry and volume were derived from pre-event and post-event digital elevation models. The reconstruction started from a steady flow field. The upstream model used an unstructured mesh with a nominal resolution of 10 m. Time-dependent discharge, water level and sediment flux from the upstream stage supplied the boundary conditions for the downstream stage. Table S3 records the model inputs and stage definitions.

We compared the reconstructed backflow at the Dongling Tsangpo–Gyirong Tsangpo confluence, deposition near Gyirong Port and flood-front progression against available event reports (fig. S6). In the reconstruction, the debris flow reached Gyirong Port at approximately 02:59 UTC, 7 min after release, with local velocity of about 45 m $s^{-1}$ and maximum flow depths exceeding 60 m (fig. S6A, C). Part of the flow propagated approximately 2 km upstream into the Gyirong Tsangpo, and mean sediment deposition near Gyirong Port exceeded 15 m (fig. S6B). The simulated sediment-laden flood reached Syabrubesi hydrological station at 03:12 UTC (20 min after release), with a maximum velocity of about 40 m $s^{-1}$, and subsequently reached Betrawati at 04:00 UTC (68 min) and Malekhu at 05:56 UTC (184 min). Farther downstream along the 129-km Stage-2 channel reach, the reduced channel slope slowed propagation towards Mugling (156 km from the source, ~135 km downstream of Gyirong Port), where the simulated front arrived at 08:24 UTC (332 min after release), closely matching recorded downstream arrivals (PBIAS = 1.50%; fig. S6D and table S1).

## **S2. Missing persons, search and rescue, and early warnings**

Times in this news section are quoted as Nepal Standard Time (UTC+5:45), unless UTC is explicitly stated. On 26 August 2026, a flash flood entered Nepal through the Bhotekoshi River in Rasuwa District and propagated downstream through the Trishuli and Narayani rivers. Nepal’s National Disaster Risk Reduction and Management Authority (NDRRMA) traced the flood to an ice–rock avalanche in the upper Lhende Khola catchment near Langtang Lirung. Its reconstruction places the flood at the Rasuwagadhi border crossing at about 08:45 local time, seven to eight minutes after the initial event (*77, 78*). This rapid arrival left little time for warnings near the border, while the flood’s downstream travel gave authorities more time to alert communities farther along the river.

### *Missing persons and search and rescue*

On 7 September, Radio Nepal reported (*79*) that Nepal’s Department of Tourism had listed 587 foreign tourists from 34 countries as missing, including 329 women, 256 men and two people whose gender was unspecified. India accounted for the largest group, with 184 people. Many of those affected were travelling for the Kailash Mansarovar pilgrimage or Janai Purnima observances. The department also reported 188 Nepali tourists and support personnel missing, including pilgrims, people assisting foreign visitors, and non-local corridor workers along border trade and hydropower facilities. At the time of reporting, 307 foreign tourists had been rescued, and contact had been restored with seven people who had previously been unreachable (*79*).

An NDRRMA update reported on 5 October 2026 recorded 5,285 people missing, 13,795 rescued and 1,455 deaths (*77*). Radio Nepal separately reported 587 foreign tourists and 188 Nepali tourists and accompanying support personnel missing in September. Because the September tourist figures include people who were later rescued or contacted and use different reporting dates and population definitions, we do not subtract them to derive an adjusted total; instead, we cite the official NDRRMA totals (1,455 deaths and 5,285 missing) solely as aggregate event context. The news reports concern casualties and missing persons across the wider reporting area, whereas the simulation follows 8,354 exposed permanent residents and recorded exit from the modelled hazard footprint, so these figures cannot serve as direct validation of modelled non-completion.

### *Early warnings and downstream flood propagation*

The Flood Forecasting Division’s technical report (*78*) records receipt of flood information at 09:00 in its timeline and 09:05 in its opening account. The Syabrubesi river gauge, spelled Syaphrubesi in that report, stopped transmitting at 08:50. At approximately 09:15–09:16 (03:30–03:31 UTC), the division issued initial mass SMS alerts to riverbank areas in Rasuwa, Nuwakot, Dhading and Chitwan. Nepal Telecom and Ncell transmitted 679,295 messages. Further alerts advised people near the river, roads and markets to move to safer locations as the flood advanced (pp. 1–3) (*78*).

The flood was reported near Galchhi at 10:28 and had passed Mugling by 13:00. It reached the Narayani–Devghat area in Chitwan around 15:20, roughly six hours after the first mass alerts. At the Narayani–Devghat gauge, the river level peaked at 6.57 m at 16:00, below the preliminary forecast of about 8 m, and peak discharge was estimated at 5,850 $m^3\ s^{-1}$. Alerts continued after the initial surge because an upstream lake formed by a river blockage had only partly drained, leaving open the possibility of another release (pp. 3–5) (*78*). The official station register identifies Narayani at Devghat as station 450 (27.71° N, 84.43° E), downstream of the Devighat settlement in table S1 (*80*).

Together, the reports show how warning lead time varied along the river and why missing-person figures remained provisional. The first mass alerts followed the flood’s arrival at the border but preceded its arrival at Devghat by several hours. The number of messages sent documents the scale of the warning effort, while the reports leave open who received and acted on those messages. Establishing how many people remained missing similarly depended on reconciling rescue records, restored contacts, and identification results across agencies.

## S3. School response actions in Bidur

We used three published interviews to describe warning, movement and later assistance at the school (*50, 51, 81*). The interviews establish the reported sequence of actions (fig. S7); clock times retain the source wording where the timezone is unresolved. Complementing these published accounts of Tribhuvan Trishuli Secondary School in Bidur (~900 students evacuated ahead of ~10 m point-bar aggradation), post-event field reconnaissance by J. S. Kargel and pre- and post-event satellite comparisons in Bidur and Betrawati document a second successful school evacuation—at Modern Trinity English Boarding School in Betrawati, where telephone confirmation of upstream flooding prompted a 180 m bus ascent carrying 57 children and two teachers to dry ground seconds before inundation—and contrast inner-meander depositional burial with short-distance lateral foot escape (figs. S10 to S13 and section S5.8).

## S4. Cascading risk unit (CRU) simulation

Section S4 is organised from regional corridor context to stage-by-stage model specification. First, we summarise the geographical and hydrological settings of the seven transboundary China–Nepal catchments examined in this study (fig. S8) and define the model-relative time horizons used across event and regional runs. Section S4.1 then documents the multi-temporal satellite screening protocol used to identify candidate ice–rock sources. Section S4.2 specifies the regional D-Claw hazard-propagation simulations. Section S4.3 details the multimodal agent-based evacuation model—beginning with stage interfaces, planned-margin profiles and fixed-parameter node and bridge diagnostics (figs. S14B and S23), followed by the complete mathematical specification, symbol conventions (table S5) and parameter settings (table S6). Finally, section S4.4 documents dataset provenance across all stages (table S7).

We use seconds relative to each model’s initiation for the action analysis and retain the documented time zones of event observations. The Gyirong–Rasuwagadhi input manifest assigns upstream RESULTS00000 and the downstream files a common working zero. Upstream save times are explicit; downstream times use an inferred 300-s interval. Upstream and mixed-source coverage ends at 2,820 s, and downstream coverage at 36,000 s. Each location retains its own coverage limit; regional cases have a 14,400-s window. The main Gyirong–Rasuwagadhi analysis uses the first saved output recording hazard contact; the timing diagnostic uses the preceding saved output. These conventions bound arrival timing at the saved-output resolution. Table S8 distinguishes event-map UTC, model initiation, warning publication and receipt, and planned and executed action times.

### *S4.1. Multi-temporal satellite source identification*

#### *Image-screening protocol*

We used multi-temporal image interpretations to identify candidate ice–rock source areas and record visible morphology, image dates and source-to-valley connections. M-C labels identify areas meeting the specified morphological conditions; unresolved cases retain their review labels. LLM-assisted screening and subsequent image review provide a candidate-source inventory. Separate identifiers link each candidate geometry and hydraulic release to its own inputs. Resident decisions in the evacuation experiments are generated by the rule-based action model.

The source-screening inventory contains 745 unique spatial cores, 1,490 dated image reviews and 57 candidate-source polygons meeting the M-C conditions. Inherited coverage is counted once: 30 cores, 60 dated reviews and two B08 polygons originated in the B06 register. The inventory covers Gyirong and the regional source areas. M-C records morphological support for further assessment; the exposed population is determined separately for each hydraulic scenario.

The Sentinel-2 acquisition pairs were 3 November 2025 and 19 September 2026 for B03; 21 October 2025 and 16 September 2026 for B04 and B01; 17 November 2025 and 18 September 2026 for B02; 12 November 2025 and 8 September 2026 for B07 and B06; and 14 November 2025 and 20 September 2026 for new B08 coverage. Inherited B08 records retain the B06 image pair. The inventory therefore combines pre-event and post-event imagery. We retained the dated screening protocols, image-acquisition records, candidate geometries and visual-review ledgers. The B01 protocol is GYIRONG-B01-MC-v1.1-20260924, with corresponding regional protocols and original-source SHA-256 fingerprints. The archived second-review records identify AI reviewers. Structured review cards follow portable schema MC-VISUAL-PORTABLE-v1.0-20261023 across ICE_STEEP_RELEASE, ROCK_INITIATED_ICE_COUPLED and LOW_ANGLE_GLACIER_DETACHMENT; because exact commercial LLM snapshot versions, raw prompt transcripts and formal inter-rater reliability statistics from initial passes were not preserved in project archives, formal M-C admission rests on audited human visual review. LLMs also assisted with data-processing scripts. The tools used in this study included GPT-6.2 Astra (OpenAI) and Gemini Carbon (Google). The authors verified the code and the analyses.

## ***S4.2. Disaster simulation***

### *Source-specific regional scenario register*

The source-specific scenario dataset contains seven working basins and twelve hydraulic scenarios: B02, B03, B04, B07 and B11 each have K10 and L01 records, while B06 and B08 each has a K10 record. B09 and B10 are excluded. Nine scenarios contain exposed residents. B03_K10, B11_K10 and B11_L01 have zero exposed residents and hence undefined completion rates. K10 and L01 denote hydraulic parameter sets rather than warning conditions. The scenario register (table S9) underpins Fig. 3C–F and fig. S14; the release-volume series is described in section S5. Port names provide geographic orientation, with source and release identifiers retained for input tracing.

We evaluated the twelve D-Claw source scenarios over 14,400 s. Product summaries, checked against their manifest hashes, specify releases of $10^8$ $m^3$ for ten scenarios and $2 \times 10^5$ $m^3$ for the two B11 scenarios. All nine scenarios with exposed residents use $10^8$ $m^3$. K10 and L01 identify the supplied parameter sets. These regional experiments assess prescribed releases, while the image inventory records candidate source morphology and source-to-valley connections.

The event reconstruction provides flow depth, local velocity and flood-front position through time. We compared simulated progression with reported arrivals at Gyirong Port, Syabrubesi, Betrawati, Malekhu and Mugling (fig. S6D). Maximum-depth and threshold-arrival products were transferred to a 30 m action grid using whole-cell coverage checks. Regional arrivals record first crossing of 0.1 m depth within four hours. Gyirong retains the output-step bounds, local output horizons and clock convention described above. Paired action experiments use identical hydraulic inputs and route-closure rules, allowing changes in completion to be attributed to the specified warning or guidance intervention within the model.

### ***S4.3. Evacuation model***

*Model architecture, input coupling and diagnostic protocols*

The evacuation simulator couples externally supplied hydrodynamic depth and arrival fields one-way—without flow feedback—to a multimodal, group-coordinated agent-based model (*36, 69*). Synthetic residential cohorts combine 2025 GHS-POP R2023A counts (3 arc-second) with 2026 WorldPop R2025A v1 age–sex proportions (30 arc-second) snapped to 30 m grid centres, retaining 8,354 permanent residents across 4,554 exposed origins along the Gyirong–Rasuwagadhi corridor. Fixed seeded ordering partitions co-located residents into sharing groups of at most four, matching dependent children one-to-one with eligible adults and holding person identifiers, coordinates, care needs and vehicle assignments invariant across paired draws. Movement combines OpenStreetMap roads, buildings and barriers (snapshot 20 October 2026, 20:23:47 UTC) with eight-neighbour 30 m DEM terrain links (requiring both orthogonal neighbours for diagonal steps; ESA WorldCover 2021 v200 classes 30, 40, 60 and 100, plus classes 10, 20 and 50 at slopes ≤35° where elevation and hazard data are valid, excluding water and snow/ice; table S7). Vehicles and waiting are represented explicitly; road-capacity queues and post-commitment online rerouting are omitted (road-slowdown sensitivity in section S5.7).

Along the Gyirong–Rasuwagadhi corridor, the 2,600-draw ensemble evaluates first-contact deadlines under reference warning publication at model $t$ = 2,330 s (38 min 50 s) versus +240 s (34 min 50 s earlier), aligned to the 03:30–03:31 UTC SMS dispatch window via a river proxy 125 m from Rasuwagadhi (85.3771° E, 28.2764° N; first 1 m depth rise at $t$ = 440.1 s matched to 02:59 UTC port impact plus 31.5 min gives 2,330.1 s, rounded to 2,330 s; step/window bounds 2,290.1–2,360.1 s), followed by sampled resident delivery delays (*78*). Regional source-specific and volume series test publication at +240, 0 and −360 s under limited route information and route guidance (guidance reveals existing walking, bicycle, motorcycle and shuttle templates without adding roads or vehicles). On the Fig. 2A map, the third time field reports a deterministic walking-only latest-departure diagnostic (median within 1 km, 30-s buffer, excluding delivery, preparation, care and vehicles). In Fig. 3B–E, fixed-parameter guided profiles (publication = receipt at 2,330 s along Gyirong–Rasuwagadhi and 240 s regionally) use Rasuwagadhi chainage or geodesic distance from initial wet-area centroids with bin widths of 5, 0.95, 0.04, 1, 0.04, 1 and 0.05 km across Gyirong–Rasuwagadhi, Purang–Hilsa, Lizi–Korala, Zhangmu–Kodari, Riwu north, Riwu south and Chentang–Kimathanka, respectively; Fig. 3D plots arrival against arrival minus best planned margin across finite-margin origins.

In Fig. 3A, the numbered corridors run from west to east over shaded relief from the 30 m Copernicus digital elevation model. The star marks the Gyirong–Rasuwagadhi event. In Fig. 3C, solid and dashed outlines distinguish the K10 and L01 footprints, respectively. The fixed-parameter comparison in Fig. 3D includes 5,081 of 8,354 exposed residents along Gyirong–Rasuwagadhi and 1,591 residents across the regional corridors. The distance criteria in Fig. 3B retain 5,080 of the 5,081 residents with finite margins. In Fig. 3F, the regional comparisons use limited information at +4 min and route guidance at +4, 0 and −6 min, with −6 min assuming information before initiation. The event ensemble uses no warning, publication at 38 min 50 s and publication at +4 min.

For Fig. 3E, screening 203 adjacent occupied reach pairs (1 and 5 km bins on Gyirong–Rasuwagadhi; 0.25, 0.5 and 1 km within 500 m of the directed Riwu-south channel; 0.05 and 0.1 km geodesic bands in Riwu north) yielded 80 pairs meeting support thresholds (≥10 finite-margin residents across ≥8 origins per side) and three non-overlapping pairs with 0–0.5 min downstream arrival increase alongside ≥5 min person-level margin loss: Gyirong–Rasuwagadhi 71–72 versus 72–73 km (63/98 vs 55/70 finite/eligible residents; arrivals 96.2/96.2 min; margins +91.3/+85.8 min), Riwu south 30–30.5 versus 30.5–31 km (17/30 vs 10/16; arrivals 3.9/4.0 min; margins −11.0/−91.3 min; geodesic distances 24.3/24.6 km, within the 24–25 km Fig. 3C5 bin plotted at 24.6 km containing 31/65 finite-margin residents at 25/53 origins with origin-median margin −67.7 min, IQR −93.6 to −11.0 min), and Riwu south 43.5–43.75 versus 43.75–44 km (10/13 vs 10/13; arrivals 11.6/11.8 min; margins −8.3/−33.2 min; geodesic 30.1/30.0 km). Single-bridge tests (figs. S1 and S23, seed 1701) close one mapped bridge at a time 70 s after publication (2,400 s along Gyirong–Rasuwagadhi; 310 s in 100-million-$m^3$ regional runs, where tested bridges in Riwu north [3] and Riwu south [2] gave zero change, Zhangmu’s sole matched bridge was already closed, Lizi and Chentang had no route-matched bridges, and Purang had zero exposure).

Archived fixed-parameter diagnostics (36 Gyirong–Rasuwagadhi runs across two information policies, three receipt times, three seeds and two output-step conventions; 162 regional runs across nine positive-exposure cases; plus 27 virtual river-node targeted-alert runs detecting first contact at 160.0, 190.0 and 230.0 s at nodes U01–U03 for three fixed 500-m receiver cells of 64, 98 and 77 residents, union 239, under seeds 1701–1703; fig. S14) are retained separately from the 2,600-draw ensemble (section S5; figs. S15–S20). Output verification confirmed person-ID conservation, input hashes, group integrity, seat limits, deadline compliance and exact 8,354-person state/timestamp reproduction under a model-zero full-receipt override, treating seeds, parameter draws and hydraulic scenarios as distinct replication units (*82–84*). Table S5 summarises core notation; Equations (S6)–(S33) specify the three model modules.

For the targeted alerts in fig. S14B, we fixed the 500-m recipient cells before comparing scenarios. We used route guidance and behaviour seed 1701. Each virtual monitoring site triggered alerts in all three selected cells at its first wet output step, leaving the reference alert unchanged elsewhere. Sending the U01 alert only to the Timure cell reproduced the gain of 10 completions in that cell. We evaluated these triggers separately from the prescribed notification times in fig. S14C and D. The regional results were identical across the three seeds. K10 and L01 represent alternative hydraulic scenarios, so their exposed populations were kept separate.

### *Module 1: Hazard deadlines, terrain–road network and multimodal route templates*

Across the exposed cohort of $N = \sum n_g$ residents (8,354 along Gyirong–Rasuwagadhi; other corridors retain fixed cohorts), a supported grid cell $x \in \Omega_s$ enters the hazard footprint ($I_x = 1$) when maximum depth $h_x \geq 0.1$ m or arrival $a_x \geq 0$ (negative codes mark cells never reached). With safety buffer $\delta = 30$ s and local coverage horizon $H_x \leq H$, operational cell, link and node passage deadlines on the combined movement graph $G$ are (*36, 37, 41*):

$$I_x = \mathbf{1}(h_x \geq 0.1\text{m} \vee a_x \geq 0),\ D_x = \begin{cases} min(a_x - \delta, H_x), & I_x = 1,\ a_x \geq 0,\ x \in \Omega_s, \\ H_x, & I_x = 0,\ x \in \Omega_s, \\ -\infty, & \text{otherwise.} \end{cases} \tag{S6}$$

$$D_e = min_{x \in Q(e)} D_x, D_v = min_{x \in Q(v)} D_x \tag{S7}$$

$$G = (V_{\text{road}} \cup V_{\text{terrain}} \cup V_{\text{origin}},\ E_{\text{road}} \cup E_{\text{terrain}} \cup E_{\text{interface}}) \tag{S8}$$

where $Q(e)$ and $Q(v)$ denote grid cells intersected by link $e$ and node $v$ ($-\infty$ encodes unsupported geometry, and link closures are irreversible). Over planimetric edge length $L_e$ with endpoint elevations $z_u$, $z_v$ and absolute grade $s_e$, baseline walking speed adapts anisotropic exponential grade decay (*71, 85*) ($v_0 = 0.8$ m $s^{-1}$, $k = 3$; $f_e = 1$ on roads and 0.7 on walkable terrain; pushing baseline 0.6 m $s^{-1}$), and candidate templates from start $a$ to dry destination set $D$ outside the footprint minimize baseline travel time via multi-source reverse Dijkstra search (*73*):

$$s_e = \frac{|z_v - z_u|}{L_e}, \; v_e^{(0)} = v_0 f_e \exp(-k s_e), \tau_e^{(0)} = \frac{L_e}{v_e^{(0)}} \tag{S9}$$

$$r_{a,\mathcal{D}}^{*} = \operatorname{argmin}_{r:a \to \mathcal{D}} \sum_{e \in r} \tau_e^{(0)} \tag{S10}$$

In Monte Carlo draw $b$, common multiplier $\alpha_b$ scales age-conditioned individual walking speeds ($v_{ib} = \alpha_b v_{i0}$; baseline classes 0.5, 0.8 and 1.1 m $s^{-1}$), carrying a dependent scales caregiver speed by $\gamma_i = 0.85$ across independently moving members $I_g$, and group preparation combines maximum member preparation with coordination ($P_{\text{coord}} = 30$ s) and per-care-pair setup ($P_{\text{care}} = 30$ s):

$$v_i^{(b)} = \alpha_b v_i^{(0)}, \; v_g^{(b)} = min_{i \in \mathcal{I}_g} \left( v_i^{(b)} \gamma_i \right), \gamma_i = \begin{cases} 0.85, & i \text{ is carrying a dependent,} \\ 1, & \text{otherwise.} \end{cases} \tag{S11}$$

$$P_g = max_{i \in g} P_i + P_{\text{coord}} \mathbf{1}(n_g > 1) + P_{\text{care}} n_g^{\text{pair}} \tag{S12}$$

Runtime traversal scales walking/pushing arcs by $v_g$ and motorized arcs from 5 m $s^{-1}$ edge caches (current motorcycle and shuttle speeds: 5 and 3 m $s^{-1}$), defining multimodal exit times $t_{g,o}^{\text{exit}}$ from decision time $t$ across walking, bicycle (fetch $T_{\text{fetch,bike}}$), private motorcycle (pickup access $t_g^{\text{pickup}} = t + \tau_g^{\text{access}}$, fetch 60 s, boarding 15 s, capacity 2) and warning-mobilised shared shuttles (mobilization $T_{\text{mobilize}} = 60$ s, vehicle pickup $t_{\text{vehicle,pickup}} = t_{\text{dispatch}} + \tau_{\text{dispatch}}$, loading $T_{\text{load,0}} = 20$ s plus $T_{\text{load,person}} = 2$ s per passenger, capacity 6) (*70, 86*):

$$\tau_{g,e} = \tau_e^{(0)} \frac{0.8}{v_g} (e \text{ walking or pushing}), \; \tau_{g,e}^{\text{motor}} = \tau_e^{(0)} \frac{5}{v_{\text{motor}}} \tag{S13}$$

$$t_{g,o}^{\text{exit}} = t + \tau_g^{\text{walk}}, \; t_{g,o}^{\text{exit}} = t + T_{\text{fetch,bike}} + \tau_g^{\text{bicycle}} \tag{S14}$$

$$t^{\text{dispatch}} = max\{t, \, min_{g \in \mathcal{G}_o} t_g^{\text{issue}} + T_{\text{mobilize}}\},$$

$$t^{\text{depart}} = t^{\text{board}} + T_{\text{load,0}} + T_{\text{load,person}} \sum_{g \in \mathcal{G}_o} n_g \tag{S15}$$

### *Module 2: Warning activation, route knowledge, behavioural choice and resource allocation*

Official warning publication at advance $A$ before $t_{\text{ref}}$, resident delivery delay $d_g$, interpretation and group preparation define group readiness $t_g^{\text{ready}}$, whereas the no-warning local-awareness arm activates upon the earliest unbuffered flood arrival within observation radius $R_{\text{obs}} = 150$ m (*34, 86*):

$$t_{\text{issue}} = t_{\text{ref}} - A, \; t_g^{\text{receive}} = t_{\text{issue}} + d_g, \; t_g^{\text{ready}} = t_g^{\text{receive}} + t_g^{\text{interpret}} + P_g \tag{S16}$$

$$t_g^{\text{cue}} = min_{x \in \mathcal{C}_g} a_x, \mathcal{C}_g = \{x: \|x - x_g\| \le R_{\text{obs}}, \, h_{max,x} \ge 0.1\text{m}, \, 0 \le a_x \le H\} \tag{S17}$$

Mode/template knowledge $K_{gm}(t)$ holds when revealed by delivered guidance ($M_g^{\text{unguided}} = \emptyset$; $M_g^{\text{guided}}$ = {walk, bicycle, motorcycle, shuttle}), contained entirely within $R_{\text{obs}}$, or known via seeded household familiarity ($U_{h(g),m} < 0.5$). Both information policies share unbiased model deadlines ($\hat{D}_k = D_k$) and time-perception scale $\eta = 1$ ($\tilde{t}(\tau; t) = \tau$ for $\tau \leq t$, else $t + \eta(\tau - t)$), yielding forecast margin $\hat{M}_{go}$ (distinct from the horizon-bounded execution margin in eq. S27) and stage-deadline coverage indicator $F_{go}$ across stages $S_{go}$:

$$
\begin{gathered}
K_{gm}(t) = \mathbf{1}[m \in \mathcal{M}_g(t) \\
\vee \; max_{v \in r_{gm}} \|x_v - x_g\| \leq R_{\text{obs}} \\
\vee \; U_{h(g),m} < p_{\text{familiar}}],
\end{gathered}
\tag{S18}
$$

$$
\hat{M}_{go} = min_{k \in \mathcal{K}_{go}^{\text{reported}}} \left( \hat{D}_k - \tilde{t}_{go,k} \right), \; F_{go} = \mathbf{1} \left( \sum_{s \in \mathcal{S}_{go}} q_s = |\mathcal{S}_{go}| \right) \tag{S19}
$$

Candidate options passing knowledge, unclosed local-observation and nonnegative known-margin screens ($K_{gm} = 1$, $O_{go}^{\text{closed}} = 0$, $\hat{M}_{go} \geq 0$; incomplete forecasts remain eligible via penalty $\lambda_{\text{unknown}} = 30$ s) are ranked by generalized cost $C_{go}$, combining perceived remaining duration $\hat{T}_{go}$, logistic urgency $u_{go}$ from remaining origin budget $B_g = \hat{D}_g - t$ ($u_{go} = 0$ if unknown; $w_u = 1$), and prior neighbour modal share $p_{gm}^{\text{peer}}$ within $T_{\text{memory}} = 120$ s and $R_{\text{obs}} = 150$ m ($\lambda_{\text{peer}} = 30$ s) (*32, 34, 86*):

$$
p_{gm}^{\text{peer}} = \frac{\#\{j \in \mathcal{P}_g(t) : m_j = m\}}{|\mathcal{P}_g(t)|} \tag{S20}
$$

$$
\begin{gathered}
B_g = \hat{D}_g - t, \hat{T}_{go} = \eta(t_{go}^{\text{exit}} - t) \\
u_{go} = \left[ 1 + \exp \left\{ \text{clip} \left( \frac{B_g - \hat{T}_{go}}{s_u}, -50, 50 \right) \right\} \right]^{-1}
\end{gathered}
\tag{S21}
$$

$$
C_{go} = \hat{T}_{go} + \lambda_{\text{unknown}}(1 - F_{go}) + w_u u_{go}(T_{\text{wait}} + T_{\text{fetch}}) - \lambda_{\text{peer}} p_{gm}^{\text{peer}} \tag{S22}
$$

Intact groups compete for finite vehicle seats ($\sum n_g \leq \text{Capacity}_o$), rejecting shared offers dominated by autonomous options ($C_{go}^{\text{shared}} > C_g^{\text{ind}} = \min C_{go}$). Disjoint feasible offers ($G_o \cap G_{\text{allocated}} = \emptyset$, $R_o \cap R_{\text{used}} = \emptyset$; one one-way trip per vehicle) are allocated deterministically by priority key($o$) ($P_o = 0$ if serving a group lacking an autonomous option, else 1), with unmatched groups retrying every $\Delta t_{\text{retry}} = 30$ s up to patience $T_{\text{patience}} = 120$ s:

$$
key(o) = \left( P_o, \; \frac{\sum_{g \in \mathcal{G}_o} n_g C_{go}}{\sum_{g \in \mathcal{G}_o} n_g}, \; -\sum_{g \in \mathcal{G}_o} n_g, \; \text{ID}_o \right) \tag{S23}
$$

$$
\begin{gathered}
t_g^{\text{stop}} = min(t_g^{\text{ready}} + T_{\text{patience}}, \hat{D}_g), \\
t_g^{\text{next}} = min(t + \Delta t_{\text{retry}}, \; t_g^{\text{stop}}, \; t_{\text{next announced message}})
\end{gathered}
\tag{S24}
$$

### *Module 3: Stage execution checks, protection-time margins and paired Monte Carlo evaluation*

Committed plans advance cumulatively across hold (preparation, retrieval, waiting, loading) and movement segments up to global horizon $H$. Every hold and traversed link/node must clear no later than its operational deadline—entering an open link is insufficient if clearance occurs after closure—establishing the executed protection-time margin $M_{go}^{\text{exec}} = \min_k(T_{\text{available},k} - T_{\text{required},k})$ (referenced to warning receipt or cue activation; missing complete routes carry undefined rather than zero margins) and binary footprint-exit indicator $Y_{g,b,s}$ (*30, 36, 37*):

$$t_j = t_0 + \sum_{\ell=1}^{j} \tau_{g,e_\ell}, \; t_{\text{end}}^{\text{hold}} \le min(D_{\text{location}}, H) \tag{S25}$$

$$t_0 \le min(D_{v_0}, H), t_j \le min(D_{e_j}, D_{v_j}, H) \tag{S26}$$

$$M_{go}^{\text{exec}} = min_{k \in \mathcal{K}_{go}} \left[ min(D_k, H) - t_{go,k} \right] \tag{S27}$$

$$\begin{gathered} T_{\text{available},k} = min(D_k, H) - t_g^{\text{receive}}, \\ T_{\text{required},k} = t_{go,k} - t_g^{\text{receive}}, \\ M_{go}^{\text{exec}} = min_k (T_{\text{available},k} - T_{\text{required},k}), \end{gathered} \tag{S28}$$

$$Y_{g,b,s} = \mathbf{1}\{S_{g,b,s} = \text{complete}\} \tag{S29}$$

Across $B$ = 2,600 common-random-number draws (*75*) sampling walking-speed multiplier, baseline preparation, warning-delivery delay and shuttle fleet (table S6 and section S5), cohort completion percentage $C_{b,s}$ (with full exposed denominator $N$ and non-completion states tracked separately) and within-draw paired guidance and warning-advance gains (net of positive $N_b^+$ and negative $N_b^-$ shared-resource movers) are:

$$\begin{gathered} \alpha_b \sim U(0.75,1.25), P_b^{\text{base}} \sim U(60,240) \text{ s}, \\ d_b \sim U(0,120) \text{ s}, F_b^{\text{shuttle}} \sim \text{DU}\{0,1,\ldots,8\}. \end{gathered} \tag{S30}$$

$$C_{b,s} = 100 \frac{N_{b,s}^{\text{complete}}}{N}, \Delta C_b^{\text{guidance}} = C_b(t_{\text{ref}}, \text{guided}) - C_b(t_{\text{ref}}, \text{unguided}) \tag{S31}$$

$$\Delta C_b^{\text{warning}}(A) = C_b(t_{\text{ref}} - A, \text{guided}) - C_b(t_{\text{ref}}, \text{guided});$$

$$\overline{\Delta C} = \frac{1}{B} \sum_{b=1}^{B} \Delta C_b, \mathcal{I}_{95} = [Q_{0.025}(\Delta C_b), Q_{0.975}(\Delta C_b)] \tag{S32}$$

Longitudinal profiles aggregate resident-weighted completion and paired gains within fixed 5-km river-chainage reaches $B_j = \{i : 5j \le s_i < 5(j + 1)\}$ ($N_j = |B_j|$, conditional 95% intervals as in eq. S32):

$$C_{j,b,s} = 100 \frac{\sum_{i \in \mathcal{B}_j} Y_{i,b,s}}{N_j}, \; \Delta C_{j,b} = C_{j,b,1} - C_{j,b,0}, \overline{\Delta C_j} = \frac{1}{B} \sum_b \Delta C_{j,b} \tag{S33}$$

### *S4.4. Data provenance*

Table S7 lists the data sources, their spatial and temporal coverage, and the role of each dataset in the analysis.

## S5. Monte Carlo experiments and sensitivity analyses

We assessed how warning and route-guidance benefits vary with resident response parameters, hydraulic timing and release scenarios. The Gyirong–Rasuwagadhi analysis uses the first-contact event baseline; regional experiments use the release-volume series. Figs. S15–S20 present scenario coverage, paired benefits, river-reach patterns, recorded outcomes and sensitivity results. Section S4 and fig. S14 document the earlier source-case experiments.

### *S5.1. Ensemble design and scenario coverage*

We evaluated 2,600 matched draws per ensemble. Sampled inputs were walking-speed multiplier, Uniform [0.75, 1.25]; baseline preparation, Uniform [60, 240] s; resident warning-delivery delay, Uniform [0, 120] s; and warning-mobilised shuttle fleet size, Discrete Uniform {0, …, 8}. Within each draw, paired arms shared residents, hydraulic fields, routes, care relationships, resource assignments and behavioural random numbers. We calculated completion differences within pairs, then summarised their means and 2.5th–97.5th percentiles. For a single scenario, the reported percentiles summarise completion across draws with the population and flood inputs held fixed. For a gain, they summarise the within-pair differences.

The regional volume series evaluates seven release volumes: 1, 10, 20, 30, 50, 70 and 100 million $m^3$. Across the six regional corridors, its 42 corridor–volume combinations comprise 21 with exposed residents and 21 with zero exposed residents in the modelled domain. The Gyirong–Rasuwagadhi event reconstruction is evaluated separately with its event-specific hydrodynamic fields and 8,354 exposed residents. Five additional pressure/volume tests labelled Rongxia in the hydraulic scenario set are retained in the coverage ledger: four had zero exposure, and one was excluded before the hydraulic simulation was complete (table S11). All five lie outside the 42 regional combinations. The regional volume series treats Riwu north and Riwu south separately. Fig. S9 maps Riwu as one basin and identifies Rongxia separately. Fig. S8E, G shows the southern and northern Riwu catchments, respectively. Counts from the two registers are not pooled (fig. S15). Table S11 records exposed populations across all 42 regional corridor–volume combinations.

Consistent with the six positive-exposure source-specific scenarios in Fig. 3F (table S9), the six regional warning arms in the release-volume series combine publication at +240, 0 or −360 s (+4, 0 or −6 min, where −360 s represents a hypothetical pre-initiation benchmark when pre-failure monitoring enables protective action before collapse) with limited route information or route guidance. We reconstructed all 327,600 run summaries (21 × 2,600 × 6) from the raw records; the maximum discrepancy from the supplied summaries was $1.42 \times 10^{-14}$. The local-awareness arm is analysed separately with its own activation and resource rules. In warning arms, action starts from warning receipt; in local-awareness arms, it starts from the modelled flood cue.

### ***S5.2. Paired benefits of warning timing and route guidance***

Along the Gyirong–Rasuwagadhi corridor, first-contact deadlines, limited route information and reference publication at 38 min 50 s yielded 51.7% completion (conditional 2.5th–97.5th percentiles, 51.0–52.6%). Guidance at the same publication time increased completion to 56.9% (56.1–58.0%), a paired gain of 5.2 percentage points (4.6–5.9). The guidance gain was positive in all 2,600 draws. With guidance fixed, publication at +4 min yielded 62.6% completion (61.9–63.0%); this 34-min-50-s advance added 5.7 percentage points (5.0–6.0). Table S10 reports the three arms and two contrasts using the same 8,354-person denominator (figs. S15C and S16D).

In the regional volume series, guidance at +4 min produced exactly zero completion gain in every draw for 20 of the 21 positive-exposure scenarios; the Riwu south 100-million-$m^3$ case gained 0.25 percentage points (0–0.86). With publication at −6 min, gains reached 11.6 points (2.5–24.0) at Zhangmu–Kodari for 20 million $m^3$ and 9.5 points (3.0–16.4) at Riwu north for 100 million $m^3$. With guidance fixed, advancing publication from +4 to −6 min added 87.0 points (72.4–95.5) for 134 residents at Riwu north and 86.8 points (46.5–95.4) for 43 residents in the Lizi–Korala 70-million-$m^3$ case. Route guidance therefore becomes more effective when sufficient action time is available. The −6-min scenario assumes information is available before model initiation.

### ***S5.3. River reach summaries***

We assigned whole 500-m population cells to occupied 5-km reaches. Along the Gyirong–Rasuwagadhi corridor, assignment uses the mean chainage of eligible resident origins within each cell, retaining projections within 500 m of the river and excluding endpoint-clamped projections. Regional assignments use cell-centre projections within 1 km of the main axis, also excluding endpoint clamping. Whole-cell assignment approximates individual reach membership where cells cross reach boundaries. For each draw, we sum completions within a reach, divide by its fixed population, and then calculate means and percentiles across draws. Empty reaches remain unfilled. Gyirong–Rasuwagadhi chainage starts at the port; regional chainage starts at the upstream endpoint of the modelled main pathway (fig. S17).

The longitudinal profiles include 8,345 of 8,354 Gyirong–Rasuwagadhi residents and 342 of 348 Riwu south residents. The nine omitted corridor residents occupy four cells whose projections fall at the river-line endpoint more than 3.2 km from the line. The six omitted Riwu south residents occupy two cells more than 11.5 km from the main axis. All remain in corridor-wide totals. Lizi, Zhangmu, Riwu north and Chentang retain all 239, 121, 134 and 725 residents, respectively. Purang has zero exposed residents in this series and hence an undefined completion rate. The separate planned-margin profiles use individual-origin projections, yielding 8,344 eligible corridor residents, of whom 5,080 have finite margins. This differs from the 8,345 people assigned as whole population cells to intervention profiles. In Riwu south, the 10–15 and 15–20 km reaches contain 3 and 220 residents, respectively: 223 of the 342 profile-assigned residents (65.2%), while all 348 remain in corridor-wide totals. The individual-origin planned-margin profiles are shown in Fig. 3B and C5; their fixed-run protocol and local comparisons are described in section S4.3.

We distinguish exact zeros from values rounded for display. Along the Gyirong–Rasuwagadhi corridor, earlier and reference guided runs have identical completion counts in every paired draw for the occupied reaches from 50 to 100 km downstream of the port; this is an exact zero gain for those tested reaches. In Riwu south, all three displayed arms have zero completions in every draw in the 10–15 and 15–20 km reaches. In Chentang, the mean earlier-warning gain is 0.0034 percentage points (conditional 2.5th–97.5th percentiles, 0–0), so a displayed 0.0 is a rounded value rather than an exact zero. We describe that effect as less than 0.01 percentage points. Empty or zero-exposure reaches have undefined rates and are not assigned zero.

For the Gyirong–Rasuwagadhi comparison in fig. S17A, we verified that the earlier fixed-seed simulations with guided warnings at +240 s matched the current ensemble. All 2,600 cached draws agreed, including 54,600 completion counts for mapped reaches and 2,600 counts for the unassigned group. Resident identifiers and coordinates also matched.

### ***S5.4. Outcome states and route connectivity***

We retained the final state of every resident to distinguish completed exit, route support, route information, care, preparation or waiting, and connection or time constraints. The Gyirong first-contact baseline records mean completion of approximately 4,321 people (51.7%). A further 2,329 people (27.9%) have unresolved candidate-route support: 2,207 residents at 1,364 distinct origins have no outgoing candidate connection, while 122 residents at 64 origins have outgoing connections but no complete escape template. Other recorded states account for the balance of the approximately 4,033 non-completions (fig. S18).

The current route cache includes DEM-based walking links as well as mapped transport connections. We verified that it is identical to the cache produced after the DEM walking update. The two route-support categories therefore describe connectivity in the represented terrain–transport graph. They are recorded before subsequent warning and movement checks and are retained separately from timing-related failures.

### *S5.5. Dependence on sampled parameters*

We calculated within-scenario Spearman correlations between each sampled parameter and completion, and between each parameter and the paired guidance gain, using the same 2,600 draw identifiers (fig. S19). For guided publication at −6 min, completion was positively associated with the walking multiplier in the Riwu south 70-million-$m^3$ case ($\rho = 0.87$), and negatively associated with preparation time in the Zhangmu–Kodari 50-million-$m^3$ case ($\rho = -0.78$). Constant outcomes were assigned an undefined correlation rather than zero.

These correlations identify the response parameters associated with variation in completion within each scenario. We interpret them alongside the absolute paired gains and their intervals (fig. S16), with parameter ranges, hydraulic inputs and population held as specified (*83*).

### *S5.6. Hydrodynamic output-step interval and local-awareness diagnostics*

We compared first-contact and preceding-output deadlines on the same two-stage hydrodynamic reconstruction fields. At reference publication 38 min 50 s, guidance increased completion by 4.9 percentage points (4.4–5.4) with the preceding-output convention and 5.2 points (4.6–5.9) with the first-contact convention. The positive guidance effect therefore persists across both saved-output timing bounds (fig. S20A).

The awareness-radius diagnostic changed the 150-m reference to 50 or 300 m using the same first 64 parameter draws. Nineteen of the 21 positive-exposure scenarios were unchanged in every matched draw. Effects occurred only at Riwu south for 70 and 100 million $m^3$. At 100 million $m^3$, mean changes were −0.27 percentage points (−0.86 to 0) for 50 m and +0.28 points (0–0.58) for 300 m. A separate diagnostic repeated 64 fixed draws with three behaviour seeds; completion ranges across seeds were zero in all 21 regional local-awareness scenarios. These checks quantify sensitivity to radius and seed within the specified local-awareness rules.

### *S5.7. Structural, connectivity and behavioural sensitivity suite along the Gyirong–Rasuwagadhi corridor*

To test robustness to destination definitions, network-connectivity thresholds, warning release times, behavioural priors and road congestion along the Gyirong–Rasuwagadhi corridor, we conducted five supplementary perturbation experiments using the first 64 matched parameter draws across the three warning and guidance arms (fig. S21). Specifically, we (i) expanded required safe destinations from the hazard-footprint boundary (0 m) to 50, 100 and 150 m exterior buffers; (ii) evaluated warning publication at 240, 600, 840, 1,380, 1,800 and 2,330 s under both first-contact and preceding-output deadlines; (iii) conditioned completion on residents with candidate-route support ($N = 6,025$) and those with a complete walking route ($N = 5,893$) and found that restricting off-road walkable terrain slopes on the re-optimised walking graph from the 35° emergency upper limit (mean 2,329.0 residents with origin or route support failures, 27.9%; 54.5%, 57.8% and 62.7% completion across the three arms) to 30°, 25° and 20° (general-population thresholds) increased support failures to 2,711.5 (32.5%), 3,144.9 (37.6%) and 3,678.5 (44.0%) and yielded guided completions of 54.5%, 52.1% and 47.2% at 38 min 50 s (58.5%, 55.7% and 50.8% at +4 min), whereas relaxing access-snap tolerances to 150 m at ≤35° yielded 2,301.0 support failures (27.5%) and 54.8%, 58.1% and 63.0% completion across the three arms; (iv) varied non-local route familiarity (0.20 and 0.80), perceived arrival times (0.7× and 1.3×) and household preparation delays (Uniform [120, 600] s); and (v) set road speeds at the three highest-demand corridor bottlenecks to 60% or 40% of their reference values.

With guided warnings at 2,330 s, the mean numbers of residents lacking origin or route support were 2,329, 2,737, 3,129 and 4,597 for buffers of 0, 50, 100 and 150 m, respectively (fig. S21A). In fig. S21C, the 14-min warning approximates the Syabrubesi gauge outage, 23 min approximates notification of the Flood Forecasting Division and 38 min 50 s is the model time aligned to the reported SMS dispatch window. Across the 64 draws, the archived network yielded 51.7%, 56.8% and 62.5% completion with limited information at 2,330 s, guidance at 2,330 s and guidance at 240 s, respectively. Re-optimising the walking graph at ≤35° yielded 54.5%, 57.8% and 62.7%. The behavioural tests used 0.50 as baseline route familiarity. All 640 paired gains were positive under first-contact deadlines, as were all 1,280 gains across both deadline conventions.

### *S5.8. Post-event field reconnaissance of geomorphic exposure and lateral escape in Bidur and Betrawati*

Post-event field reconnaissance conducted along the lower Bhote Koshi–Trishuli corridor by J. S. Kargel, paired with pre-event (January 2026) and post-event (2 September 2026) high-resolution satellite imagery (Google Earth; Map data ©2026 Google, ©2026 CNES / Airbus), provides independent ground observations of geomorphic hazard zonation, warning confirmation and local lateral escape at Betrawati (65 km from source) and Bidur (73 km from source; figs. S10 to S13). At Bidur, coarse debris-flow and hyperconcentrated-flood aggradation (~10 m thick) buried the lower storeys of Tribhuvan Trishuli Secondary School on an inner-meander depositional point bar, whereas outer-bend undercutting destroyed the adjacent motorable bridge and damaged a suspension footbridge (fig. S10). Prior upstream telephone warnings enabled school staff to evacuate ~900 students to higher ground and turn back approaching buses before bridge loss (section S3 and table S4).

The field sites at Bidur and Betrawati lie approximately 52 and 44 km downstream of Gyirong Port, respectively (table S1 and figs. S10 and S11).

At the Trishuli–Phalakhu confluence in Betrawati, overbank debris lobes buried low-terrace streets and ground storeys while buildings on adjacent valley walls (~30–220 m horizontally and ~20–50 m vertically above the channel floor) remained untouched (figs. S11 and S12). Published accounts and post-event field reconnaissance photographs document a stark behavioural contrast within the same warning window (fig. S13): whereas automated SMS messages were widely discounted along the main commercial street, the principal of Modern Trinity English Boarding School telephoned an upstream acquaintance to verify the warning and instructed the school-bus driver to drive ~180 m up an inclined side road, saving 57 children and two teachers seconds before deep burial of the school zone. For able-bodied pedestrians, experimental stair-ascent speeds (~0.35–0.55 $m\ s^{-1}$ vertical climb rate) (*57, 58*) indicate that 20–50 m of vertical hillside ascent requires ~1–2 min of climbing (~5 min total response including alert confirmation and initial movement), demonstrating how upslope building exits, cleared rock or steel hillside stairways and simple high-ground rain shelters can convert unconnected gorge origins (27.9%–44.0% of Gyirong–Rasuwagadhi residents with origin or route support failures across 35°–20° terrain thresholds; figs. S21D and S22, section S5.9) into viable minute-scale pedestrian refuges, complementing pre-event relocation for mobility-impaired residents and caregivers.

### ***S5.9. Counterfactual sensitivity to engineered hillside stairways and upslope exits along the Gyirong–Rasuwagadhi corridor***

Because the baseline movement network combines mapped OpenStreetMap ways with 30 m DEM surfaces ($\leq 35°$) and does not explicitly represent unmapped informal footpaths, engineered hillside stairways or upslope building exits, we conducted a matched 64-draw counterfactual experiment along the Gyirong–Rasuwagadhi corridor (N = 8,354 permanent residents, first-contact hydrodynamic deadlines; fig. S22). Holding the hydrodynamic fields, synthetic population, parameter draws and bicycle/motor templates fixed, we compared three terrain-intervention tiers against the same-code re-optimised $\leq 35°$ walking-graph control (ordinary local terrain access $\leq 45$ m, road snap $\leq 75$ m): (i) S1 (hillside stairways on 35°–60° slopes), which retains ordinary origin-access and road-interface rules at $\leq 35°$ while admitting non-obstacle 35°–60° cells within 220 m of exposed origins or road nodes (10,610 cells, ~9.5 $km^2$) as engineered stairways climbed at a reference vertical ascent rate of 0.45 m $s^{-1}$ (projected from empirical free-ascent inclined stair speeds of ~0.7–1.0 m $s^{-1}$ at 30°–35° stair inclination, representing an upper-bound able-bodied climb rate) (*57, 58*) (scaled by household walking-speed multipliers), providing an upper bound on steep-slope passability rather than individual staircase designs; and (ii) S2 and S3 (stairs plus 90 m or 120 m upslope exits with obstacle clearance), which additionally connect each origin directly to valid graph nodes within 90 m or 120 m (requiring dry status or $\geq 2.0$ m elevation gain at wet endpoints and $\leq 60°$ surface grade) while permitting passage across mapped obstacles and clearing 3,398 $\leq 35°$ obstacle cells within 220 m, representing idealised upper bounds whose gains combine exit geometry with obstacle clearance.

Across the four tested warning and guidance arms—reference warning at 2,330 s with limited information, 2,330 s with route guidance, earlier guided warning at 360 s and earlier guided warning at 240 s—mean footprint-exit completion on the $\leq 35°$ control was 54.5%, 57.8%, 62.4% and 62.7% (5,893 walk-supported residents; 2,334 with no outgoing origin connector and 127 connected without a complete walking route). Adding steep hillside stairways alone (S1) newly connected only 43 walk-supported residents (5,936 total; 2,334 still lacked origin connectors) and raised completion modestly to 58.2%, 60.3%, 63.0% and 63.4% (within-draw paired gains of +3.7, +2.5 and +0.7 percentage points at 2,330 s limited, 2,330 s guided and 240 s guided, mainly from faster uphill travel among 1,918 already-connected residents), showing that riverside buildings and enclosures block access to adjacent valley walls before stairways can be reached. Combining stairways with idealised upslope exits and obstacle clearance unlocked 584 additional walk-supported residents (6,477 total, reducing no-connector residents to 1,872 and saturating at 90 m with zero additional residents connected at 120 m), raising completion to 64.5%, 65.6%, 68.2% and 68.9% in S2 and 64.7%, 65.7%, 68.2% and 68.9% in S3 (+10.0, +7.9 and +6.2 percentage points in S2; +10.2, +7.9 and +6.2 points in S3) and reducing combined route-cutoff and time-budget non-completions in the 2,330 s guided arm by 96% (from 378.0 to 16.9 residents; fig. S22C, D). Even under S3, however, an average of 2,866.9 residents (34.3%) did not complete footprint exit under 2,330 s guidance—including 1,773.0 residents isolated in gorge dead-ends, 680.0 losing their departure window during preparation and 397.0 constrained by unresolved care needs—confirming that local upslope egress works complement but cannot substitute for earlier warnings, pre-event relocation and accessible vertical refuges.

## S6. Cases from Switzerland and their implications for the CRU framework

Table S12 brings together reported cases from Switzerland linking hazard monitoring, protective action and disruption of transport connections. The cases illustrate precautionary evacuation, rapid detection, and automatic closure, and prolonged access loss during cascading events. They provide comparative process and operational context for the CRU framework, linking source monitoring and protective action to the continued availability of individual transport connections.

## S7. Time definitions and numerical source tables

Tables S8 to S11 present the time conventions, source-specific scenarios, current Gyirong paired results and regional release-volume coverage used in sections S4 and S5.

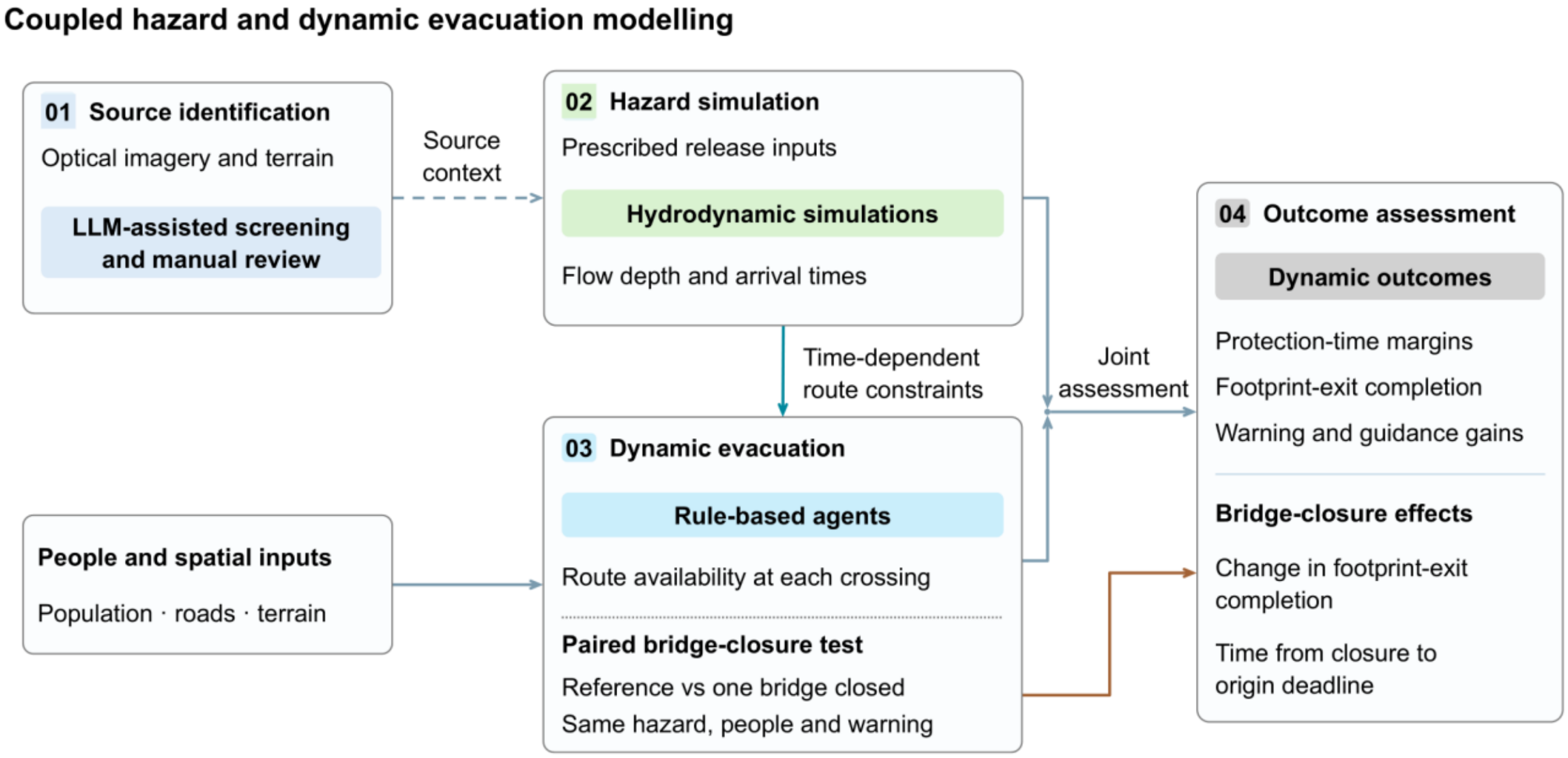

**Fig. S1. Coupled hazard and accessibility modelling.** Four stages that implement the cascading risk unit (CRU) framework. Optical imagery and terrain support source screening, while release inputs are prescribed separately for hydrodynamic simulations. Simulated flow depths and arrival times constrain route usability in evacuation modelling, enabling assessment of protection-time margins, footprint-exit completion and gains from earlier warnings and route guidance. Dashed and solid arrows indicate source context and data flow, respectively. LLM, large language model. A separate branch compares a fixed-parameter reference run with one mapped bridge closed 70 s after warning publication, holding hazard fields, residents, warning delivery, route information and other connections fixed. Its outputs are the change in footprint-exit completion and the interval from closure to affected residents’ origin passage deadlines (fig. S23).

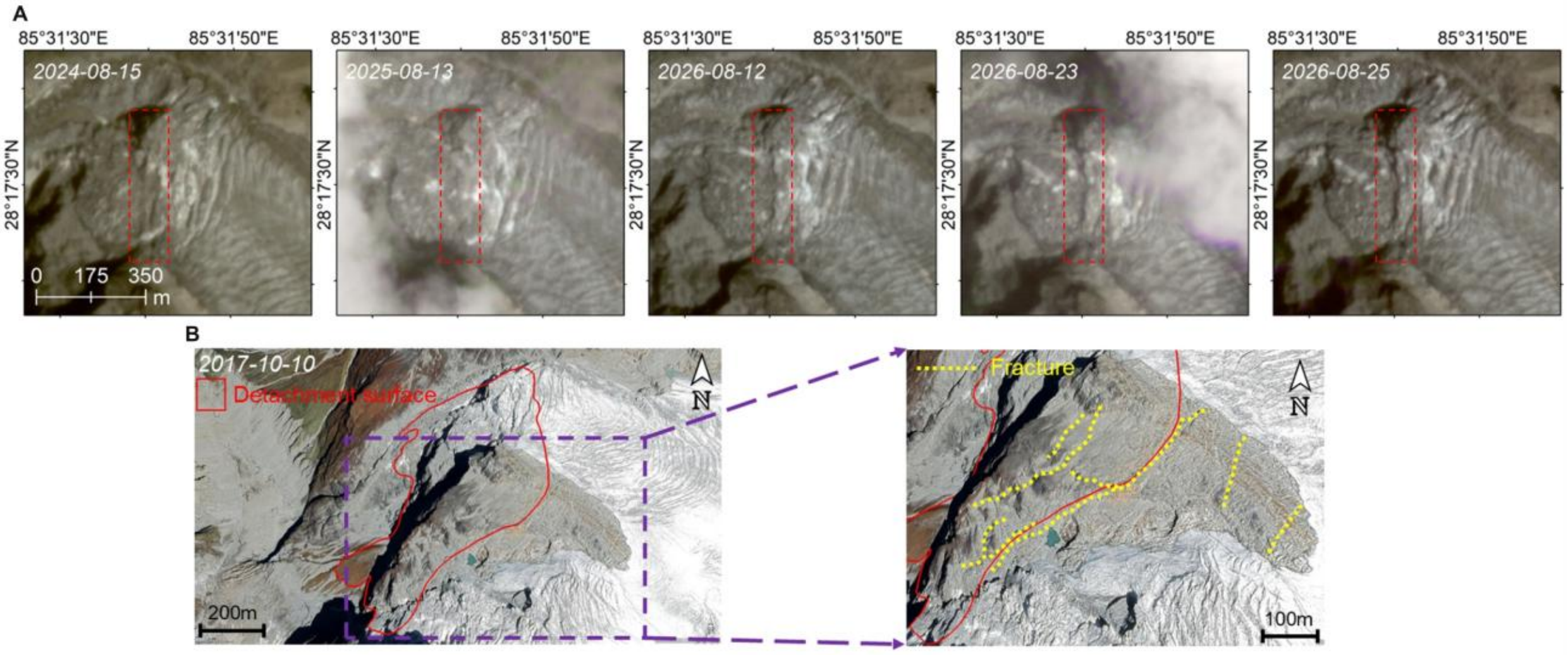

**Fig. S2. Pre-event glacier activity and exposed-rock fractures in the source area. (A)** Planet satellite images show the source area of the 26 August 2026 China–Nepal transboundary disaster on 15 August 2024, 13 August 2025, and 12, 23 and 25 August 2026. Changes within the red dashed box illustrate the progressive expansion of glacial crevasses, showing increasing activity at the glacier terminus. **(B)** Several fractures are visible in bedrock free of snow and ice on 10 October 2017.

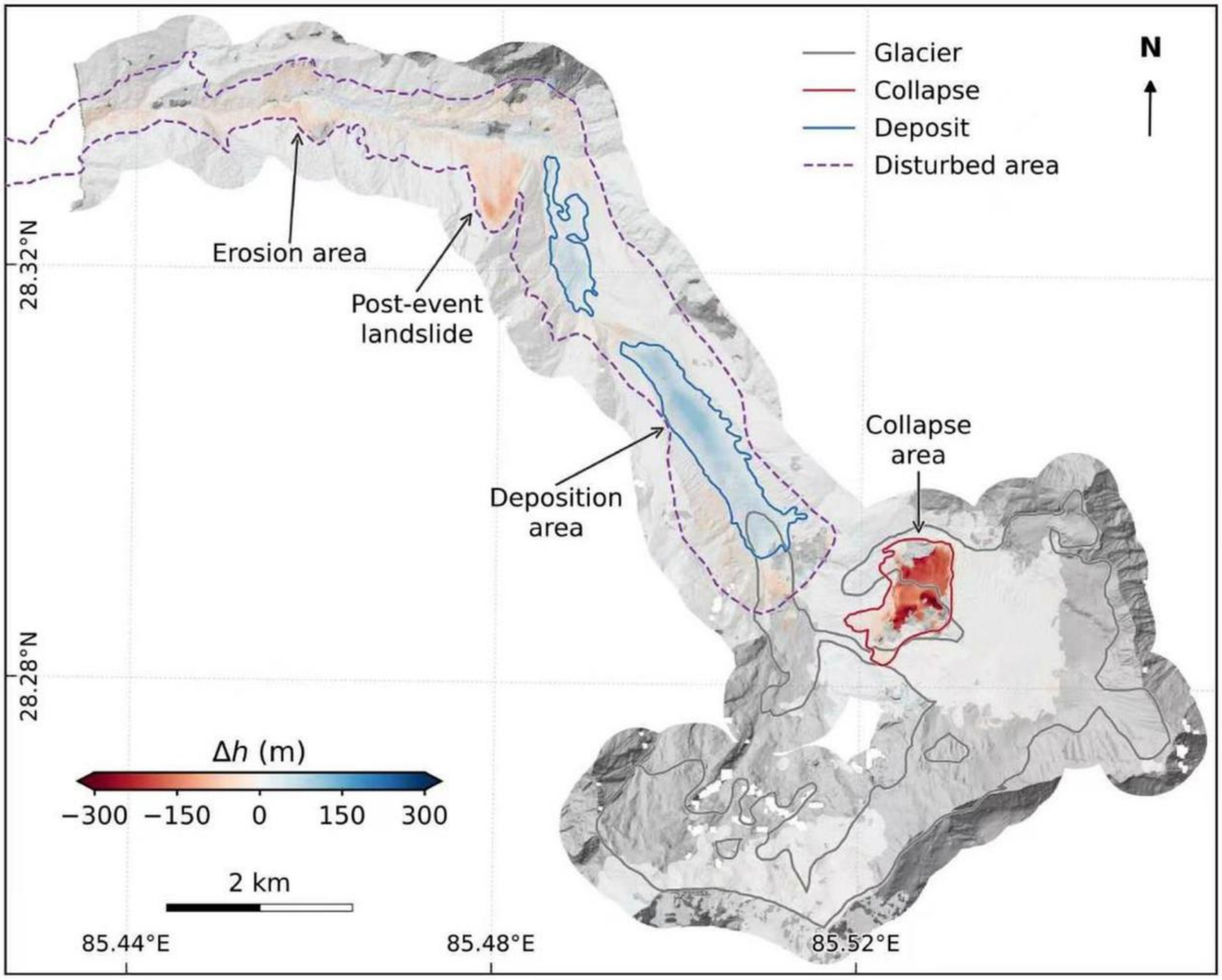

**Fig. S3. Source and runout elevation changes.** Surface elevation change across the collapse area and adjacent runout terrain, calculated as post-event minus pre-event elevation. Negative values (red) indicate surface lowering, whereas positive values (blue) indicate surface raising. Red and blue outlines delineate the mapped collapse and deposition areas, respectively; solid grey outlines mark glacier boundaries and purple dashed outlines mark the disturbed area. Annotations identify an erosion area and a post-event landslide. The colour bar shows elevation differences in m, with labelled values ranging from −300 to +300 m. Map orientation and distance are indicated by the north arrow and scale bar.

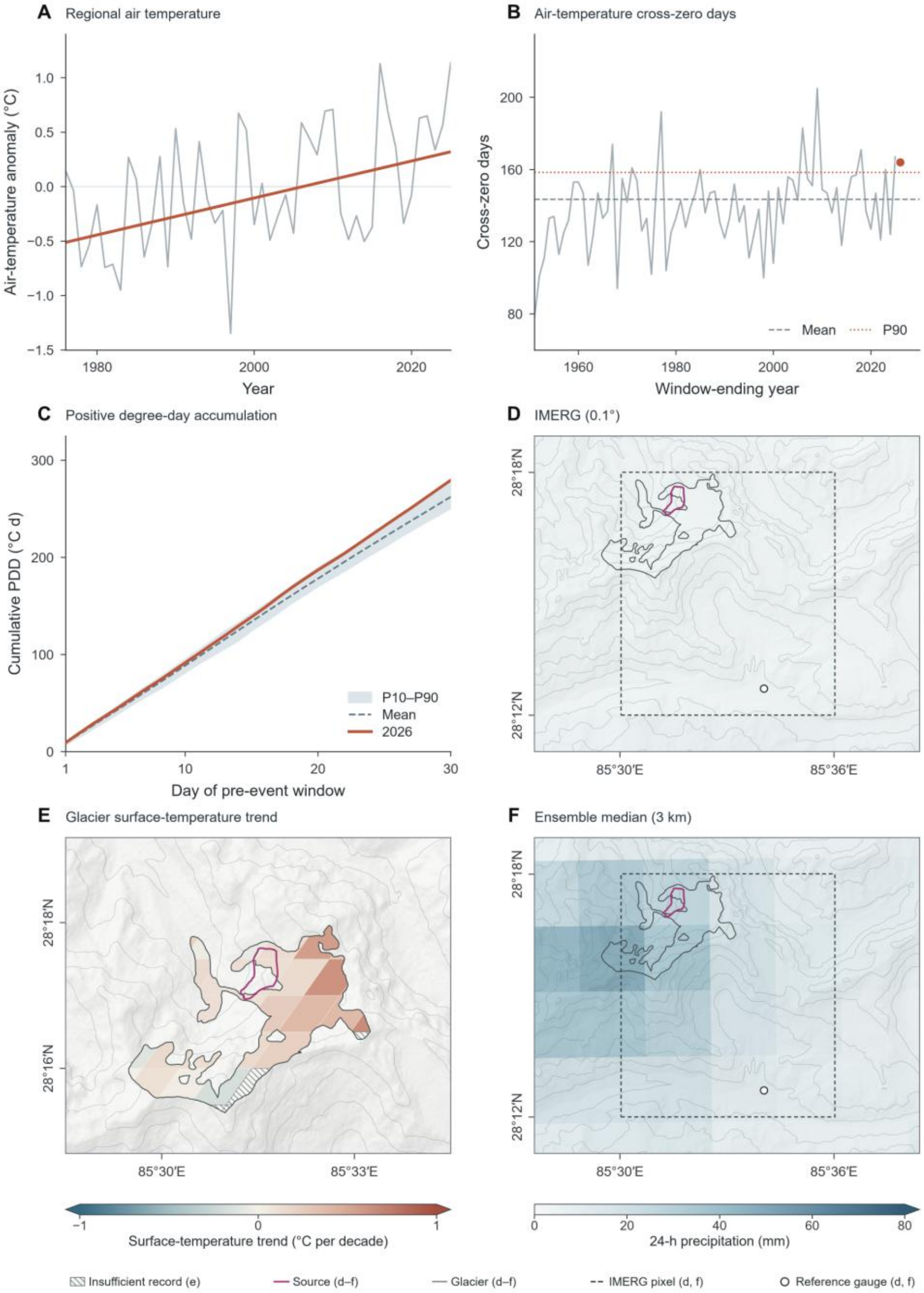

**Fig. S4. Meteorological background and precipitation estimates.** **(A)** ERA5-Land (*87*) annual air-temperature anomalies for 1976–2025 relative to 1991–2020, with a Theil–Sen slope of approximately 0.17 °C per decade. **(B)** Source-cell cross-zero days in the preceding 365 days: 164 in 2026, compared with a reference mean of 143.4 days and corresponding to the 90th empirical percentile. **(C)** Positive degree days for 27 July–25 August: 279.5 °C d in 2026, 6.5% above the reference mean of 262.3 °C d and at the 96.7th percentile. Both percentiles use the 30 reference years 1991–2020. The final 30-day window contained no cross-zero day. **(D)** IMERG V07 precipitation at the source pixel (4.0 mm in 24 h). **(E)** Terra MOD11A1 daytime surface-temperature trends, 2003–2025. **(F)** Cellwise ensemble median at 3 km. The area-weighted source-polygon estimate after member averaging was 25.4 mm in 24 h. Model and IMERG windows ended at 02:52:10 and 02:55 UTC on 26 August 2026, respectively, 170 s apart. The estimates cover different areas. The open circle marks the reference gauge. Table S2 summarises their interpretation (*87–90*).

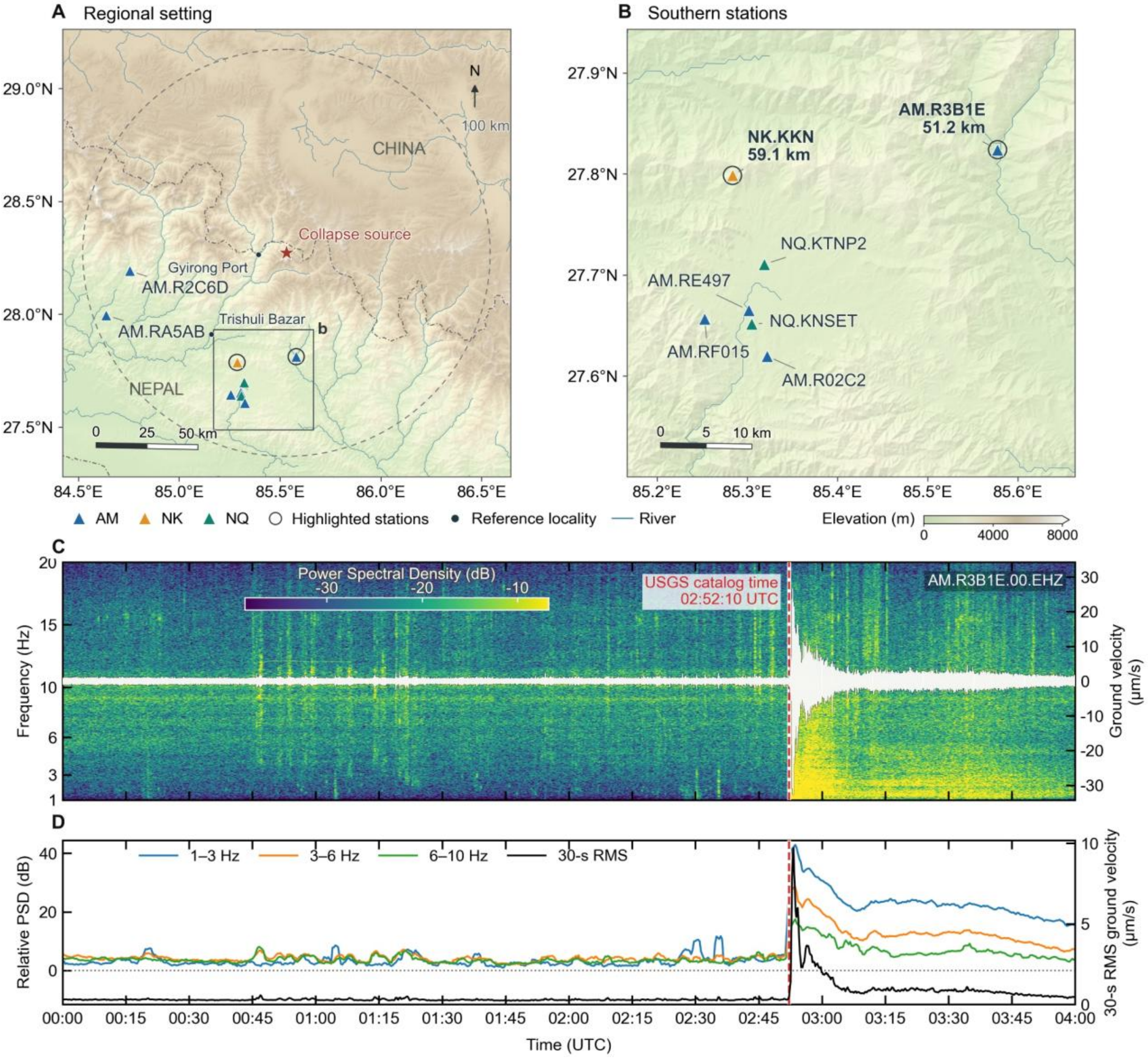

**Fig. S5. Seismic stations and ground motion at AM.R3B1E.** **(A)** Nine stations in the AM (blue), NK (orange) and NQ (green) networks. The red star marks the mapped collapse centroid, the dashed circle a 100-km radius and the rectangle the area in panel B. **(B)** Southern stations. The circled stations AM.R3B1E and NK.KKN lie 51.2 and 59.1 km from the centroid, respectively. Guo et al. (*2*) reported the KKN record. **(C)** Response-corrected vertical ground velocity at AM.R3B1E.00.EHZ on 26 August 2026, 00:00–04:00 UTC. Colour shows 1–20 Hz power spectral density (PSD) in dB relative to 1 $(\mu m\ s^{-1})^2\ Hz^{-1}$. White shows 1–10 Hz velocity ($\mu m\ s^{-1}$, right axis). **(D)** Welch PSD averaged over 1–3, 3–6 and 6–10 Hz (blue, orange and green, respectively) relative to each band’s median background on 25 August, 10:00–22:00 UTC. Black shows the 30-s root-mean-square velocity at 1–10 Hz. Red dashed lines mark the USGS catalogue time of 02:52:10 UTC (*91*).

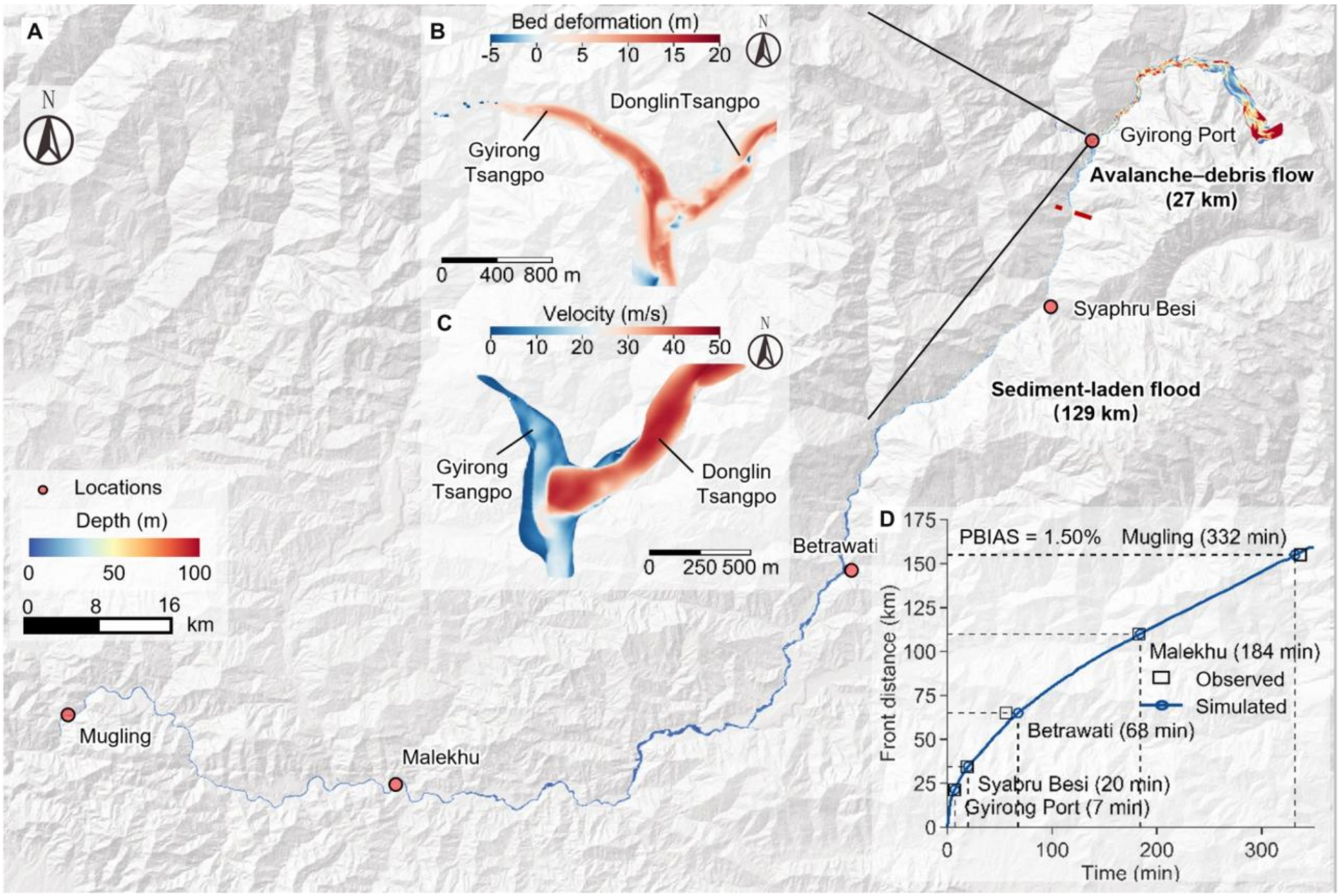

**Fig. S6. Numerical reconstruction of the 26 August 2026 China–Nepal transboundary cascade. (A)** Maximum flow depth along the 156-km source-to-Mugling corridor, showing the upstream avalanche–debris-flow stage (27 km) and downstream sediment-laden flood stage (129 km) separated by the red dashed line; red circles mark selected locations. **(B)** Bed deformation at the Dongling Tsangpo–Gyirong Tsangpo confluence. **(C)** Velocity field near Gyirong Port during passage of the debris flow. **(D)** Simulated versus observed propagation of the debris flow–flood front (percentage bias, PBIAS = 1.50%). Donglin Tsangpo in the map labels denotes Dongling Tsangpo. Syaphru Besi and Syabru Besi both refer to Syabrubesi.

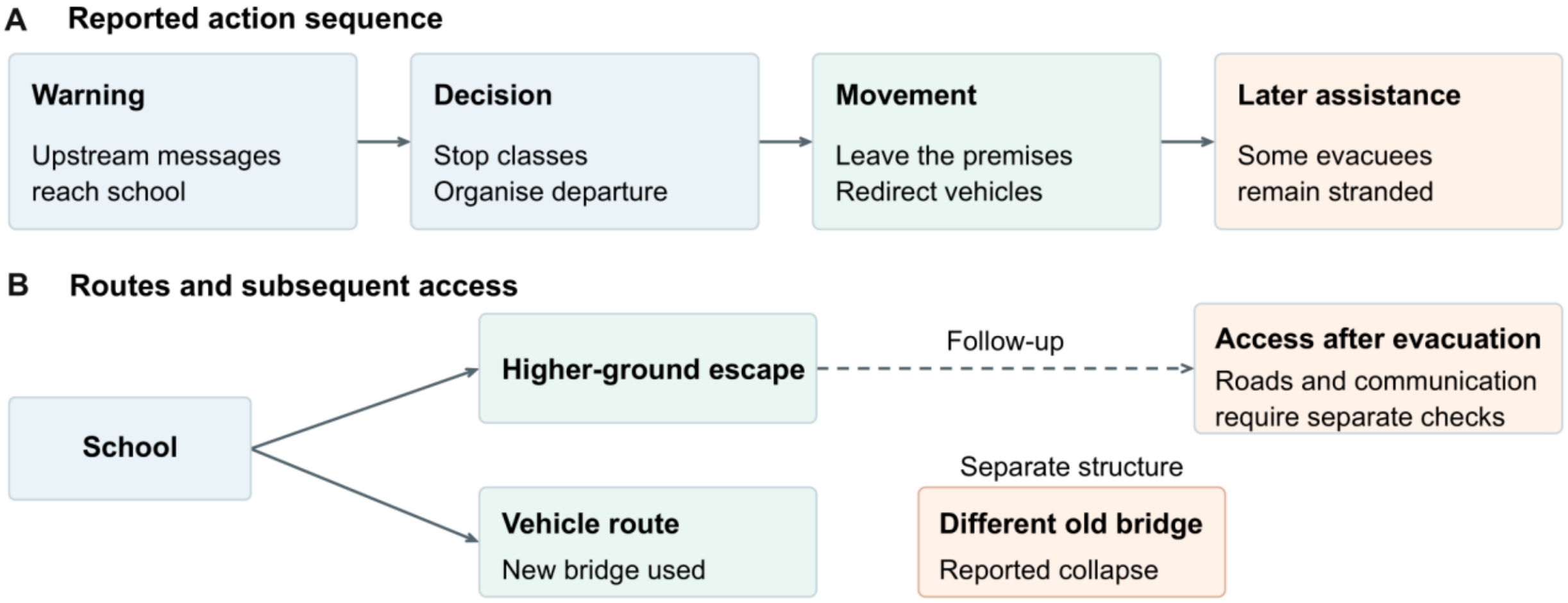

**Fig. S7. Reported school actions and subsequent access.** **(A)** Warning, evacuation decisions, movement and later assistance at Tribhuvan Trishuli Secondary School, arranged in their reported order. **(B)** Escape routes and subsequent access to aid. The schematic is unscaled, and the newer crossing and collapsed older bridge are distinct structures (*50, 51, 81*). This qualitative case illustrates the sequence of protective action and the continuing need for access after evacuation; table S4 records the reported times and limitations of the attendance data.

**(A) Purang–Hilsa catchment**

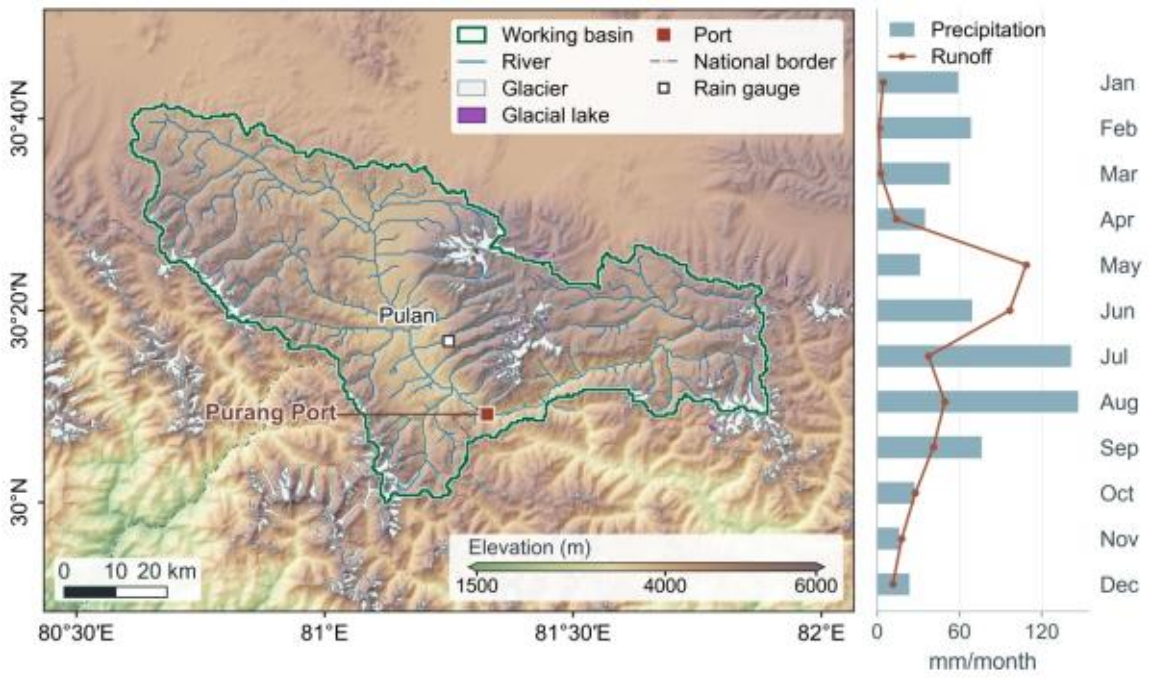

**(B) Lizi–Korala catchment**

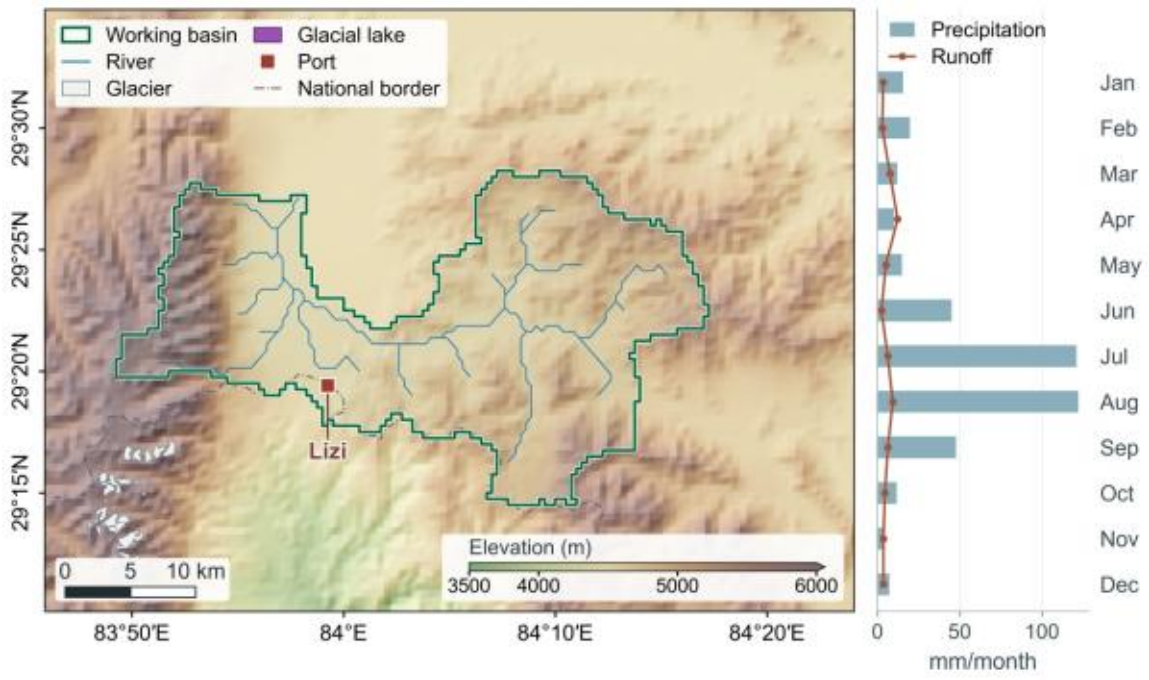

**(C) Gyirong–Rasuwagadhi catchment**

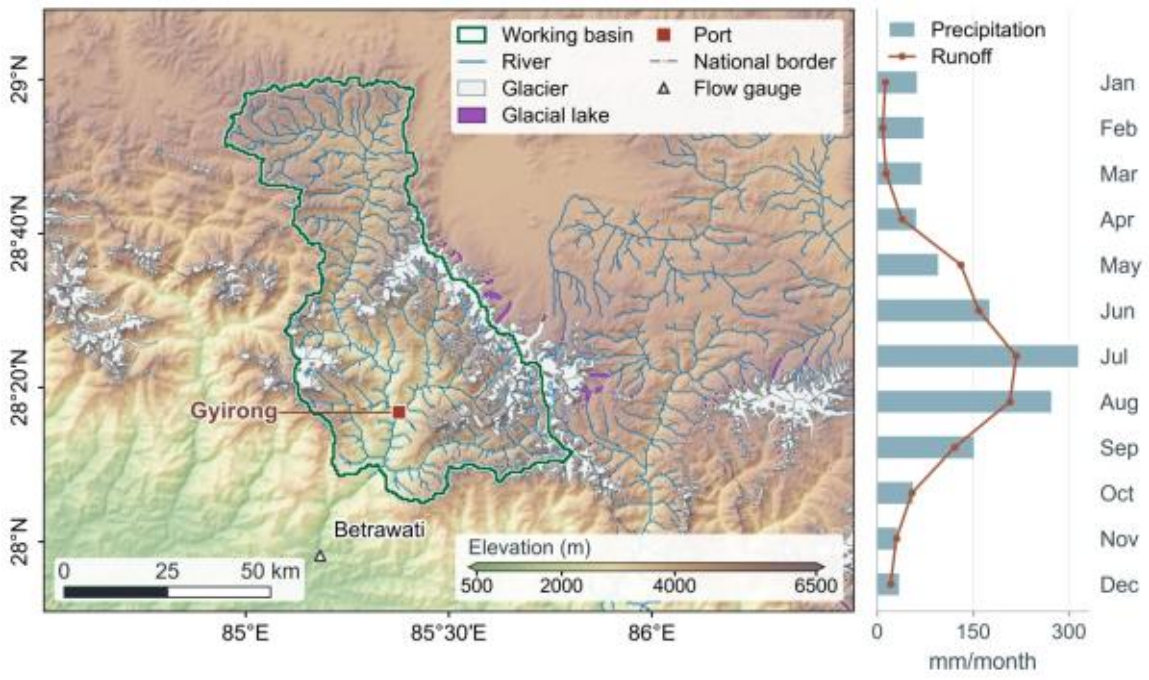

**(D) Zhangmu–Kodari catchment**

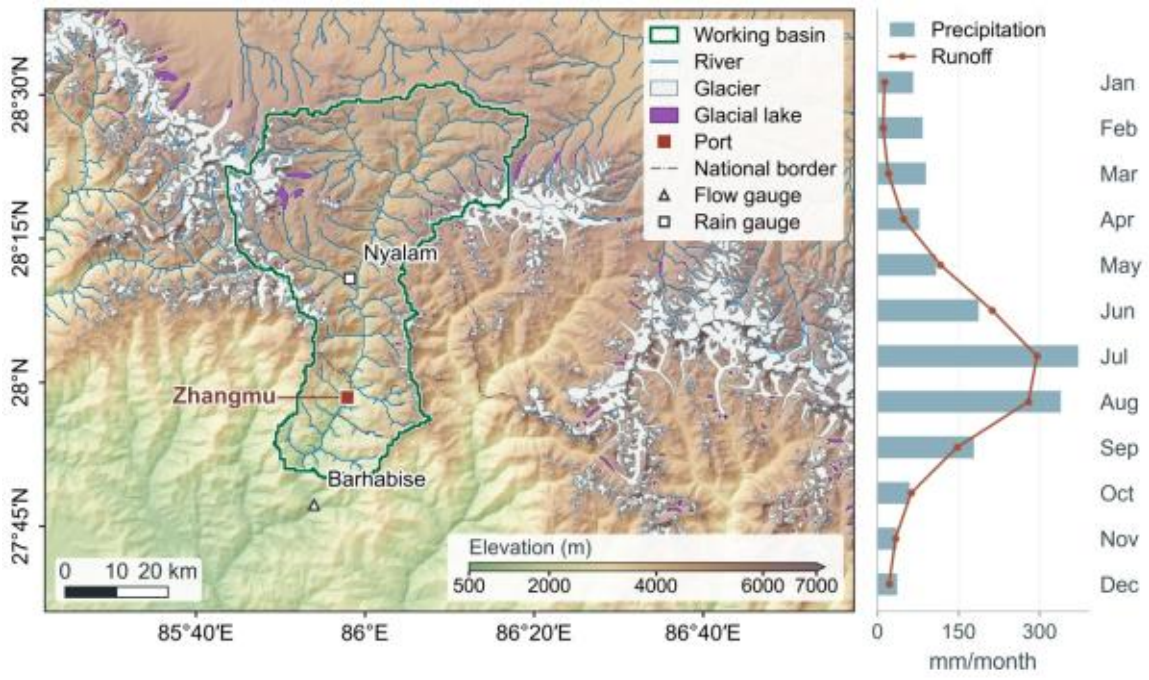

**Fig. S8. Geographical, cryospheric and seasonal hydrological settings of the seven transboundary study catchments. (A to G)** Maps and 1991–2020 monthly hydrological climatologies for the seven labelled basins along the China–Nepal border (Riwu north is nested within the broader Chentang–Riwu drainage). Dark-green outlines delineate the working basins over shaded terrain (panel-specific elevation colour scales span the 1st–99th percentiles of terrain within each map frame, rounded outward to 500 m). Blue lines, pale-grey polygons, purple polygons (with fine white separation halos) and dark-red squares indicate HydroRIVERS river networks, glaciers (Randolph Glacier Inventory v6.0), glacial lakes and reference border ports, respectively. Grey dash-dotted lines mark national borders, and open squares and triangles denote reference rain and flow gauges within each map frame. Charts show area-weighted 1991–2020 mean monthly precipitation (blue-grey bars) and reanalysis runoff depth (brown lines with circles) from ERA5-Land (*87*). Both series run from January (top) to December (bottom) in mm $month^{-1}$. Runoff is the depth estimated for land grid cells, distinct from gauged outlet discharge.

**(E) Riwu south catchment**

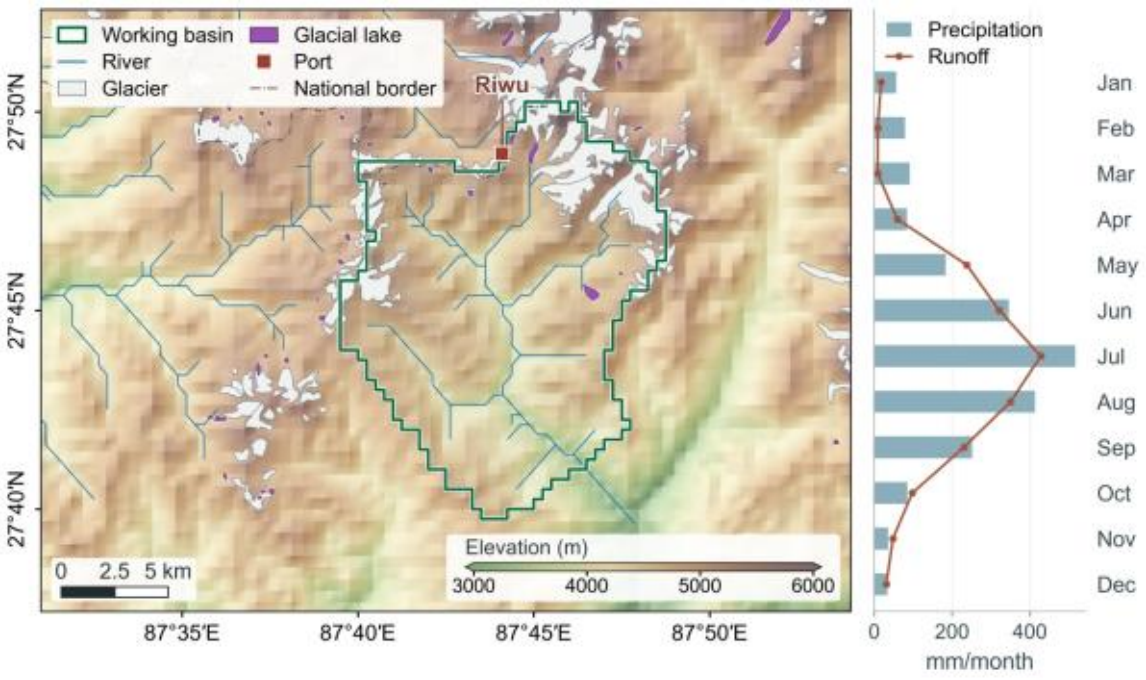

**(F) Chentang–Kimathanka catchment**

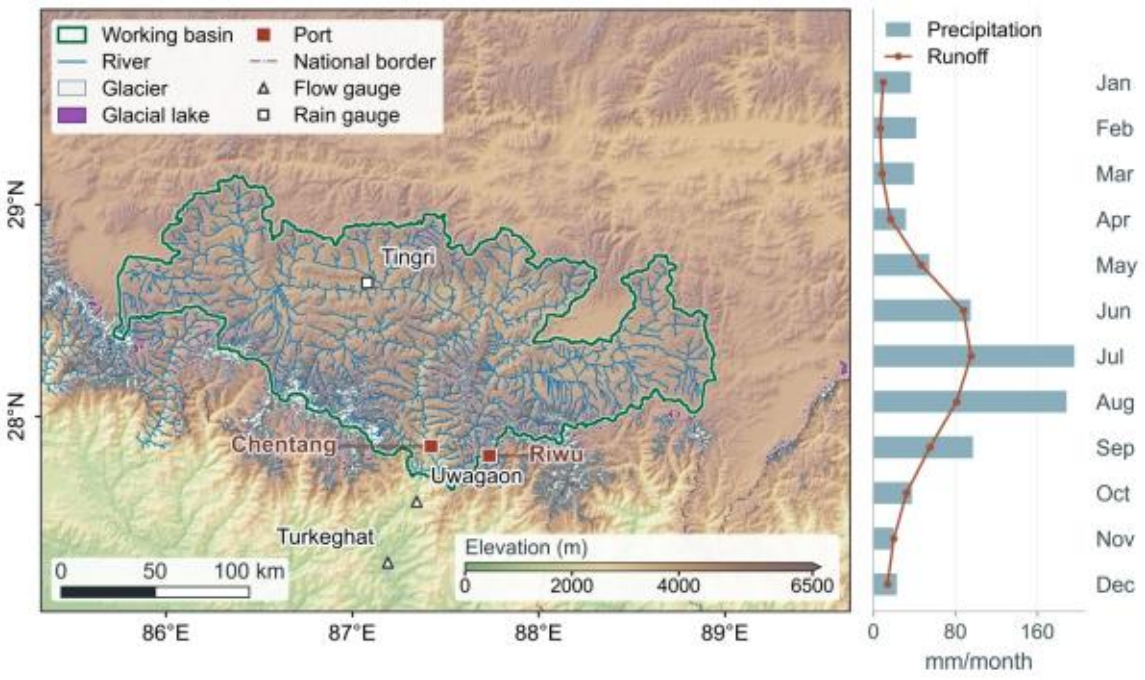

**(G) Riwu north catchment**

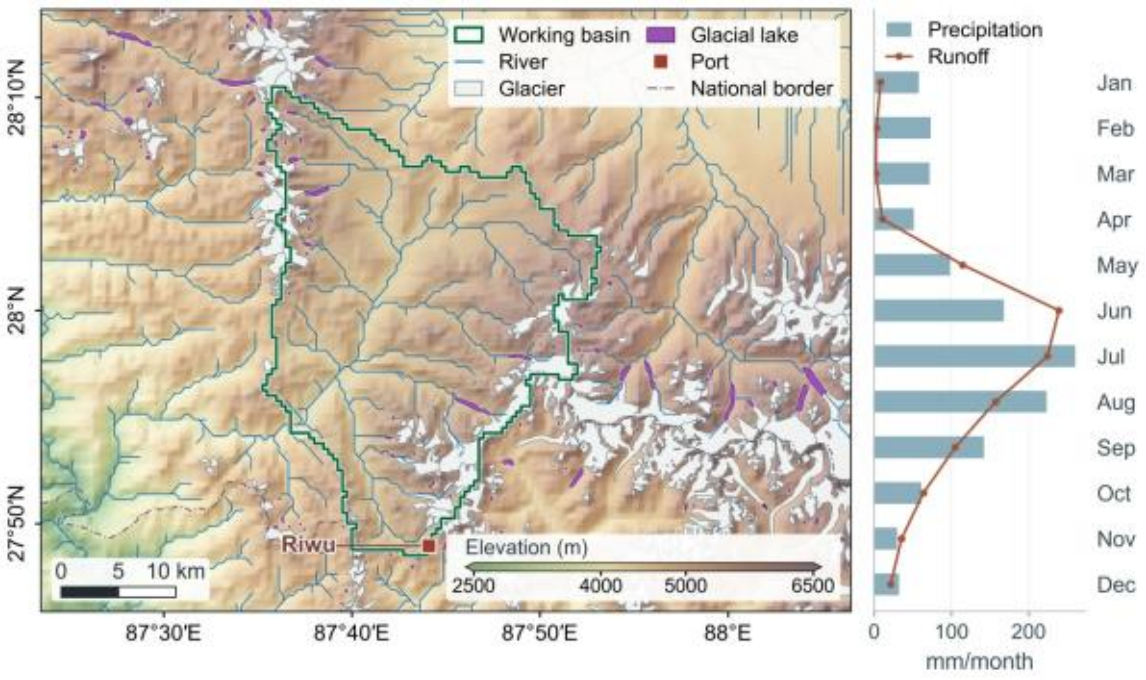

**Fig. S8 (continued). (E to G)** Riwu south, Chentang–Kimathanka and Riwu north.

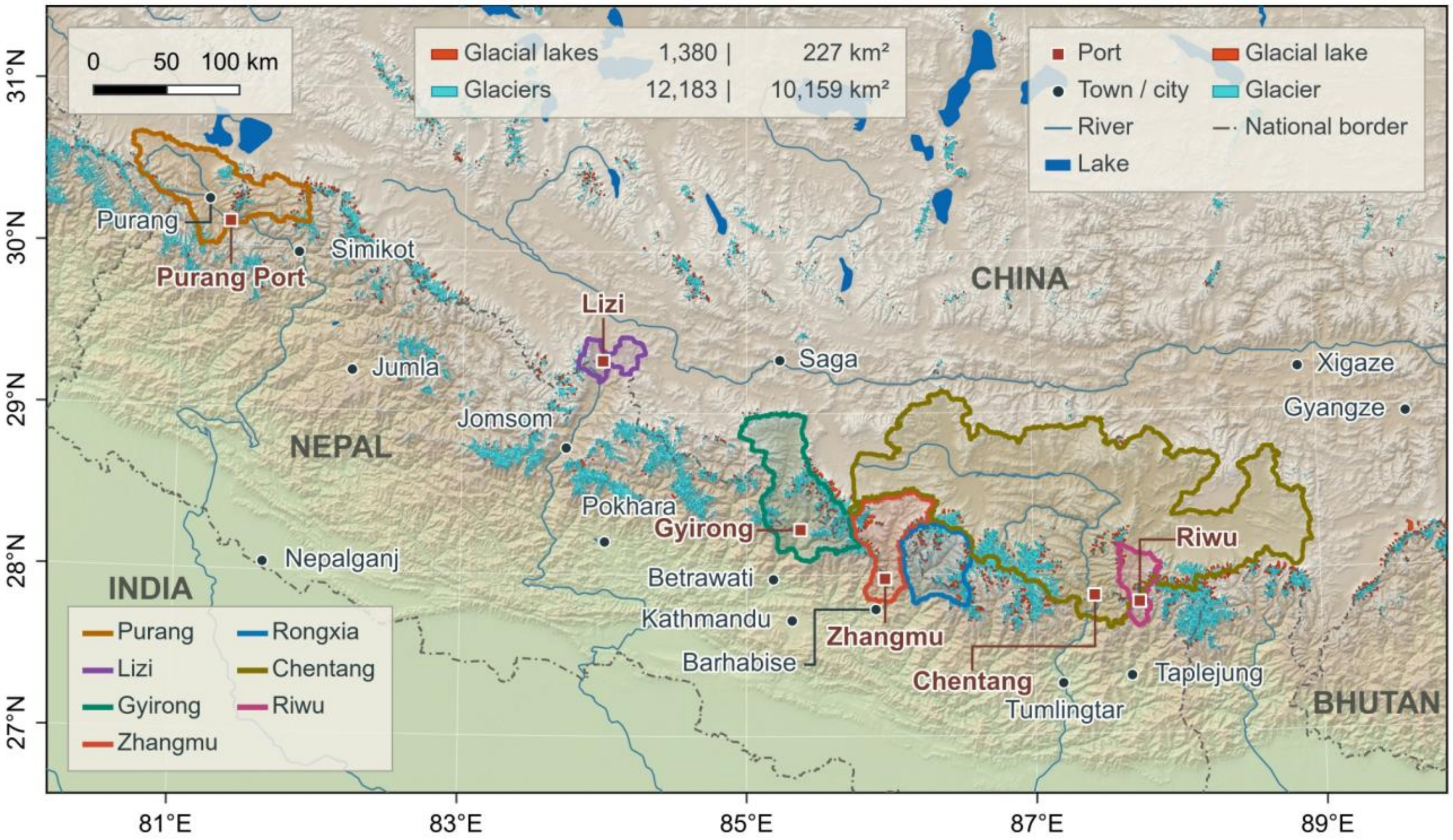

**Fig. S9. Regional setting of the China–Nepal transboundary study area.** Coloured outlines delineate the seven basins named in the geographical atlas: Purang, Lizi, Gyirong, Zhangmu, Rongxia, Chentang and Riwu. Squares mark border ports, and circles indicate selected towns and cities. Blue lines and polygons represent rivers and lakes, respectively; cyan polygons show glaciers and orange-red polygons show glacial lakes. Grey dash-dotted lines indicate national borders, and shaded relief shows the surrounding terrain. The inventory summary displayed on the map reports 1,380 glacial lakes covering 227 $km^2$ and 12,183 glaciers covering 10,159 $km^2$. The atlas maps Riwu as a single basin. The regional evacuation analysis treats Riwu north and Riwu south separately.

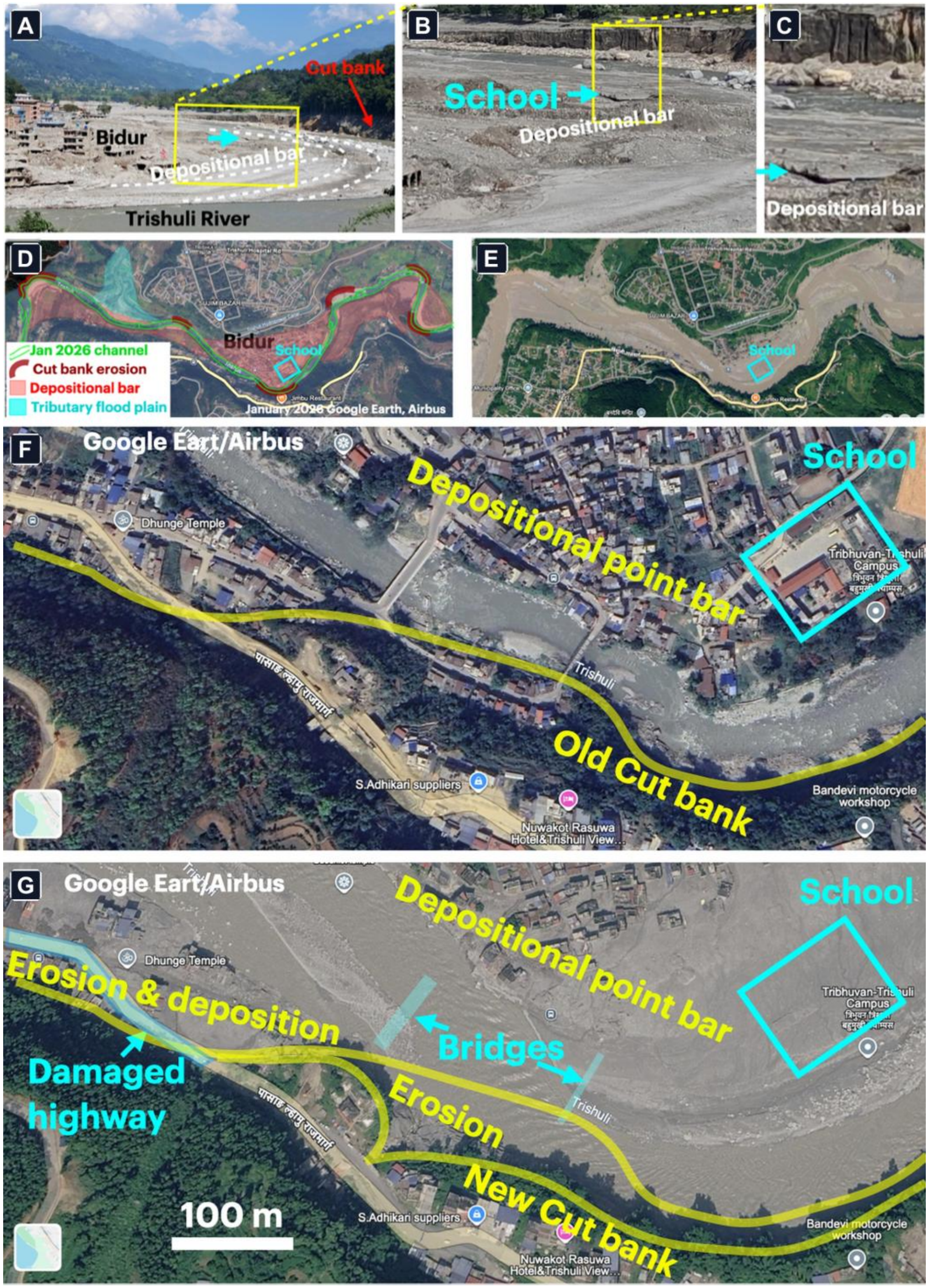

**Fig. S10. Geomorphic exposure on an inner-meander point bar versus outer-bend cutbank erosion at Bidur. (A to C)** Post-event ground photographs looking upstream across the Trishuli River point bar in Bidur (73 km from source), showing coarse boulder–cobble aggradation (~10 m) and burial of the lower storeys of Tribhuvan Trishuli Secondary School (~900 students, evacuated prior to arrival after upstream telephone warning). **(D and E)** Satellite views of the Bidur meander reach before (January 2026) and after (2 September 2026) the event. **(F and G)** Enlarged pre-event and post-event satellite views of the school and cutbank reach, illustrating destruction of the motorable bridge, damage to a suspension footbridge and bank undercutting. Field photographs (A to C) by Jeffrey S. Kargel; satellite scenes (D to G) from Google Earth (Map data ©2026 Google, ©2026 CNES / Airbus).

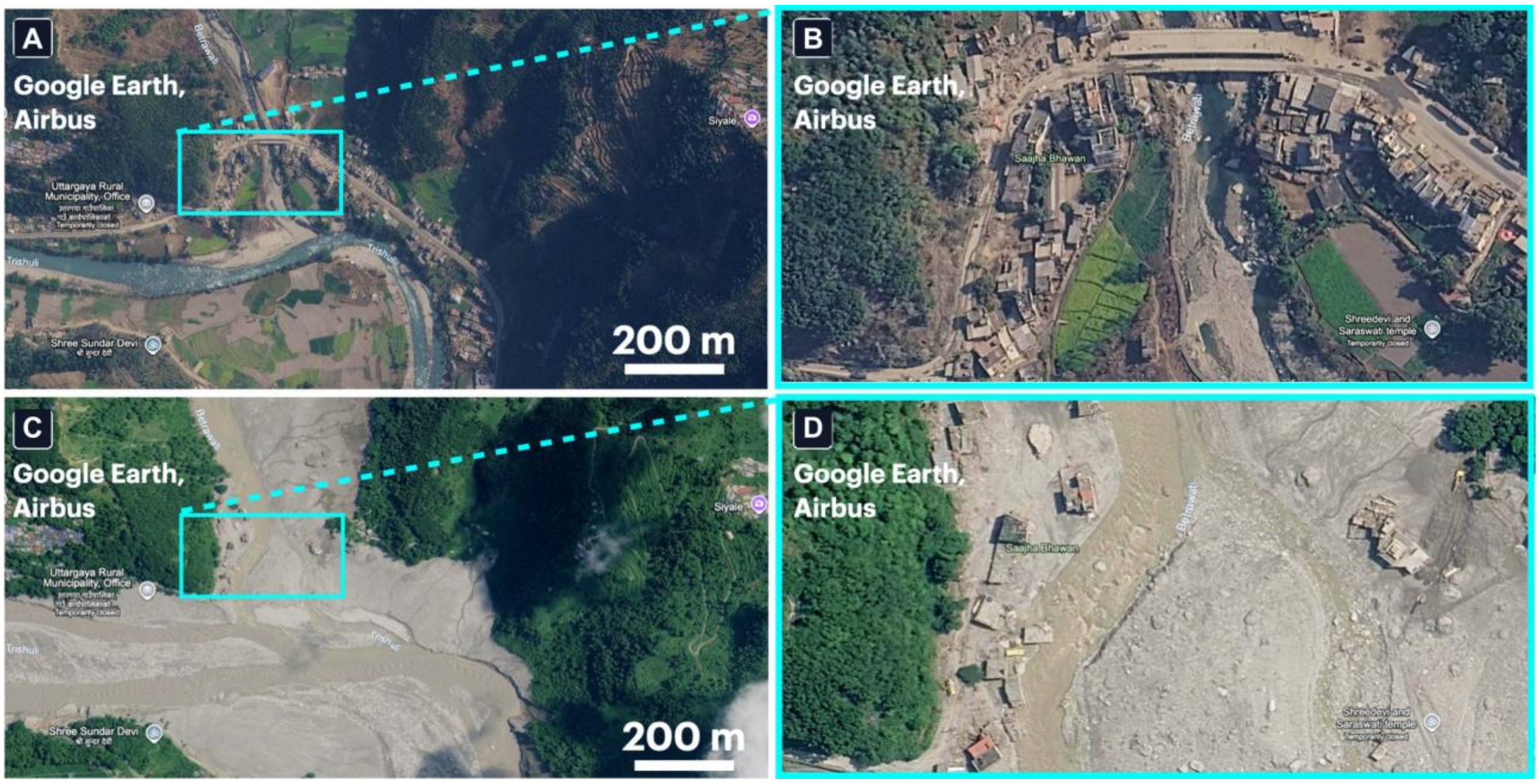

**Fig. S11. Pre- and post-event satellite comparison at the Betrawati confluence. (A and B)** Overview and enlarged confluence views of Betrawati (65 km from source, Trishuli–Phalakhu confluence) before the cascade. **(C and D)** Views after the cascade on 2 September 2026 show burial of low-lying river-corridor roads and ground floors, destruction of the highway bridge and overbank deposition across tributary-mouth terraces, juxtaposed against intact buildings on adjacent valley slopes. Satellite imagery from Google Earth (Map data ©2026 Google, ©2026 CNES / Airbus).

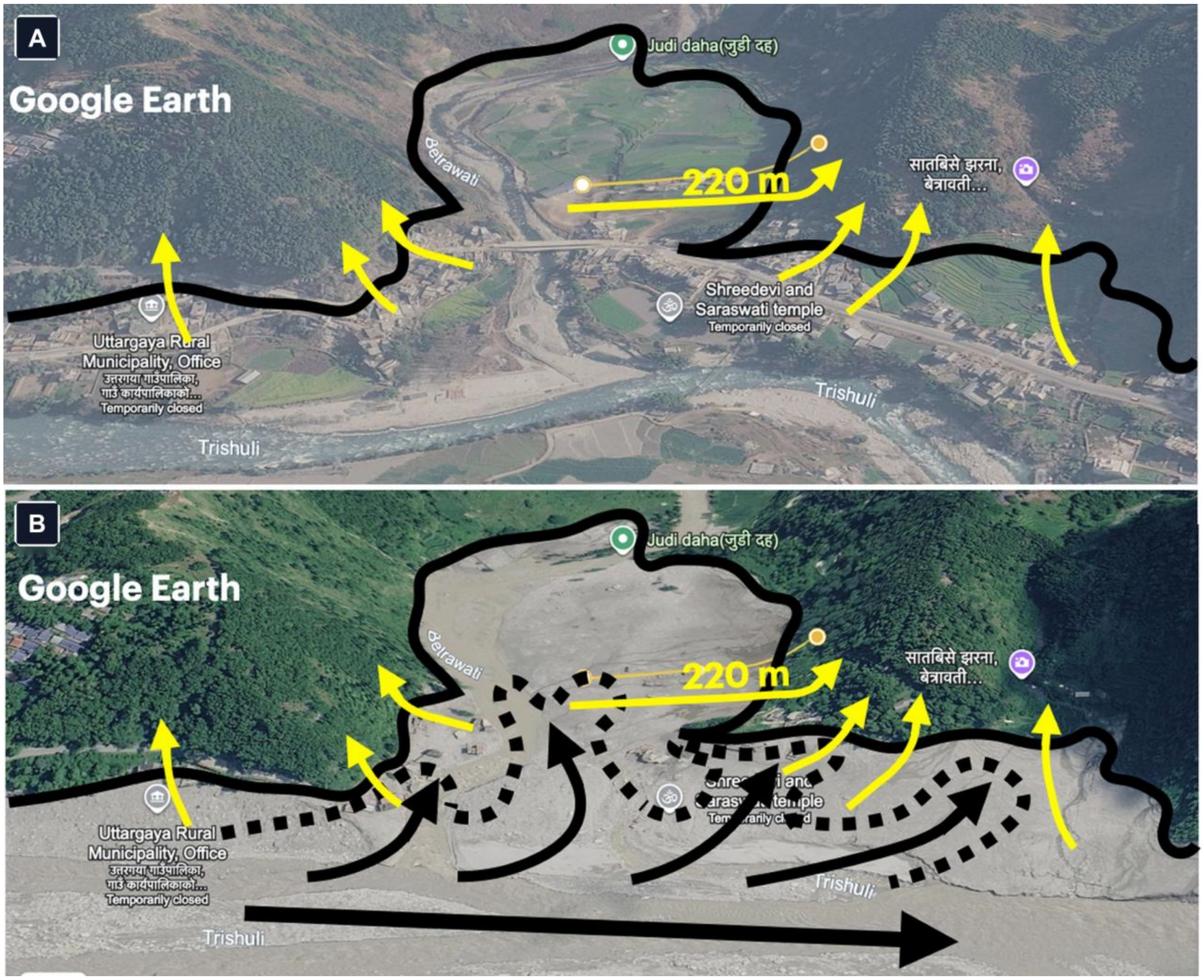

**Fig. S12. Inundation lobes and short-distance lateral foot-escape geometry at Betrawati. (A)** Pre-event (January 2026) and **(B)** post-event (2 September 2026) satellite scenes annotated with primary overbank debris-flow and flood lobes and representative lateral escape trajectories from the inundated corridor to adjacent valley-wall high ground (~30–220 m horizontal distance, ~20–50 m vertical relief; ~1–2 min of stair or slope climbing for able-bodied pedestrians). Satellite base imagery from Google Earth (Map data ©2026 Google, ©2026 CNES / Airbus); geomorphic annotations after Jeffrey S. Kargel.

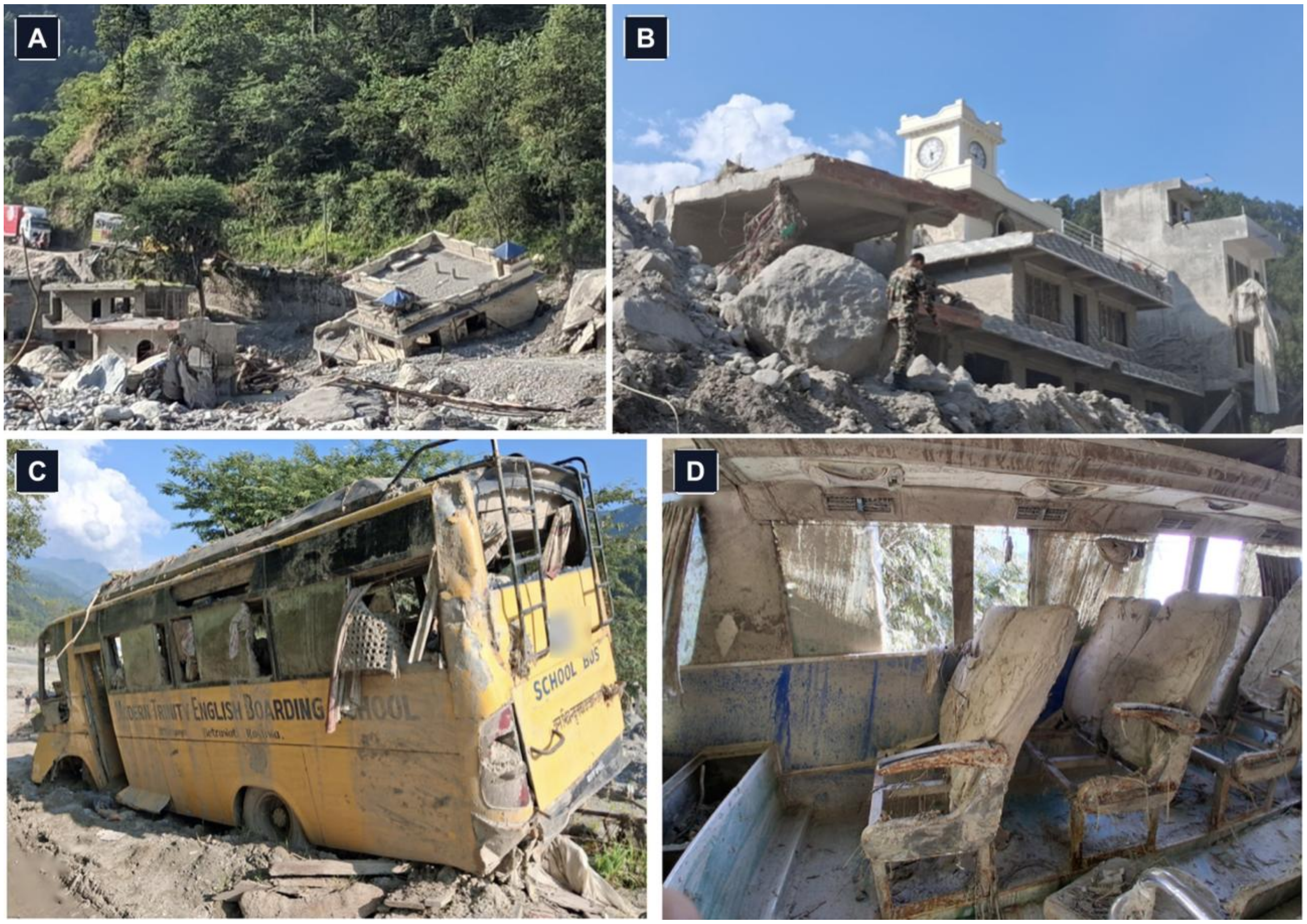

**Fig. S13. Corridor burial, upper-storey survival and telephone-triggered school-bus escape in Betrawati.** **(A)** Buried and collapsed low-corridor buildings in Betrawati, where debris-flow damage extended up to—but not above—the hillside road (trucks at upper left) and adjacent forested high ground. **(B)** Multi-storey riverside structure heavily damaged and buried in its ground storey while upper storeys remained intact and sheltered occupants. **(C and D)** Exterior (C) and mud-inundated passenger cabin (D) of the Modern Trinity English Boarding School bus: after automated SMS alerts were initially discounted, telephone confirmation from the school principal prompted the driver to carry 57 children and two teachers ~180 m toward high ground, where they disembarked to climb upslope seconds before debris-flow mud overtook and filled the empty vehicle. Post-event field photographs (A to D) provided by Jeffrey S. Kargel.

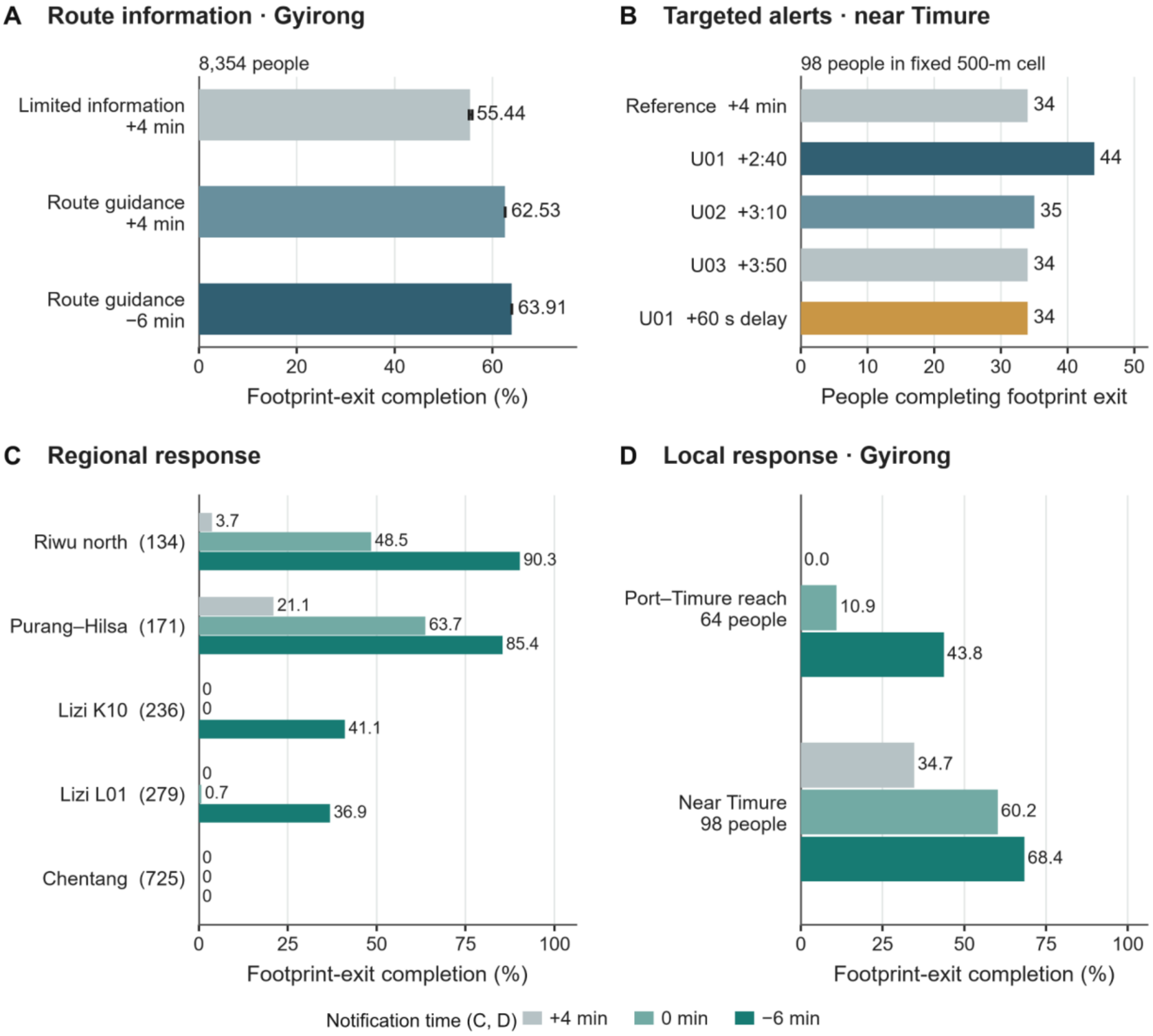

**Fig. S14. Fixed-parameter tests of route guidance, warning timing and local alerts.** These tests use the preceding output step and three behaviour seeds, separately from the first-contact ensemble in section S5. Times refer to each model’s start. **(A)** Mean footprint exit among 8,354 Gyirong–Rasuwagadhi residents increased from 55.4% to 62.5% with guidance at +4 min and to 63.9% with guidance at −6 min. Whiskers span the seeds. **(B)** Among 98 residents near Timure, 34 completed evacuation at +4 min. Immediate alerts from sites U01, U02 and U03 at 160, 190 and 230 s, respectively, yielded 44, 35 and 34 completions. A 60-s delay removed the gain at U01. **(C)** Guided exit within 4 hours at +4, 0 and −6 min across regional scenarios. Each row gives its own denominator. **(D)** At these times, 0, 7 and 28 of 64 residents completed evacuation in the port–Timure cell, compared with 34, 59 and 67 of 98 near Timure.

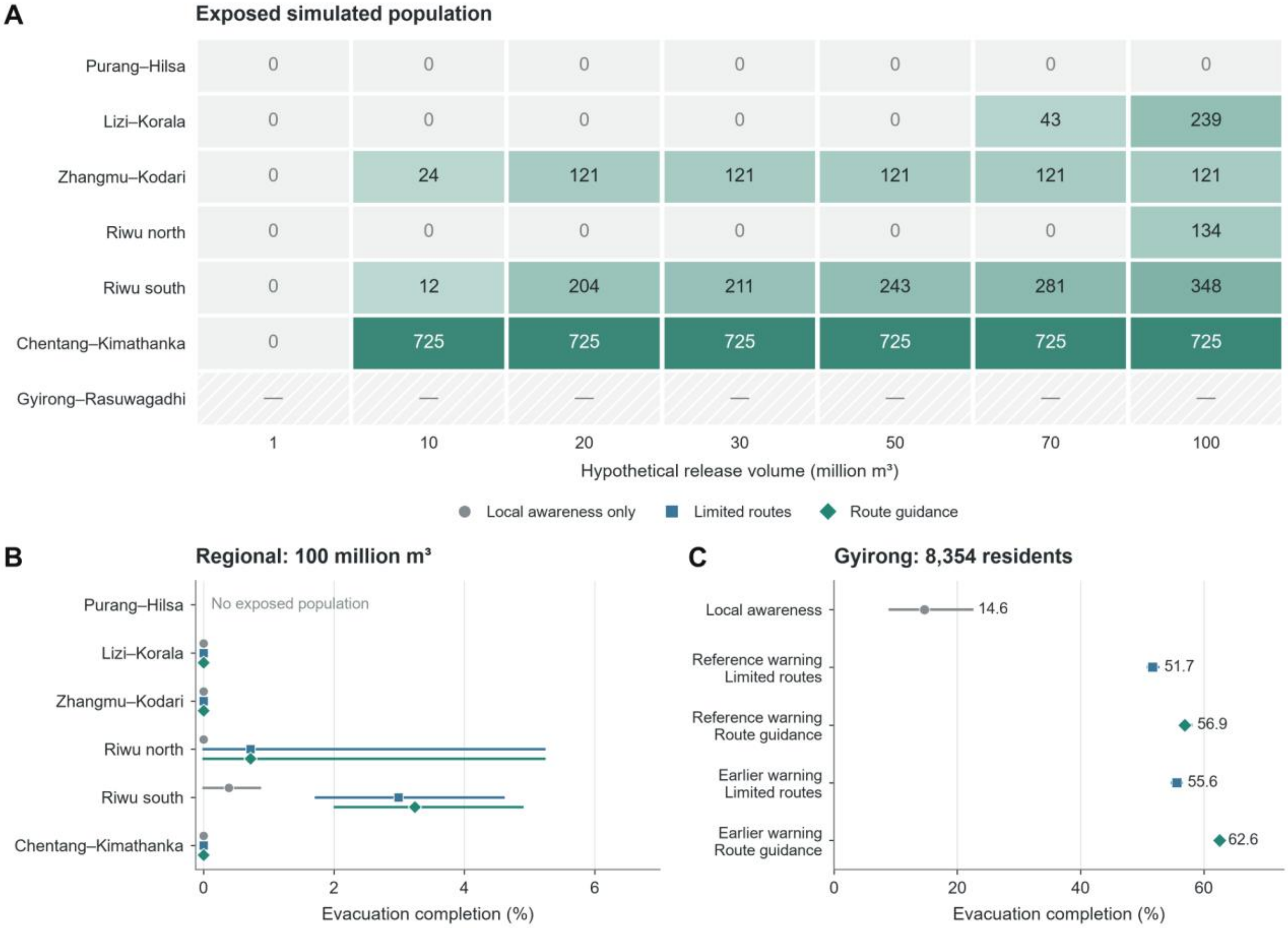

**Fig. S15. Scenario coverage and evacuation outcomes.** **(A)** Numbers of exposed residents by corridor and release volume (1 to 100 million $m^3$). Darker green marks larger populations. Of 42 regional combinations, 21 had no exposed residents and therefore no defined completion rate. Hatching marks the separate Gyirong–Rasuwagadhi event reconstruction. **(B)** Footprint exit after releases of 100 million $m^3$ under local awareness alone or warnings issued at +4 min with limited route information or route guidance. Purang–Hilsa had no exposed residents in this series. **(C)** Footprint exit under first-contact deadlines for 8,354 Gyirong–Rasuwagadhi residents. Warnings were issued at 38 min 50 s or at 4 min, a 34 min 50 s advance, with delivery delays sampled separately. Points and intervals in (B) and (C) show means and conditional 2.5th–97.5th percentiles across 2,600 draws. The horizontal scales differ.

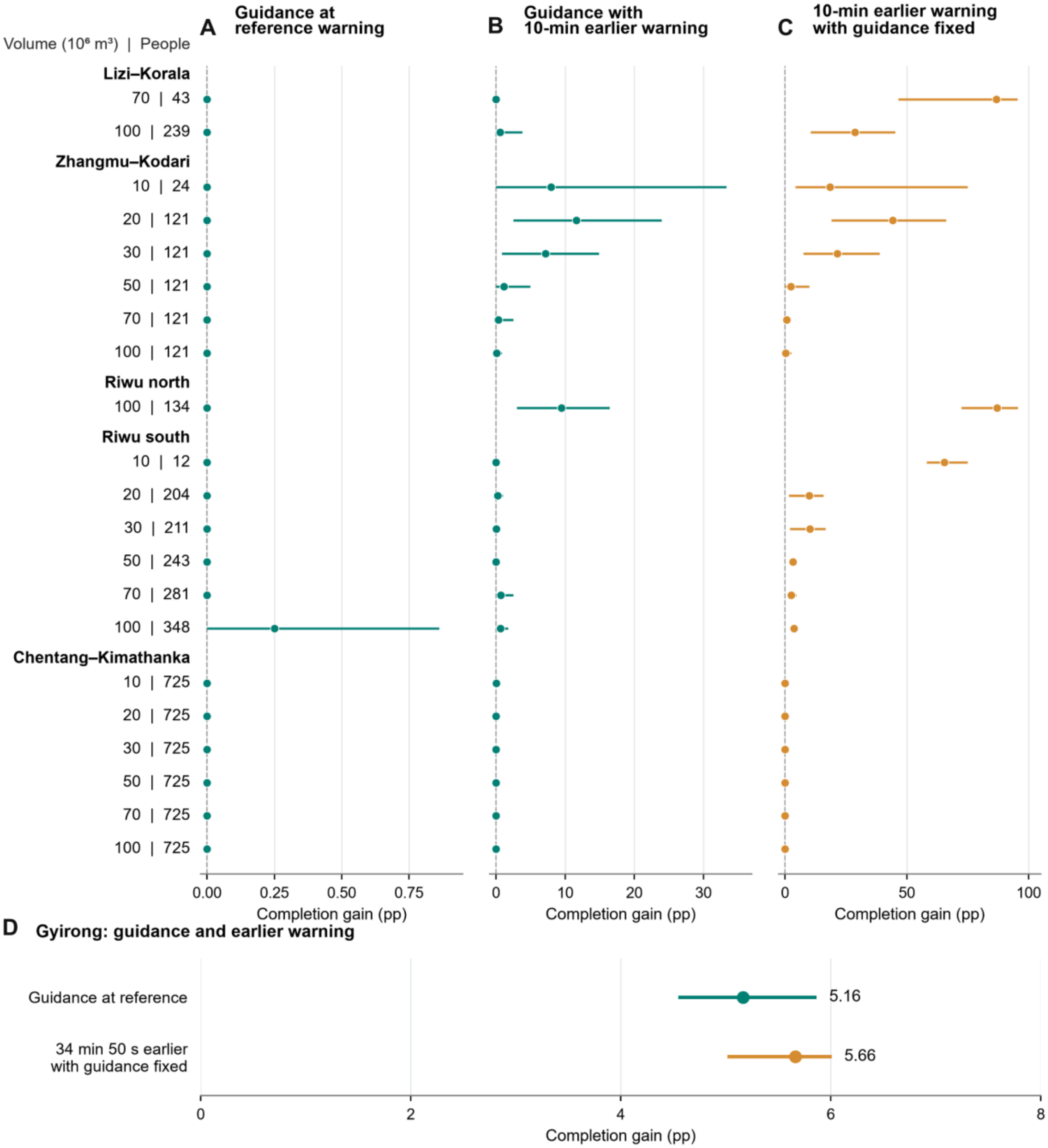

**Fig. S16. Paired gains from warning timing and route guidance.** **(A to C)** Mean completion gains in percentage points for the 21 positive-exposure regional scenarios. Rows identify corridor, release volume (million $m^3$) and exposed population. Guidance compares guided and limited-information arms at the same publication time: +4 min in (A) and −6 min in **(B)**. Panel C compares −6 with +4 min while holding guidance fixed, assuming information is available six minutes before model initiation. Differences are calculated within matched draws and summarised over 2,600 draws. Dots and segments show means and conditional 2.5th–97.5th percentiles. Axes differ in scale. Fig. S15 records the zero-exposure regional cases. **(D)** Gyirong–Rasuwagadhi comparisons for 8,354 residents under first-contact deadlines: guidance at the 38-min-50-s reference publication, and publication at +4 min with guidance fixed. Mean gains are 5.2 and 5.7 percentage points, respectively. Gyirong and regional warning advances retain their respective durations. Each paired comparison fixes hydrodynamics, population and route support; intervals summarise the sampled behavioural parameters.

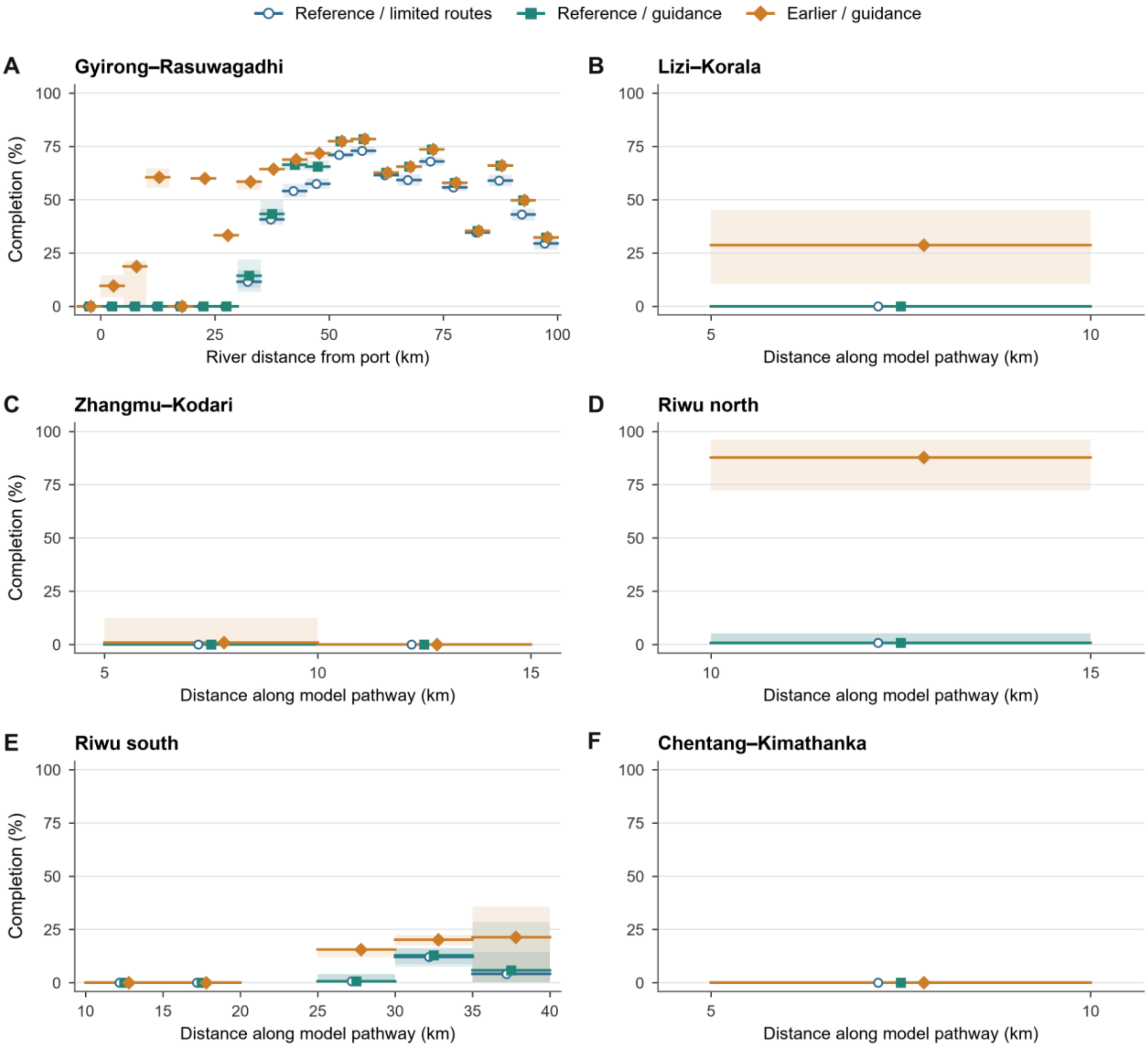

**Fig. S17. Evacuation outcomes along river reaches.** **(A)** Gyirong–Rasuwagadhi event reconstruction with first-contact deadlines. **(B to F)** Regional releases of 100 million $m^3$ in Lizi–Korala, Zhangmu–Kodari, Riwu north, Riwu south and Chentang–Kimathanka, respectively. Blue and green indicate reference warnings with limited route information and route guidance, respectively. Orange indicates earlier warnings with guidance. Reference and earlier publication times were 2,330 and 240 s in (A) and 240 and −360 s in (B) to (F), relative to model start. Symbols show mean completion in occupied 5-km reaches, calculated by dividing exits by reach population within each draw. Intervals show conditional 2.5th–97.5th percentiles across 2,600 draws. Distance starts at the port in (A) and at the upstream end of each main pathway in (B) to (F). Empty reaches remain blank. Nine Gyirong and six Riwu south residents outside the projection limits remain in corridor totals. Purang had no exposed residents in this volume series.

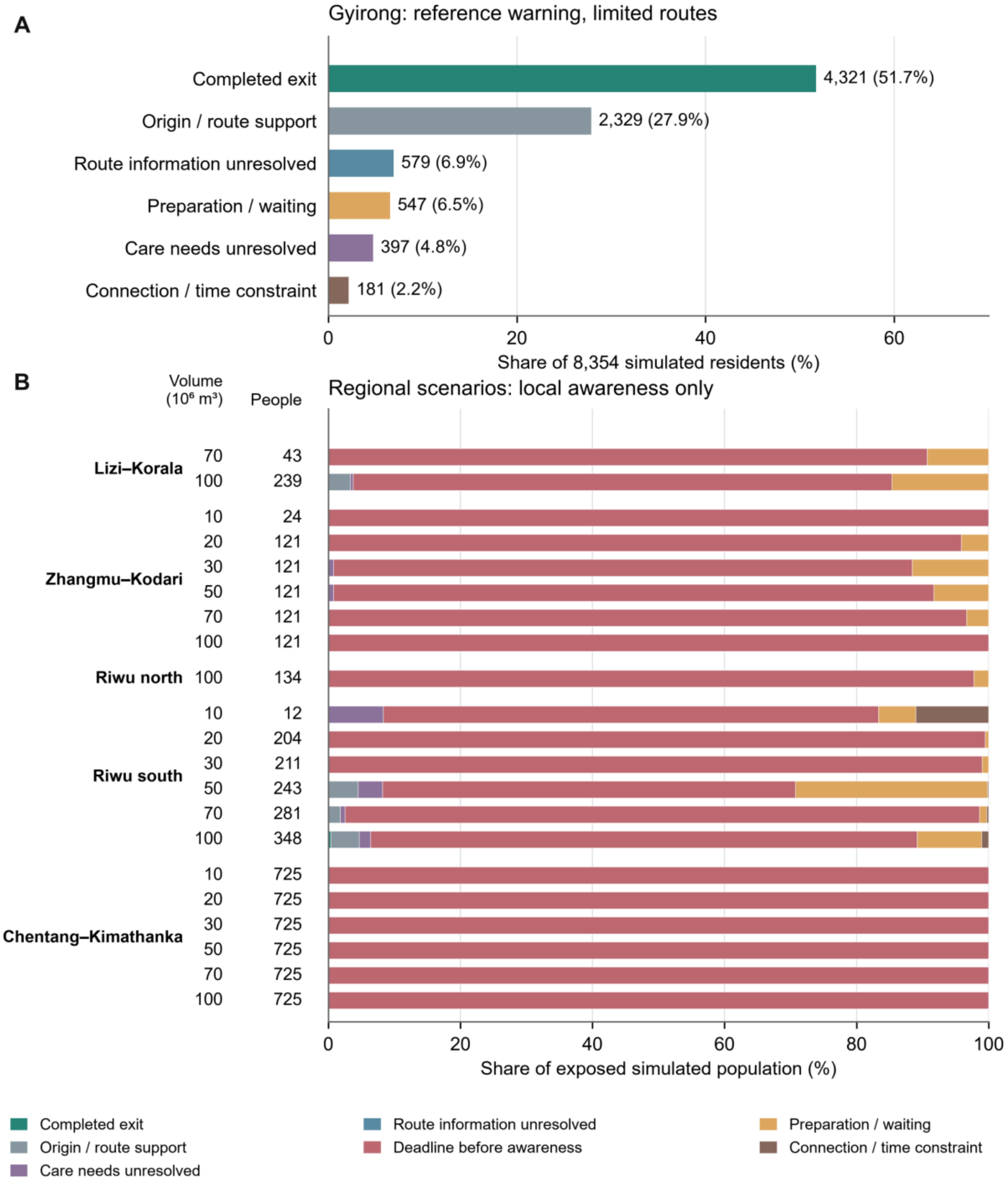

**Fig. S18. Modelled evacuation outcomes and reasons for incomplete evacuation.** **(A)** Mean outcomes for 8,354 Gyirong–Rasuwagadhi residents with first-contact deadlines, warning publication at 38 min 50 s and limited route information. Of 2,329 residents lacking a candidate route, 2,207 had no outgoing connection and 122 had connections but no complete route. The model checks route availability, including walking across terrain, before evaluating warning and movement. **(B)** Local awareness alone in all 21 regional scenarios with exposed residents. Each row gives release volume and population. Each bar represents 100% of the exposed residents in that scenario. The first saved grid cell with water depth $\geq 0.1$ m within 150 m triggers awareness, followed by interpretation, preparation and household decisions. Colours show mutually exclusive outcomes assigned in the order of model checks. The source data map original codes to these groups. Values are means across 2,600 draws, with counts rounded for display.

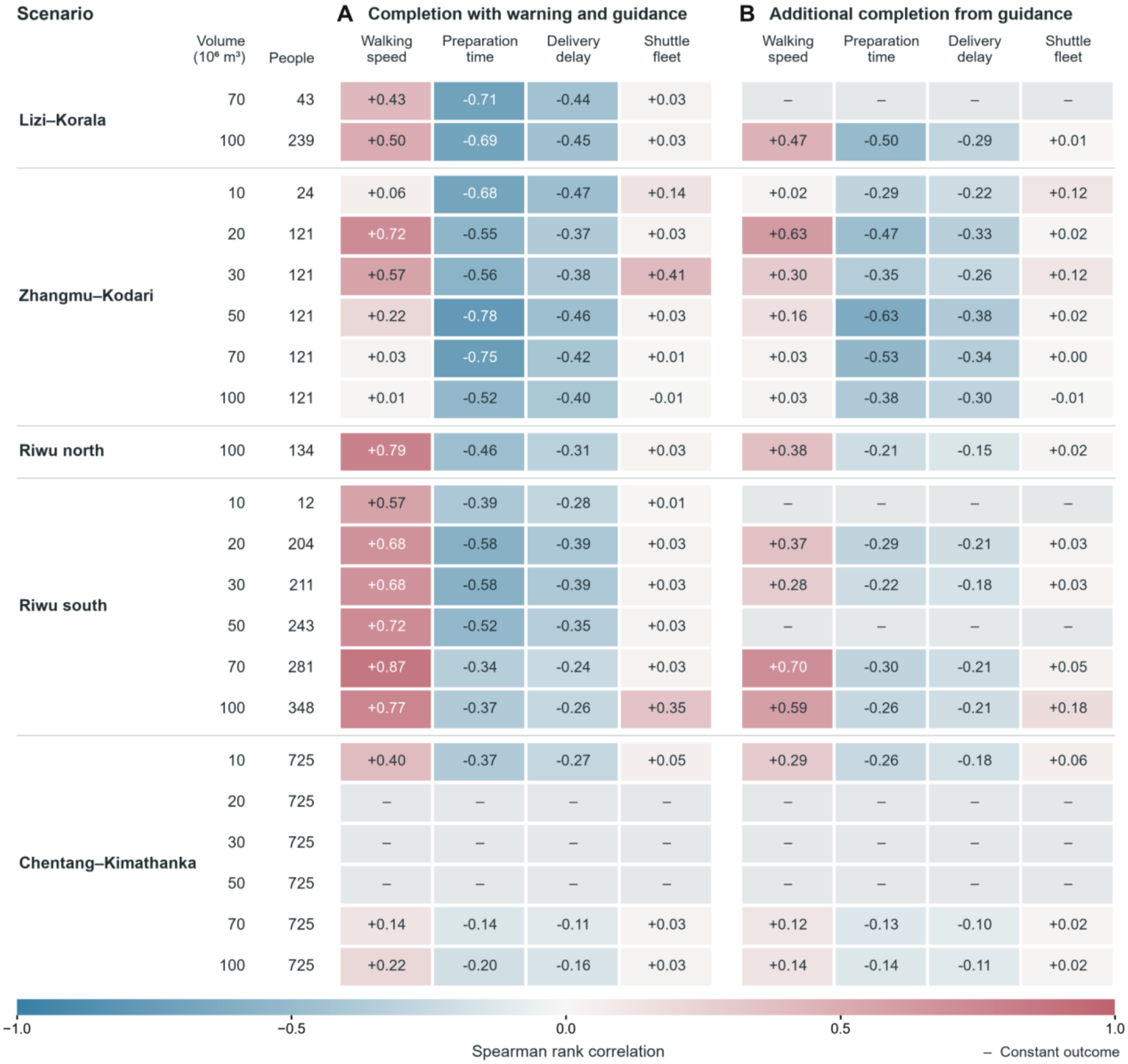

| Scenario | Volume ($10^6$ $m^3$) | People | **A** Completion with warning and guidance | | | | **B** Additional completion from guidance | | | |
|---|---|---|---|---|---|---|---|---|---|---|
| | | | Walking speed | Preparation time | Delivery delay | Shuttle fleet | Walking speed | Preparation time | Delivery delay | Shuttle fleet |
| **Lizi–Korala** | 70 | 43 | +0.43 | -0.71 | -0.44 | +0.03 | – | – | – | – |
| | 100 | 239 | +0.50 | -0.69 | -0.45 | +0.03 | +0.47 | -0.50 | -0.29 | +0.01 |
| **Zhangmu–Kodari** | 10 | 24 | +0.06 | -0.68 | -0.47 | +0.14 | +0.02 | -0.29 | -0.22 | +0.12 |
| | 20 | 121 | +0.72 | -0.55 | -0.37 | +0.03 | +0.63 | -0.47 | -0.33 | +0.02 |
| | 30 | 121 | +0.57 | -0.56 | -0.38 | +0.41 | +0.30 | -0.35 | -0.26 | +0.12 |
| | 50 | 121 | +0.22 | -0.78 | -0.46 | +0.03 | +0.16 | -0.63 | -0.38 | +0.02 |
| | 70 | 121 | +0.03 | -0.75 | -0.42 | +0.01 | +0.03 | -0.53 | -0.34 | +0.00 |
| | 100 | 121 | +0.01 | -0.52 | -0.40 | -0.01 | +0.03 | -0.38 | -0.30 | -0.01 |
| **Riwu north** | 100 | 134 | +0.79 | -0.46 | -0.31 | +0.03 | +0.38 | -0.21 | -0.15 | +0.02 |
| **Riwu south** | 10 | 12 | +0.57 | -0.39 | -0.28 | +0.01 | – | – | – | – |
| | 20 | 204 | +0.68 | -0.58 | -0.39 | +0.03 | +0.37 | -0.29 | -0.21 | +0.03 |
| | 30 | 211 | +0.68 | -0.58 | -0.39 | +0.03 | +0.28 | -0.22 | -0.18 | +0.03 |
| | 50 | 243 | +0.72 | -0.52 | -0.35 | +0.03 | – | – | – | – |
| | 70 | 281 | +0.87 | -0.34 | -0.24 | +0.03 | +0.70 | -0.30 | -0.21 | +0.05 |
| | 100 | 348 | +0.77 | -0.37 | -0.26 | +0.35 | +0.59 | -0.26 | -0.21 | +0.18 |
| **Chentang–Kimathanka** | 10 | 725 | +0.40 | -0.37 | -0.27 | +0.05 | +0.29 | -0.26 | -0.18 | +0.06 |
| | 20 | 725 | – | – | – | – | – | – | – | – |
| | 30 | 725 | – | – | – | – | – | – | – | – |
| | 50 | 725 | – | – | – | – | – | – | – | – |
| | 70 | 725 | +0.14 | -0.14 | -0.11 | +0.03 | +0.12 | -0.13 | -0.10 | +0.02 |
| | 100 | 725 | +0.22 | -0.20 | -0.16 | +0.03 | +0.14 | -0.14 | -0.11 | +0.02 |

**Fig. S19. Parameter dependence of evacuation outcomes. (A)** Within-scenario Spearman rank correlations between four sampled inputs and completion with route guidance when the warning is published at model t = −6 min. **(B)** Corresponding correlations with the paired route-guidance gain, calculated as guided minus limited-information completion at that same publication time. Rows cover the 21 positive-exposure regional scenarios; labels give volume (million $m^3$) and population. The four inputs are walking-speed multiplier (0.75–1.25), basic preparation duration (60–240 s), resident warning-delivery delay (0–120 s) and warning-mobilised shuttle fleet (integer 0–8). Correlations use the original 2,600 draw identifiers and parameters recovered from the six-arm run configurations. Colours and labels give Spearman rho. Grey tiles with a dash denote constant outcomes and undefined correlations. The analysis summarises parameter–outcome associations within each scenario; fig. S16 provides the corresponding absolute intervention gains and intervals. Hydrodynamic fields and population remain fixed within each scenario.

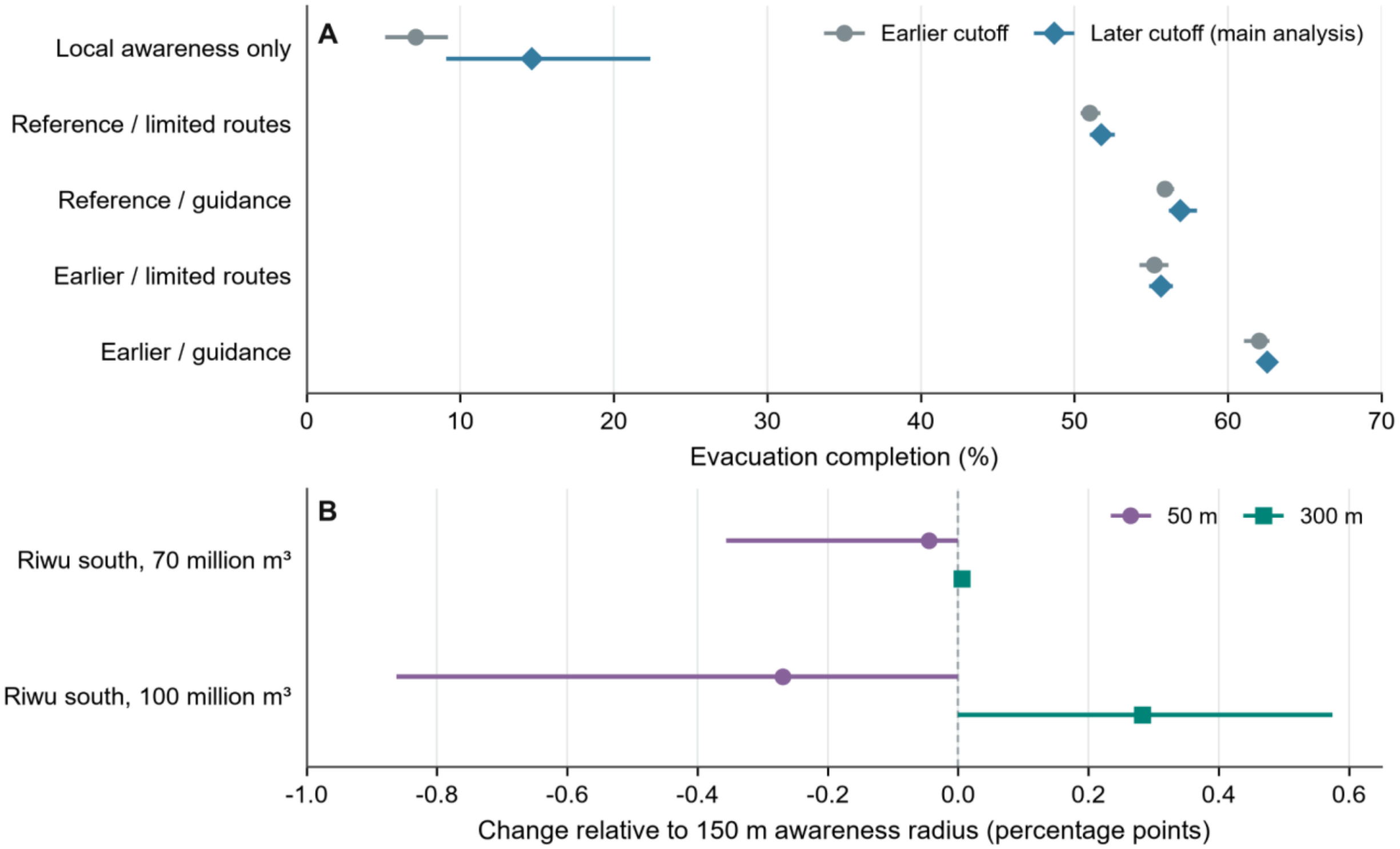

**Fig. S20. Sensitivity to awareness and output-step timing.** **(A)** Gyirong–Rasuwagadhi completion under preceding-output and first-contact deadlines for five response settings. The two timing bounds use the same two-stage hydrodynamic reconstruction fields. Reference and earlier publication times are 38 min 50 s and 4 min, respectively. Points show means, and intervals indicate the conditional 2.5th–97.5th percentiles across 2,600 draws. **(B)** Paired changes in regional local-awareness completion when the radius changes from 150 to 50 or 300 m. Each comparison uses the first 64 parameter draws. Points show mean changes and segments their empirical 2.5th–97.5th percentiles. Effects occur only in the Riwu south 70- and 100-million-$m^3$ scenarios; the other 19 cases are unchanged in every draw. The radii define the assumed range for detecting a local flood cue. A separate repeatability check uses 64 fixed draws with three behaviour seeds each. All 21 regional local-awareness cases have zero between-seed completion range under these settings. The main ensemble retains 2,600 draws. Warning arms activate on warning receipt and local-awareness arms on flood cues, with the respective resource rules described in section S4.3.

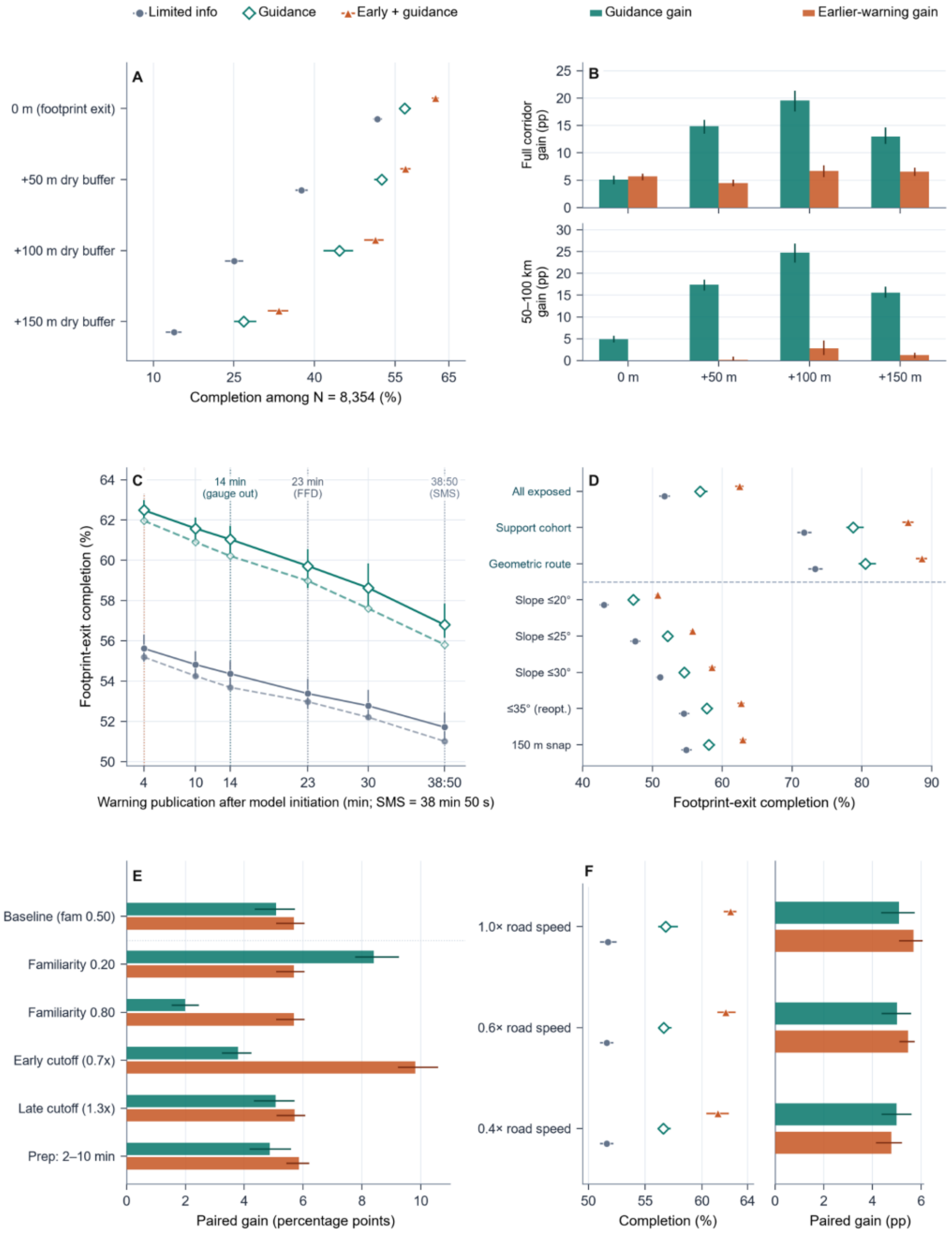

**Fig. S21. Sensitivity of evacuation along Gyirong–Rasuwagadhi.** Grey circles and teal diamonds show limited information and guidance at 2,330 s, respectively. Orange triangles show guidance at 240 s. Intervals span conditional 2.5th–97.5th percentiles across 64 matched draws. **(A)** Completion among 8,354 residents for destinations 0 to 150 m beyond the footprint. **(B)** Paired gains from guidance (teal) and additional gains from earlier warning (orange) in percentage points (pp) across the corridor and 50–100 km downstream. **(C)** Completion at six warning times under first-contact (solid) and preceding-output (dashed) deadlines. **(D)** Completion for all exposed residents, 6,025 with route support and 5,893 with complete walking routes on the archived network (top) and by slope limit and access tolerance on the re-optimised network (bottom). **(E)** Paired gains as route familiarity, perceived arrival times and preparation delays vary. **(F)** Completion and paired gains at 100%, 60% and 40% of reference road speed at the three busiest bottlenecks.

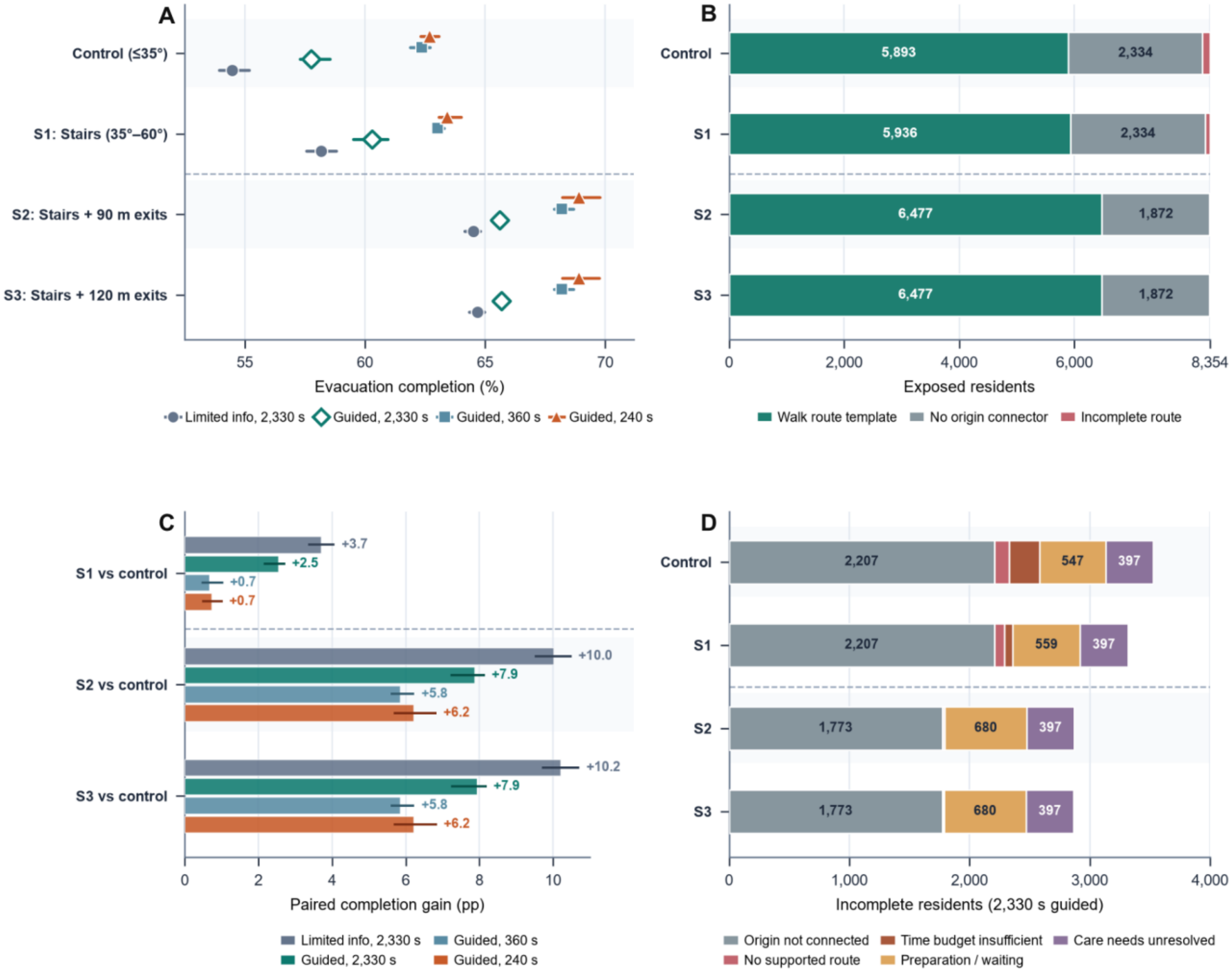

**Fig. S22. Simulated effects of hillside stairways and uphill exits along Gyirong–Rasuwagadhi.** We used 64 matched draws for 8,354 residents under first-contact deadlines. Dashed lines separate the re-optimised ≤35° control and stairways on 35°–60° slopes (S1) from idealised scenarios adding obstacle clearance and exits within 90 m (S2) or 120 m (S3). The reference vertical climbing speed was 0.45 m $s^{-1}$ (section S5.9). **(A)** Completion with limited information at 2,330 s (grey circles) or guidance at 2,330 s (teal diamonds), 360 s (blue squares) or 240 s (orange triangles). **(B)** Residents with a walking route, no outgoing connection or an incomplete route. Extending exits beyond 90 m connected no additional residents. **(C)** Mean paired completion gains relative to the control in percentage points. Intervals in (A) and (C) show conditional 2.5th–97.5th percentiles. **(D)** Mean counts of incomplete evacuations by origin connectivity, route availability, time budget, preparation or waiting, and care needs under guided warnings at 2,330 s.

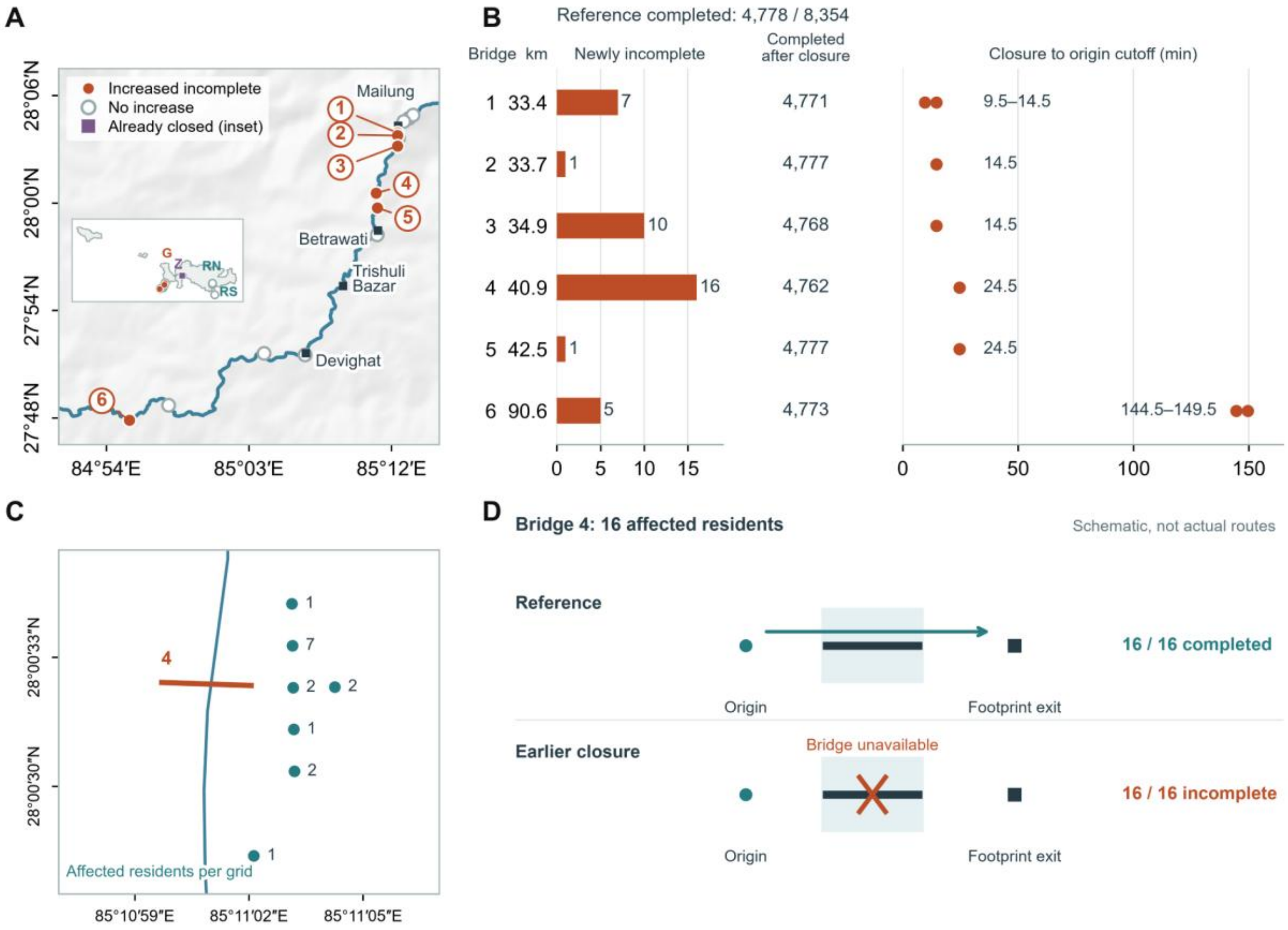

**Fig. S23. Effect of closing individual bridges on exit from the modelled hazard footprint.** Each test closed one bridge 70 s after warning publication, holding other conditions fixed. Closure occurred at 40 min in Gyirong–Rasuwagadhi and 5 min 10 s in regional simulations of 100 million $m^3$ releases. **(A)** Orange circles mark bridges where closure reduced completion, open circles indicate no change and the purple square marks an already closed bridge. **(B)** In the fixed-parameter reference run, 4,778 of 8,354 residents completed evacuation. Closing bridges 1 to 6 separately at 33.4, 33.7, 34.9, 40.9, 42.5 and 90.6 km prevented 7, 1, 10, 16, 1 and 5 completions, respectively. Residents may recur across tests. The right plot shows time from closure to each affected resident’s origin deadline, including a 30-s buffer. **(C)** Counts by grid cell for the 16 residents affected by bridge 4. **(D)** Schematic routes. All 16 completed evacuation in the reference run and none did after early closure.

**Table S1. Compiled flood-arrival chronology and reference clocks.** The register contains 11 named locations and one event-map reference row. Six locations also appear in Fig. 2A: Gyirong Port/Rasuwagadhi, Syabrubesi (also written Syabru Besi), Mailung, Betrawati, Trishuli Bazar and Devighat. Elapsed times use 02:52 UTC on 26 August 2026; Beijing time is UTC+8. The seismic catalogue gives 02:52:10 UTC. For Mailung, the simulation register lists 03:36 UTC (44 min), whereas the map in Fig. 2A shows 03:37 UTC (45 min). At Betrawati, first footprint contact on the 30 m coupled policy grid occurs at 03:58 UTC (66 min), whereas channel-front arrival in the native SHSM profile is 04:00 UTC (68 min; Fig. 2A and fig. S6D). Recorded arrivals compile the Gyirong video record, Park (*92*) at Syabrubesi and Betrawati, and Yang et al. (*93*) at Malekhu and Mugling; separate official Nepal Flood Forecasting Division times (Syabrubesi gauge outage at 03:05 UTC and passage past Mugling by 07:15 UTC) are documented in section S2. Bidur and Trishuli Bazar are separate entries. Devighat is the settlement listed here, not the downstream Narayani–Devghat gauging station described in section S2.

| Location | Distance from source (km) | Simulated time (UTC / BJT) | Simulated elapsed (min) | Recorded arrival (UTC / BJT; source) |
| --- | --- | --- | --- | --- |
| Event-map reference | 0 | 02:52 / 10:52 | 0 | 02:52 / 10:52 (seismic ref) |
| Gyirong Port/Rasuwagadhi | 21 | 02:59 / 10:59 | 7 | 02:59 / 10:59 (Gyirong video) |
| Syabrubesi | 35 | 03:12 / 11:12 | 20 | 03:11 / 11:11 (*92*) |
| Mailung | 45 | 03:36 / 11:36 | 44 | — |
| Betrawati | 65 | 03:58 / 11:58 | 66 | 03:48 / 11:48 (*92*) |
| Trishuli Bazar | 72 | 04:16 / 12:16 | 84 | — |
| Bidur | 73 | 04:18 / 12:18 | 86 | — |
| Devighat | 80 | 04:37 / 12:37 | 105 | — |
| Ratmate | 88 | 04:58 / 12:58 | 126 | — |
| Malekhu | 110 | 05:56 / 13:56 | 184 | 05:55 / 13:55 (*93*) |
| Bhumlichowk | 114 | 07:20 / 15:20 | 268 | — |
| Mugling | 156 | 08:24 / 16:24 | 332 | 08:29 / 16:29 (*93*) |

**Table S2. Evidence and interpretation.** Each row identifies the role and scope of an evidence source in the CRU analysis.

| Evidence | Supported use | Data and scope limitations |
| --- | --- | --- |
| Meteorology | Descriptive air/surface warming, cross-zero exposure, degree days and separate precipitation products. | Atmospheric and surface thermal conditions provide the antecedent environmental context. Cross-zero days are atmospheric indicators. Precipitation products retain their own spatial supports and accumulation windows. |
| Pre-event source imagery | Five dated Planet views (2024–2026) and bedrock fracture imagery acquired on 10 October 2017 (fig. S2). | The five-date sequence supports qualitative comparison of source morphology; the 2017 image records visible bedrock fracture geometry. Quantitative fracture rates depend on image registration, while operational lead time includes image delivery and interpretation. |
| Seismic timing | Response-corrected vertical-component data from AM.R3B1E.00.EHZ provide retrospective timing context (fig. S5), complementing the published KKN analysis reported by Guo et al. (*2*) (their figure 3, panels a and b). The USGS catalogue (*91*) supplies an external origin-time reference. | Retrospective ground-motion timing. Interpreting source-release time requires checked station clocks, onset picks and travel-time corrections. Operational applications also include detection and processing latency. |
| Elevation data and terrain change | DEM, hillshade and elevation-change grid at 2 m spacing (fig. S3). Elevation change is post-event minus pre-event elevation. | Terrain lowering and deposition provide spatial evidence of material redistribution. The event reconstruction uses a supplied release volume of $(9.39 \pm 1.24) \times 10^7$ $m^3$. Its reported xDEM uncertainty workflow treats random errors and spatial autocorrelation through variogram analysis as described by Hugonnet et al. (*94*). The available records do not establish the exact DEM pair or the full calculation used for the release-volume uncertainty estimate. |
| Propagation | The event reconstruction shows simulated flow depth, local velocity and front progression for a supplied release volume of $(9.39 \pm 1.24) \times 10^7$ $m^3$, with comparison against reported arrival observations (fig. S6). | The event reconstruction relates a prescribed source release to flow depth, velocity and arrival time. Action simulations apply operational passage rules to these outputs. The regional $10^8$ $m^3$ releases are analysed as separate scenarios. |
| Functional nodes | Main-figure map times in UTC, reported corridor damage and the school action accounts. | Maps and event reports describe flood arrival and damage along the corridor. School accounts provide qualitative evidence of warning, evacuation and subsequent access to assistance. |

**Table S3. Model inputs for the two-stage reconstruction of the 26 August 2026 China–Nepal event.** Stage 1 uses the upstream water–sediment–ice model; Stage 2 uses the downstream shallow-water hydro-sediment-morphodynamic (SHSM) model.

| Definition | Stage 1<br>Water–sediment–ice model | Stage 2<br>Downstream flood (SHSM) |
| --- | --- | --- |
| Initial release volume ($m^3$) | $(9.39 \pm 1.24) \times 10^7$ | — |
| Initial total sediment volume fraction | 0.40 | — |
| Initial ice volume fraction | 0.20 | — |
| Initial water volume fraction | 0.10 | — |
| Sediment grain sizes (mm) | 4, 20 | |
| Manning roughness coefficient ($s\ m^{-1/3}$) | 0.025 | 0.035 |
| Solid Coulomb friction coefficient | 0.05 | — |
| Saturation recovery coefficient | 1.0 | 5.0 |

Stage 1 resolves ice melting and flow–bed exchange. Stage 2 routes the downstream flood. Each sediment class represents 0.20 of the released-mixture volume (50% of the total sediment fraction). “—” indicates that no value is supplied for that stage in the provided description.

**Table S4. School evidence register.** The table summarises reported school actions and the evidence needed for quantitative interpretation. The three accounts draw substantially on the same principal’s testimony (*50, 51, 81*).

| Record | Available evidence | Scope of interpretation |
|---|---|---|
| Information received | Around 09:10 a.m.; timezone unspecified in Aryal’s report (*81*). | Clock alignment requires confirmation of the reported timezone before a warning margin can be calculated. |
| School action | The principal described ringing the bell, checking classrooms and redirecting buses (*81*). | The reports establish action order; route mapping and school clearance times require additional records. |
| Late route use and impact | Reuters reports approximately 14 min to the bus/impact stage (*50*). | The 14-min estimate refers to the bus/impact stage. The newer crossing and collapsed older bridge were distinct; their exact locations and crossing times remain unresolved. |
| Later assistance | The principal’s group was reportedly rescued on 28 August; others still awaited rescue in that report (*51*). | The report documents assistance up to its publication date; subsequent outcomes require follow-up records. |
| Population denominator | News-reported participant counts; the attendance denominator remains unreconciled. | School-level rates require a reconciled attendance denominator. These reported counts are retained separately from the modelled population. |
| Model comparison | The school case is used as qualitative evidence of response and access. | School-specific avoided-loss estimates require a dedicated counterfactual analysis. |

**Table S5. Symbols and calculation conventions.**

| Symbol | Meaning |
| --- | --- |
| $i, g, n_g$ | Resident, synthetic household or care group, and group size |
| $e, v, x$ | Road or terrain link, spatial node, and raster cell |
| $m, o, b$ | Travel mode, complete action plan, and Monte Carlo draw |
| $a_x, D, H$ | Flood arrival, passage or action deadline, and simulation horizon |
| $\tau, P, M$ | Travel duration, preparation time, and fixed-plan time margin |
| $Y, C, \Delta C$ | Completion indicator, completion percentage, and gain in percentage points |

**Table S6. Current parameters and assumptions.**

| Stage | Parameter | Current value | Basis |
| --- | --- | --- | --- |
| Terrain | Grid spacing and slope limit | 30 m; 35° | Terrain-access settings |
| Terrain | Origin links to terrain and roads | 45 m to terrain; up to 3 road nodes within 75 m | Bounded access links |
| Motion | Base walking speed and terrain factor | 0.8 m $s^{-1}$; 0.7 | Household ability scaled separately |
| Motion | Base pushing and cycling speeds | 0.6 and 3 m $s^{-1}$ | Cycling grade $\leq 0.15$ |
| Motion | Motorcycle and shuttle speeds | 5 and 3 m $s^{-1}$ | Eligible roads only |
| Care | Coordination and preparation per care pair | 30 s each | Fixed study assumption |
| Care | Caregiver carrying factor | 0.85 | Fixed study assumption |
| Travel | Shuttle capacity | 6 passenger seats per vehicle | One-way service; groups stay together |
| Info | Familiarity probability and observation radius | 0.5; 150 m | Scenario assumptions |
| Info | Peer memory and retry interval | 120 and 30 s | Strictly earlier peer departures |
| Info | Maximum choice waiting | 120 s | Actual closure can end waiting earlier |
| Info | Perception multiplier and forecast safety margin | 1; 0 s | Same ideal deadlines in both arms |
| Hazard | Gyirong passage buffer | 30 s | Operational passage buffer |
| Monte Carlo | Walking multiplier | Uniform [0.75,1.25] | Matched within each pair |
| Monte Carlo | Base preparation and delivery delay | Uniform [60,240] s; Uniform [0,120] s | Exploratory distributions |
| Monte Carlo | Shuttle fleet and draw count | Discrete Uniform {0,…,8}; 2600 | Paired parameters and seeds |
| Local cue | Local flood cue | Depth $\geq 0.1$ m within 150 m; 50/300 m diagnostic | Native saved-cell centres; separate from route familiarity; 64 matched draws for radius checks |

Table S6 records the fixed settings and sampled ranges of the action model; case-specific hydraulic and population inputs follow each scenario’s archive.

**Table S7. Data used for source screening, hydraulic simulation, resident action modelling and event evidence.** Rows describe each input, its spatial and temporal coverage where documented, and its role in the analysis.

| Dataset | Version or spatial and temporal support | Use in this study |
| --- | --- | --- |
| Planet source imagery | 3 m; 15 August 2024, 13 August 2025, and 12, 23 and 25 August 2026. Full scene identifiers and delivery times remain undocumented. | Dated comparison of glacier-terminus and source morphology (upper composite in fig. S2). Operational lead time also depends on image delivery and interpretation. |
| Pre-event bedrock-fracture imagery | 10 October 2017, overview and enlargement with interpreted fracture traces. | Qualitative evidence of fractures in exposed source-area bedrock before the 2026 event (lower composite in fig. S2). |
| Sentinel-2 RGB and source-screening records | Multi-temporal 10 m RGB imagery; 2025–2026 acquisition pairs listed in the screening protocol. 745 cores, 1,490 dated reviews and 57 M-C polygons. Exact model snapshots and complete prompts for the initial screening were not retained (section S4.1). | LLM-assisted morphological screening and candidate source-to-valley connections. Candidate identifiers remain separate from prescribed hydraulic releases. |
| Two-stage event-reconstruction models | Upstream reach (27 km), nominal 10 m mesh and prescribed release of $(9.39 \pm 1.24) \times 10^7$ $m^3$. Downstream SHSM reach (129 km). Source DEM metadata and downstream mesh spacing are incompletely documented. | Reconstruction of depth, local velocity and front progression; separate from regional scenarios and the joint action-model clock. |
| Hydrodynamic output grids for the Gyirong–Rasuwagadhi corridor | 30 m policy grid. Upstream/mixed support ends at 2,820 s; downstream at 36,000 s. Explicit upstream save times; inferred 300 s downstream interval. Common model zero is a working alignment. | Maximum-depth fields and first-contact/preceding-output arrival bounds for the action runs; valid-data masks and local time limits are retained. |
| Regional D-Claw hazard products | 12 scenarios in seven catchments; 14,400 s; exported 30 m rasters; 0.1 m arrival threshold. Ten releases: $10^8$ $m^3$; two Rongxia releases: $2 \times 10^5$ $m^3$. K10/L01 are parameter sets. | Conditional depth and arrival inputs. Solver topography and full parameter metadata remain incomplete; exported raster spacing is not solver mesh spacing. |
| GF-7 and Pléiades elevation data | Post-event GF-7 stereo pair (8 September 2026) and pre-event Pléiades DEM (13 October 2019, version 1). Supplied DEM, hillshade and elevation change at 2 m spacing (6,932 × 5,962 cells, EPSG:32645). Vertical datum and registration residuals are undocumented. | Post-event minus pre-event elevation shows source lowering and downstream deposition (fig. S3). The event reconstruction supplied the release-volume estimate (table S2). |

| Dataset | Version or spatial and temporal support | Use in this study |
| --- | --- | --- |
| GHS-POP and WorldPop synthetic-population inputs | GHS-POP R2023A, epoch 2025, V1_0, 3 arc-seconds; WorldPop R2025A v1, 2026, constrained 30-arc-second CHN/NPL age–sex layers. Imputed locations use 30 m centres. | GHS supplies population totals and WorldPop the joint age–sex proportions. The Gyirong residential cohort contains 8,354 simulated people at 4,554 locations. |
| OSM roads, buildings and barriers | Gyirong snapshot: 20 October 2026, 20:23:47 UTC; ODbL 1.0. Exact regional snapshot dates require the original environment manifests. | Dynamic road topology, movement restrictions and obstacles. Population assignment and road connections are defined separately. |
| Processed terrain and ESA WorldCover | WorldCover 2021 v200: native 10 m classes sampled at 30 m movement centres. Gyirong elevations use coincident centres from supplied processed 15 m nodes. Parent DEM metadata remain incomplete. | Conditional terrain walking, slope costs and obstacle masks. The Gyirong route update retains original people and adds passable walking options. |
| Nepal household transport statistics and scenario settings | NPHC 2021, Gosaikunda ward 2: 46/163 households using motorcycle/scooter and 4/163 using bicycles. Preparation, abilities, care, familiarity and fleet size are specified assumptions. | Regional analogue for private transport-resource assignment. Resources remain fixed within each paired comparison. |
| Terrain, waterways and glaciers | Copernicus 30 m elevation data (edition unspecified), regional overview and OpenStreetMap waterways. Figure S8 uses HydroRIVERS and Randolph Glacier Inventory v6.0. | The Copernicus data supported source screening and shaded relief in Fig. 3A. Hydrodynamic inputs are listed separately. |
| ERA5-Land and MODIS | ERA5-Land 2 m temperature: 1976–2025 annual background, 1991–2020 reference; source cell 85.5° E, 28.3° N. MOD11A1 daytime surface temperature: 2003–2025. Full processing versions remain incomplete. | Temperature anomalies, positive degree days and cross-zero days. ERA5-Land also supplied 1991–2020 monthly precipitation and runoff for fig. S8. |
| IMERG and atmospheric-model precipitation | IMERG V07, 0.1° source pixel; 15 regional 3-km WRF/MPAS/TPCSM samples. On 26 August 2026, the 24-h windows ended at 02:55 UTC for IMERG and 02:52:10 UTC for the models. IMERG run class remains undocumented. | Precipitation estimates retain their original spatial support. The ensemble includes the WRF-based TPCSM configuration. |
| Seismic records and USGS catalogue (*91*) | AM.R3B1E.00.EHZ, 100 Hz, 00:00–04:00 UTC on 26 August 2026; published KKN record; USGS us7000tbwb reference at 02:52:10 UTC. | Retrospective timing context. Checked onset picks, station clocks and propagation corrections are needed before interpreting these records as source-release or real-time warning times. |

| Dataset | Version or spatial and temporal support | Use in this study |
| --- | --- | --- |
| Damage mapping, arrival records and school reports | Mapped pre-event and post-event flood-extent polygons: post-event area 28.8 $km^2$ and post-minus-pre area 20.1 $km^2$. Supplied map/reconstruction times and Reuters, Kaphle and Aryal school accounts retain their own clocks. | Event impacts and reported sequences of warning, evacuation and subsequent assistance. |
| Regional release-volume sensitivity series | Seven volumes: 1, 10, 20, 30, 50, 70 and 100 million $m^3$. 42 regional corridor–volume combinations across six regional corridors (21 positive and 21 zero exposure); five Rongxia tests retained separately. | Current Monte Carlo volume series (section S5, figs. S15–S20); distinct from the twelve source-specific K10/L01 scenarios. |
| Warning clock alignment and current ensemble | Reported SMS dispatch 03:30–03:31 UTC; near-port model proxy at 440.05 s; aligned publication 2,330.05 s, rounded to 2,330 s in the runs. Current Gyirong baseline uses first-contact saved-output deadlines and 2,600 paired draws. | Links reported dispatch to model-relative time. Draw-level regional runs and Gyirong summaries retain original cohort and comparison identifiers. |
| Post-event field reconnaissance photographs and Google Earth / CNES–Airbus satellite scenes | Ground photographs in Bidur and Betrawati (October–November 2026, Jeffrey S. Kargel); high-resolution Google Earth pre-event (January 2026) and post-event (2 September 2026) scenes (Map data ©2026 Google, ©2026 CNES / Airbus) | Qualitative field corroboration of point-bar and confluence geomorphic exposure, interpersonal telephone warning confirmation and short-distance lateral escape (figs. S10 to S13 and sections S3 and S5.8) |

**Table S8. Time references and interpretation boundaries.**

| Quantity | Definition | Application |
| --- | --- | --- |
| Event-map UTC and elapsed arrival | Compiled arrival labels use UTC and elapsed travel from the map reference 02:52 UTC. | 02:59 UTC / 7 min at the port; map labels are retained separately from model-relative action clocks. |
| Model initiation, t = 0 | Start of the relevant hydraulic simulation; regional scenarios each retain their own zero. | The Gyirong upstream/downstream common zero is a working input alignment; it is not assumed identical to the map reference by label alone. |
| Saved-output arrival convention | First contact is the first saved output recording hazard contact. The preceding-output convention uses the preceding saved output. | Current Gyirong baseline: first contact. Preceding output: timing-sensitivity and fixed-parameter diagnostic only. |
| Operational deadline D | Hazard-arrival bound minus the applicable passage buffer, constrained by valid local support and the simulation horizon. | Gyirong buffer: 30 s. Complete links and all required nodes must be cleared by their deadlines. |
| Gyirong warning publication | Reported dispatch 03:30–03:31 UTC is aligned using the near-port model proxy. | Executed reference t = 2,330 s (38 min 50 s); earlier publication t = 240 s, an advance of 34 min 50 s. |
| Regional warning publication | Prescribed reference t = 240 s; comparison t = 0 s. | Hypothetical pre-initiation publication t = −360 s is separate: actionable information is assumed six minutes before model initiation. |
| Warning receipt | Publication plus sampled resident delivery delay. | Delay Uniform [0,120] s in the current ensemble. Reported dispatch anchors publication, not individual receipt. |
| Prescribed fixed-time receipt | Uniform receipt overrides +240, 0 and −360 s without additional delivery delay. | Fig. S14; separate from the current publication-plus-delay ensemble. |
| Planned clearance / planned exit | Projected timestamps along a candidate multimodal route, including preparation, waiting and movement. | Riwu-south receipt-to-planned-exit medians: 14.6 and 96.1 min for 17 upstream and 10 downstream residents. These plans were not executed. |
| Actual exit | Timestamp of a recorded completed footprint-exit event after successful execution checks. | Completion requires an emitted event; planned exit is not substituted for actual exit. |
| Current protection-time margin | Smallest difference between the deadline and projected clearance time across required route stages. The best planned margin is the largest of these margins among known, fully evaluated candidates. | Negative: a time deficit. Missing complete candidate: missing margin. Neither is a death estimate. |

| Quantity | Definition | Application |
| --- | --- | --- |
| Deterministic map third value (e.g. −14.5 min) | Latest feasible departure from diagnostic model zero: the earliest deadline minus cumulative walking time along each path, maximized over passable walking paths. | Unweighted median of passable origins within 1 km of the place; 30-s passage buffer. Excludes warning, preparation, care, vehicles and individual ability differences. Separate from current multimodal margins. |
| Arrival after warning in planned-margin profiles | Local flood arrival minus warning-receipt time. | Adjacent Riwu-south median arrivals 7.9/8.0 min from model zero correspond to 3.9/4.0 min after the prescribed 4-min receipt. See Fig. 3E, middle comparison. |

Event-map labels, seismic timing and model-relative clocks remain separate. The seismic catalogue uses 02:52:10 UTC; the supplied event map uses 02:52 UTC. The reported SMS dispatch anchors publication; it does not measure individual warning receipt.

**Table S9. Source-specific regional scenario register.**

| Scenario ID | Geographic group | Release ($m^3$) | Exposed residents | Horizon (s) | Analysis status |
|---|---|---|---|---|---|
| B02_K10 | Zhangmu–Kodari | 100,000,000 | 121 | 14,400 | Positive exposure; source-specific runs |
| B02_L01 | Zhangmu–Kodari | 100,000,000 | 822 | 14,400 | Positive exposure; source-specific runs |
| B03_K10 | Purang–Hilsa | 100,000,000 | 0 | 14,400 | Zero exposure; rate undefined |
| B03_L01 | Purang–Hilsa | 100,000,000 | 171 | 14,400 | Positive exposure; source-specific runs |
| B04_K10 | Lizi–Korala | 100,000,000 | 236 | 14,400 | Positive exposure; source-specific runs |
| B04_L01 | Lizi–Korala | 100,000,000 | 279 | 14,400 | Positive exposure; source-specific runs |
| B06_K10 | Riwu north | 100,000,000 | 134 | 14,400 | Positive exposure; source-specific runs |
| B07_K10 | Riwu south | 100,000,000 | 352 | 14,400 | Positive exposure; source-specific runs |
| B07_L01 | Riwu south | 100,000,000 | 1,678 | 14,400 | Positive exposure; source-specific runs |
| B08_K10 | Chentang–Kimathanka | 100,000,000 | 725 | 14,400 | Positive exposure; source-specific runs |
| B11_K10 | Rongxia | 200,000 | 0 | 14,400 | Zero exposure; rate undefined |
| B11_L01 | Rongxia | 200,000 | 0 | 14,400 | Zero exposure; rate undefined |

Twelve scenarios in seven working basins; nine positive-exposure and three zero-exposure cases. K10/L01 are supplied parameter-set identifiers. B09/B10 excluded. These cases support Fig. 3C–F and fig. S14; they are not pooled with the later volume-series populations. Place names identify geographic modelling groups.

**Table S10. Paired completion and intervention effects along the Gyirong–Rasuwagadhi corridor.**

| Arm or paired contrast | Publication (model s) | Unit | Mean | Conditional 2.5th–97.5th percentiles |
| --- | --- | --- | --- | --- |
| Reference publication; limited route information | 2,330 | % | 51.7 | 51.0–52.6 |
| Reference publication; route guidance | 2,330 | % | 56.9 | 56.1–58.0 |
| Earlier publication; route guidance | 240 | % | 62.6 | 61.9–63.0 |
| Guidance minus limited information at reference publication | Same publication | pp | 5.2 | 4.6–5.9 |
| Earlier minus reference publication, guidance fixed | 2,330 → 240 | pp | 5.7 | 5.0–6.0 |

Units: %, percentage of exposed permanent-resident cohort; pp, percentage points. Every row evaluates the same 8,354 residents across 2,600 paired parameter draws under first-contact hydrodynamic output-step deadlines. Reference publication is event-aligned at 2,330 s (38 min 50 s); the earlier comparator is 240 s (+4 min). Gain intervals are calculated from within-draw paired differences rather than by subtracting marginal interval endpoints. Across the same 2,600 paired draws, completion under local awareness without official warning is 14.6% (9.1–22.4%) and under earlier publication with limited route information (240 s) is 55.6% (54.9–56.4%), yielding a paired route-guidance gain at 240 s of 6.9 pp (6.3–7.6 pp).

**Table S11. Regional release-volume coverage register (release volume in million $m^3$).**

| Group | 1 | 10 | 20 | 30 | 50 | 70 | 100 |
|---|---|---|---|---|---|---|---|
| Purang–Hilsa | 0 | 0 | 0 | 0 | 0 | 0 | 0 |
| Lizi–Korala | 0 | 0 | 0 | 0 | 0 | 43 | 239 |
| Zhangmu–Kodari | 0 | 24 | 121 | 121 | 121 | 121 | 121 |
| Riwu north | 0 | 0 | 0 | 0 | 0 | 0 | 134 |
| Riwu south | 0 | 12 | 204 | 211 | 243 | 281 | 348 |
| Chentang–Kimathanka | 0 | 725 | 725 | 725 | 725 | 725 | 725 |

Entries are exposed simulated residents across the 42 regional corridor–volume combinations (six regional corridors × seven release volumes: 21 positive-exposure and 21 zero-exposure cases), not completion counts. Zero exposure means completion and intervention gains are undefined; Gyirong is analysed separately using the event reconstruction (8,354 exposed residents; table S10). Five additional Rongxia tests are outside this matrix: V50,000/P100 was excluded before hydraulic simulation was complete and remains subject to review; V200,000/P100, V800,000/P100, V200,000/P70 and V200,000/P150 have zero exposure. P codes retain the supplied scenario identifiers.

**Table S12. Cases from Switzerland involving hazard monitoring, protective action, and transport disruption, with implications for the CRU framework.**

| Period and case | Observed evidence and timing | Relevance to the CRU framework | References |
|---|---|---|---|
| 2009 (publication)<br>Illgraben | The published alarm-system evaluation reported automated alerts 5–15 min before debris flows or flash floods reached the uppermost frequently used channel crossing. Detection and alerting were combined with community preparedness and catchment observation. | Warning time is explicitly tied to a crossing, supporting protection deadlines defined for individual connections. | (*95*) |
| 2012–2016<br>Swiss transport networks | More than 800 hazard events affected roads and railways during 2012–2016; 25% had no alternative route. A separate national-road assessment found that infrastructure damage generally represented no more than 20% of calculated risk, with closures driving major risk hotspots. | Network redundancy and interruption losses are central to risk assessment, alongside direct infrastructure damage. | (*96*)<br>(*97*) |
| 2014–2016<br>Weisstannen valley | Landslides, debris flows, floods and rockfall interrupted the valley’s only access road eight times in three years, affecting approximately 240 residents. Some buildings were also damaged. | A single exposed access road can repeatedly isolate a community; access loss should be assessed alongside direct damage. | (*98*) |
| 23 Aug 2017 onward<br>Piz Cengalo–Bondo | The 2017 rock avalanche initiated debris flows, with repeated surges over subsequent hours and days. Automatic road closures operated during the event. The expanded alarm system subsequently provided approximately 4 min of warning from Lera and 2 min from Prä. | Cascades require repeated protection decisions. Detection and automatic closure can protect roads and bridges within short warning intervals. | (*99*)<br>(*100*)<br>(*101*) |
| 9–10 Sep 2017<br>Weissmies / Saas-Grund | Radar and camera observations detected glacier acceleration. On 9 September, failure was forecast within 24 h and 220 people were evacuated. Ice detached early on 10 September without causing damage to inhabited areas. | Source monitoring can create time for precautionary evacuation when progressive precursors are detectable and actionable. | (*102*) |

| **Period and case** | **Observed evidence and timing** | **Relevance to the CRU framework** | **References** |
| --- | --- | --- | --- |
| 2023–2024<br>Brienz / Brinzauls | Extensive monitoring supported evacuation in May 2023 before the 15 June collapse, despite unreliable short-term failure-time estimates. At the end of 2024, rockfall radar was linked to Rhaetian Railway signals to stop trains when an event entered a predefined zone. | Monitoring supports decisions under timing uncertainty; linking detection to transport controls protects specific connections. | (*103*)<br>(*104*) |
| 21–22 Jun 2024<br>Zermatt / Mattertal | Flooding interrupted road and railway access on 21 June. The railway operator reported Zermatt still inaccessible by either mode on 22 June, with severe damage to the Visp–Täsch railway requiring extended repairs. | Nominally separate transport modes can fail together when exposed within the same valley corridor. | (*105*) |
| 21 Jun 2024<br>Misox / A13 corridor | Flooding and debris flows on 21 June damaged settlements and transport infrastructure. Loss of the A13 connection interrupted the San Bernardino north–south corridor for approximately two weeks. | Damage to a strategic connection extends disruption beyond the directly affected sites and creates a sustained recovery problem. | (*106*) |
| Sep 2024<br>Saas valley | Flooding and landslides disrupted road access. Air Zermatt delivered food and medicines and evacuated more than 1,000 people by helicopter over three days. | Loss of road access can make communities dependent on alternative evacuation and supply routes. | (*107*) |
| May 2025<br>Blatten and lower Lötschental | Monitoring of rockfalls and glacier motion supported evacuation by 19 May, nine days before the 28 May rock–ice avalanche. Impoundment of the Lonza subsequently prompted precautionary evacuation of some buildings in Wiler and Kippel. | Protective action can begin before source failure and must be updated as secondary hazards develop farther downstream. | (*108*)<br>(*109*) |

Notes. Cases are ordered by event date or the start of the observation period; Illgraben is placed by publication year. The CRU implications are a synthesis of the reported cases. The nine-day interval at Blatten is the observed evacuation-to-collapse interval; the 24 h at Weissmies is a forecast window; and the minute-scale intervals at Bondo and Illgraben are detection-to-arrival warning times. These measures are distinct from the duration of transport disruption.

The Lera station was added after the initial Bondo disaster; the municipality reports that the siren and traffic-light alarm system was dismantled in November 2024. The national inventory counts hazard events, not exclusively closures. Conference abstracts and operational accounts are identified in the references.

Abbreviations: MGB/GB/BVZ, Matterhorn Gotthard Bahn, Gornergrat Bahn and BVZ Gruppe; BABS, Federal Office for Civil Protection (Bundesamt für Bevölkerungsschutz).